\documentclass[10pt,a4paper]{article}
\usepackage[margin=25mm]{geometry}
\usepackage{amsmath,amssymb,amsthm,booktabs,graphicx,xcolor,microtype,array}
\usepackage[T1]{fontenc}
\usepackage{mathptmx}
\DeclareMathAlphabet{\mathcal}{OMS}{cmsy}{m}{n}
\usepackage{caption}
\usepackage{cite}
\usepackage{placeins}
\usepackage{authblk}
\usepackage{xspace}
\usepackage{etoolbox}\AtBeginEnvironment{thebibliography}{\footnotesize}\apptocmd{\thebibliography}{\setlength{\itemsep}{0pt plus 0.5pt}}{}{}
\usepackage{pgfplots}\usepackage{pgfplotstable}\pgfplotsset{compat=1.18}\usepgfplotslibrary{groupplots}\usetikzlibrary{calc}
\usepackage{hyperref}

\hypersetup{colorlinks=true,linkcolor=black,filecolor=black,urlcolor=black,citecolor=black}
\hypersetup{
pdftitle={A Fair Comparison of Sliding-Mode and Immersion-and-Invariance Observers},
pdfsubject={An update},
pdfauthor={A. J. Mu\~{n}oz-V\'{a}zquez, J. D. S\'{a}nchez-Torres},
    colorlinks=true,
    linkcolor=blue,
    filecolor=magenta,      
    urlcolor=cyan,
}
\newtheorem{proposition}{Proposition}
\newtheorem{lemma}{Lemma}
\newtheorem{theorem}{Theorem}
\newtheorem{corollary}{Corollary}
\theoremstyle{definition}
\newtheorem{definition}{Definition}
\newtheorem{remark}{Remark}
\newtheorem{assumption}{Assumption}
\newtheorem{problem}{Problem}
\newcommand{\needlines}[1]{\par\vskip0pt plus #1\baselineskip\penalty-200\vskip0pt plus -#1\baselineskip}

\newcommand{\II}{I\&I}
\newcommand{\sat}{\mathrm{sat}}
\newcommand{\Sgn}{\mathrm{Sgn}}
\newcommand{\sgn}{\mathrm{sign}}
\newcommand{\ESSM}{\mbox{ES-SM}\xspace}
\newcommand{\IsSM}{\mbox{I-SM}\xspace}
\newcommand{\FEII}{\mbox{FE-I\&I}\xspace}
\newcommand{\MIDII}{\mbox{MID-I\&I}\xspace}

\title{\bfseries A Fair Comparison of Sliding-Mode and\\
Immersion-and-Invariance Observers\\[0.6em]
{\normalfont\Large An update}}

\author[1]{A.~J.~Mu\~noz-V\'azquez}
\author[2]{J.~D.~S\'anchez-Torres}
\affil[1]{Department of Computer, Electrical, and Software Engineering, Embry-Riddle Aeronautical University, Prescott, Arizona, USA.}
\affil[2]{Department of Mathematics and Physics, ITESO University, Tlaquepaque, Jalisco, Mexico.}
\date{}

\begin{document}
\maketitle

\begin{abstract}
\noindent
Sliding-mode and immersion-and-invariance observers are designed in continuous time and executed as difference equations, which keep the designed properties only if constructed to keep them. A published comparison deemed the sliding-mode observer inadequate in practice from experimental runs of an undeclared difference equation, and a second study objected that the perturbation bound behind its gains cannot be computed before the runs and that the chattering grows with it. Such runs bear on a method only when the difference equation keeps the method's guarantees at the sampling period of the device. We derive such a difference equation for each observer from one principle: over a sampling interval, the chain rule for the certifying function leaves a remainder, a Bregman divergence, and the update is chosen so that this remainder has the sign the guarantee needs. For the sliding-mode observer, the principle gives the implicit Euler step, which computes at each sample the injection that holds the estimation error on its sliding set while the gain exceeds the mismatch, as dry friction holds a body at rest below the static threshold. On that set the part of the perturbation that depends on the observer vanishes, so the bound is computed from the published data before any run, and the gain multiplies no signal; forward Euler with the sign function attains the injection only in mean, with a ripple that scales with the bound. For the immersion-and-invariance observer, the principle gives the implicit midpoint rule, which keeps its dissipation inequality. The published control law is input-to-state stable from the errors that an observer delivers, so a small-gain condition on three numbers of the observer, which both realizations deliver in the same terms, admits it to the loop without redesign of the law. At the original hypotheses of the published studies, neither observer dominates the other in either closed-loop setting: the sliding-mode one is exact on its sliding set, where its velocity is the backward difference of the samples and one encoder count moves the torque by $4.73$~N\,m, while the other trades exactness for smoothness. The failures reported at gains inside the sliding-mode guarantee, with a single-valued sign, belong to the difference equation, not to the method.
\end{abstract}

\section{Introduction}\label{sec:intro}

Sliding-mode (SM) and immersion-and-invariance (\II) observers are typically designed in continuous time and implemented as difference equations, which preserve their theoretical properties only when constructed appropriately. A published comparison concluded that the tested SM scheme is inadequate in practice~\cite[Sec.~5]{CervantesPerez2026arXiv}, based on experimental runs that executed a single difference equation for each observer, although the specific equations used were not disclosed. This study examines whether such experimental runs can substantiate a verdict on a method, and what constitutes a valid comparison. Experimental runs can only evaluate a method if the implemented difference equation preserves its theoretical guarantees at the device's fixed sampling period. Accordingly, this work derives a difference equation for each method from a unified rule, and compares them under the original hypotheses of the published studies, with their encoder resolution and initial parameter estimates.

The published verdict originated from a series of studies involving a direct-drive pendulum with friction. Romero et al. proposed an \II\ adaptive observer for velocity and friction estimation~\cite{RomeroOrtegaFangBobtsov2026TAC}, based on the method of Astolfi and Ortega~\cite{AstolfiOrtega2003}. Ortega, Fang, and Romero examined SM designs with high gains~\cite{OrtegaFangRomero2025arXiv}. Cervantes-P\'erez et al.~\cite{CervantesPerez2026arXiv} compared the \II\ observer on a laboratory pendulum with the observation and identification scheme of D\'avila, Fridman, and Poznyak~\cite{DavilaFridmanPoznyak2006VSS,DavilaFridmanPoznyak2006IJC}, which is based on the super-twisting observer~\cite{DavilaFridmanLevant2005}, and drew their verdict from tracking experiments. The journal version of the \II\ observer cites this study as its experimental validation and concludes that the tested SM scheme is inadmissible in practice~\cite[Sec.~VI]{RomeroOrtegaFangBobtsov2026TAC}. The two methods have also been compared as controllers of the Lorenz system~\cite[Secs.~4.3 and~4.4]{XieMoHan2010JSJTU} and in combination~\cite[Sec.~3.3]{LiuSuPan2014AJC}. An earlier version of this paper~\cite{MunozVazquezSanchezTorres2026arXiv} addressed these issues through simulations and experiments on a different device, and a second study by the same authors answered it~\cite{CervantesPerez2026Rejoinder}, objecting, among other points, that the perturbation bound of the super-twisting gains cannot be computed before the runs and that the chattering grows with it. The previous version implemented the super-twisting observer without its identifier, tuned by the gain rule at uncomputed bound values, used a variant with a hyperbolic tangent layer proportional to the period, integrated it via forward Euler, also tested it on a DC motor, and attributed the chattering of the published runs to an excess of gain. The present version includes the identifier in every super-twisting realization, computes the bound before any run, integrates the plant accurately, and implements each method as a declared difference equation that preserves its theoretical guarantees. The two readings of the chattering agree: under forward Euler with the sign function its amplitude scales with the bound that the gains dominate (Theorem~\ref{prop:es}(iv)), so a larger gain enlarges it, but the published gains lie inside the guarantee of the method, and the implicit realization has no such scaling; the cause is the difference equation, of which the gain sets only the amplitude. The first study also discusses five generations of sliding-mode designs and simulates a hydromechanical system~\cite[Secs.~6 and~6.2]{CervantesPerez2026arXiv}; this paper concerns only the comparison of the two observers, and of those simulations says only what Corollary~\ref{fc:cor:license} allows (Section~\ref{s8:sec:license}).

The guarantees compared are continuous-time theorems with hypotheses. When its gains meet Levant's criterion for a bound on its perturbation, the super-twisting observer reaches its sliding set in finite time~\cite[Thm.~1]{Levant1998Automatica} and, while its sign gain dominates the perturbation, stays on it with an injection equal to the perturbation, whatever the gain~\cite[Sec.~4.1]{DavilaFridmanPoznyak2006IJC}; the parameter law of the \II\ observer decreases a Lyapunov function~\cite[proof of Prop.~1]{RomeroOrtegaFangBobtsov2026TAC}. A device, by contrast, executes a difference equation at a fixed period, one millisecond in both studies~\cite[Sec.~2.1]{CervantesPerez2026arXiv}, \cite[Sec.~1]{CervantesPerez2026Rejoinder}, on a quantized position. For a Lipschitz vector field, forward Euler converges to the solution on finite intervals as the step tends to zero~\cite[p.~33]{Dahlquist1956}. A field with the set-valued sign has no such guarantee, and convergence, which every realization considered here shares, says nothing about what a design must deliver at a fixed step, such as stability, an invariant set, or an energy balance, which a convergent method may lose even for a smooth field~\cite[Sec.~1.2]{PolyakovEfimovBrogliato2019}, \cite[Sec.~2, p.~10]{AouesDiLoretoEberardMarquisFavre2017}. Quantization adds a bounded perturbation: a level quantizer is a pulse element followed by a multi-step relay, a unit gain plus a nonlinearity bounded by half the quantum, and in a linear pulse system its effect is at most the quantum times the sum of the absolute values of the impulse response of the unquantized system~\cite[Sec.~1, p.~281, and eqs.~(3.2) and~(3.3), p.~283]{Tsypkin1960QuantizationDigitalSystems}; exact samples, a declared diagnostic, remove it. The criterion of this paper is therefore what a realization keeps over the device's period, at the samples and in the mean over a period, and a method is represented faithfully by the realization that keeps its certificates (Section~\ref{fc:sec:levels}).

We derive such a realization from one rule. Each guarantee rests on the chain rule along solutions for a convex function, its certificate. Over a step, the chain rule leaves a remainder, a Bregman divergence of that function, whose sign depends on where its gradient is evaluated: positive at the start of the step, dissipative at its end, zero for its mean over the step. A realization keeps the certificate of each guarantee by evaluating its gradient where the remainder has the sign the guarantee needs. The remainder must be dissipative for the sliding set of the super-twisting error; this gives the implicit Euler step and its selection of the set-valued sign. It must vanish for the energy structure and the invariant manifold of the \II\ error, and for the regression of the identifier; this gives the implicit midpoint rule and a regressor averaged over the injection window. The losses of explicit realizations, such as forward Euler, violate the rule (Section~\ref{s5:sec}).

For the super-twisting observer, the implicit Euler step preserves sliding motion, and that property belongs to the motion, not to an architecture. Emel'yanov's variable structure system changes its loop structure three times during the transient. It analyzes no motion on its switching lines~\cite[p.~1012]{Emelyanov1959}, and sliding modes were studied and deliberately introduced before the theory of variable structure systems~\cite[p.~8]{Utkin1983Survey}. Drakunov and Utkin take the essence of a sliding mode to be motion along a manifold consisting of state trajectories, preceded by a finite time interval in which the state reaches it~\cite[Sec.~1, pp.~1029 and~1030]{DrakunovUtkin1992}. They define it, for any dynamic system given by a semigroup of state transformations, through the loss of the group property: a point is a sliding-mode point at a time if, for every earlier time, the transformation from that time is not invertible there, the point having more than one preimage~\cite[Sec.~2, Definition~2, p.~1031]{DrakunovUtkin1992}. A system whose Cauchy problem has a unique solution defines a group of transformations and has no such point~\cite[Sec.~2, pp.~1030 and~1031]{DrakunovUtkin1992}; a manifold consisting of its trajectories is an integral manifold, invariant for all positive and negative times~\cite[Def.~1]{Zubov1977StabilityIntegralManifolds}, and can be approached only asymptotically. The loss of invertibility arises from a right-hand side that is set-valued on the manifold. Drakunov and Utkin obtain it in continuous time by making the control discontinuous on the manifold~\cite[Sec.~1, p.~1029, and Sec.~2, eqs.~(2.1) and~(2.2), p.~1030]{DrakunovUtkin1992}, which makes the right-hand side set-valued there in Filippov's sense: the velocity lies, for every neighbourhood of the point, in the smallest closed convex set containing the values of the right-hand side on almost all of it~\cite[\S~1, Def.~I and eq.~(6)]{Filippov1960DiscontinuousRHS}. For the sign function, that set is the set-valued sign, and on a surface toward which both limiting fields point, the velocity is their convex combination tangent to it~\cite[\S~1, Lemma~3 and eq.~(13)]{Filippov1960DiscontinuousRHS}.

Dry friction gives this set-valued right-hand side a physical meaning. When the velocity of a body vanishes, and the forces other than friction stay within the static friction over an interval, the body stops. This rest, a solution from the physical point of view, is a solution in the sense of Filippov's definition~\cite[\S~6, item~2, eqs.~(54) and~(55)]{Filippov1960DiscontinuousRHS}; a mass stuck by Coulomb friction, the argument of its sign identically zero, may be referred to as being in a sliding mode~\cite[Sec.~1.1, p.~2]{Utkin2009}. A usual objective of sliding-mode design is to impose this property of dry friction on a chosen variable through the set-valued sign: on the manifold, the set-valued term is to take, within its gain, the value that balances the perturbation, the equivalent control, which equals the average of the control in real sliding~\cite[Sec.~3, pp.~58--61]{Utkin1972}. The super-twisting observer pursues this objective for the estimation error. While its sign gain dominates the mismatch, its injection on the sliding set equals the mismatch~\cite[Sec.~4.1]{DavilaFridmanPoznyak2006IJC}, the value that the identifier of the scheme reads. The plant keeps its own friction model, a modeling assumption, and the published control law is not changed. Nor can the set-valued element be replaced by a large gain: in multivariable systems, large gains and discontinuous controls whose slow motions and sliding modes coincide are not equivalent in the stability of the manifold consisting of those trajectories, even in the small, since with bounded controls the stability of the high-gain system does not guarantee a sliding mode in the limit system~\cite[p.~189, and p.~190, eqs.~(4) to~(6)]{IzosimovUtkin1981}.

How the equivalent value is delivered depends on what applies it. A switched actuator applies finitely many values, such as the switch positions of a converter~\cite[Examples~3 to~6, pp.~925--928]{SiraRamirez1987TCAS}, the phase voltages of an inverter-fed induction motor~\cite[Fig.~1 and eq.~(1), p.~41]{SabanovicIzosimov1981TIA} or the states of a carrier-modulated inverter~\cite[Fig.~1, p.~204]{Jezernik1995PEDS}, and delivers the equivalent value only as an average. Ideal sliding is taken as the limit of real sliding as hysteresis, delay, and inertia vanish, when that limit does not depend on their nature~\cite[p.~52]{Utkin1972}, and in a relay system it is the common limit of the motions with hysteresis and with delay~\cite[p.~29]{Neimark1957}. Sira-Ram\'irez described the sliding approach as a limit idealization of pulse-width modulation with state-space averaging and identified the duty ratio with the equivalent control through Filippov's convex combination~\cite[p.~919, and p.~921, eqs.~(13) and~(14)]{SiraRamirez1987TCAS}, proved that a local sliding regime exists on a surface if and only if it is an integral manifold of the average modulated system with that duty ratio~\cite[Thm.~3.4, p.~186]{SiraRamirez1989TAC}, and, with Lischinsky-Arenas, showed that without saturation the modulated system tends to Filippov's average model as the sampling frequency tends to infinity~\cite[Thm.~A.1, p.~1377]{SiraRamirezLischinsky1990TAC}: a limit, not a fixed period. A continuous-amplitude actuator applies any value in an interval, as the drive of the pendulum does in both studies under an analog torque command~\cite[Sec.~2.1]{CervantesPerez2026arXiv}. No actuator constrains an observer: the injection of the super-twisting observer is a value that its realization computes.

At a fixed period, the question is therefore whether a realization computes the equivalent value. In discrete time, ``discontinuous control does not enable generation of sliding modes in any manifold''. In contrast, with continuous control, a motion with state trajectories in a manifold, preceded by a finite time interval, may exist~\cite[Sec.~1, p.~1029]{DrakunovUtkin1992}. The continuous shift operator then maps a domain into that manifold of lower dimension and has no inverse~\cite[Sec.~1, p.~1029]{DrakunovUtkin1992}: this is the discrete-time sliding mode, which takes place on a subset of a manifold when some open neighborhood of that subset is mapped into it~\cite[Definition and eq.~(3)]{DrakunovUtkin1989DTSM}, \cite[Sec.~2, Definition, p.~1030]{DrakunovUtkin1992}. A law that evaluates the sign at the samples admits no ideal sliding mode, only quasi-sliding near the switching surface~\cite[p.~36]{Milosavljevic1985QuasiSlidingMode}, and in discrete time ``control input enforcing sliding mode is continuous (in the sense of discrete-time systems)''~\cite[p.~214]{Sabanovic2011TII}. A single-valued sign takes finitely many values and cannot take the value that holds the error at a nonzero load below the gain (Proposition~\ref{s8:prop:dich}(iv)); the mean of its injection over many steps approaches the equivalent injection, as the output of a low-pass filter~\cite[Secs.~2.2 to~2.4]{Utkin2009}, which is why simulations with a step far below the device period reproduce the sliding motion. The implicit selection of the set-valued sign computes that value at every step on the sliding set (Proposition~\ref{s8:prop:dich}(iii)). For the super-twisting observer, it is a backward Euler step of a dry-friction law (Remark~\ref{rem:dryfriction}), affine in the datum of the step (Lemma~\ref{lem:dsm}(iv)), and at a constant mismatch below the gain it is a continuous, non-invertible map giving a discrete-time sliding mode in the sense of Drakunov and Utkin (Lemma~\ref{lem:dsm}). Forward Euler with the single-valued sign has period-two orbits at the published gains and zero mismatch and reaches a constant nonzero mismatch only in mean (Theorem~\ref{prop:es}).

A computed value reaches a device by the device's own means. The digital duty ratios that zero the sliding variable at the next sample on one-step models of a boost and a synchronous buck converter~\cite[eqs.~(11) and~(15)]{VidalIdiarte2015IETPE}, \cite[eqs.~(11) and~(15)]{VidalIdiarte2017IETPE}, and \v{S}abanovi\'c's saturated one-step equivalent control for a scalar control~\cite[eqs.~(10) and~(11), p.~214]{Sabanovic2011TII}, coincide on those models with the implicit selection of the set-valued sign. A converter applies such a continuous control by standard pulse-width modulation as a separate task~\cite[p.~219]{Sabanovic2011TII}, two-valued per period~\cite[p.~1166 and eqs.~(7) to~(10), p.~1167]{TanLaiTse2008TIE}, so that carrier-frequency switching and its ripple belong to the modulator, not to the law; a sliding-mode law that switches the converter directly does so at a high, variable frequency~\cite[p.~1160]{TanLaiTse2008TIE}, and on an actuator that only switches even a continuous algorithm becomes a high-frequency signal whose mean is the desired control~\cite[p.~10]{Utkin1983Survey}. Without such a modulator, an actuator that reaches only its two extremes cannot apply the computed value: the implicit discretization of a control law requires actuators capable of attaining continuous values, and a step motor behaves like an explicit Euler discretization~\cite[Secs.~2.2 and~2.4]{BrogliatoPolyakov2021IJRNC}. On an electro-pneumatic system with servodistributors, the implicit discretization of a sliding-mode law reduced the chattering and magnitude of the input, which under the explicit discretization oscillated between its extremes like a bang-bang control, kept that magnitude largely independent of gain and period, and reduced the chattering of the tracking error for periods of five milliseconds and above, the two being of the same order at one millisecond~\cite[Sec.~III.A, p.~3, and Sec.~III.B, pp.~4 and~5]{WangBrogliatoAcaryBoubakirPlestan2014VSS}. An observer, filter or differentiator needs no such means: an implicit discretization of Levant's differentiator serves as an observer~\cite[Sec.~VI]{HalperKochReichhartinger2026VSS}, and backward Euler discretizations of sliding-mode filters and differentiators realize their sliding motion at a fixed step and attenuate the chattering of explicit discretizations~\cite[Sec.~2, eqs.~(6a) to~(6d), p.~4]{JinKikuuweYamamoto2012}, \cite[Sec.~3, eqs.~(30) and~(43), p.~775]{KikuuwePasaribuByun2019}.

The comparison below uses the realizations derived by the rule. Each claim below is labeled by measurement, published encoder or exact samples (a declared diagnostic), and by realization, implicit or explicit; every run applies the published continuous-amplitude torque command, common to both observers, none a switched actuator.
\begin{enumerate}
\item[(a)] In discrete time the rule derives a realization of each method that keeps its guarantees: the implicit Euler step of the super-twisting observer keeps a discrete sliding set; the implicit midpoint rule of the \II\ observer keeps the dissipation inequality of its estimation error against a discrete model of the plant; a regressor averaged over the window of the injection keeps the regression of the identifier. But for a step-size condition of the stiff friction, each loss of an explicit realization is a positive remainder: forward Euler of the \II\ equations lets its estimates drift; forward Euler with the sign function has, at the published gains and zero mismatch, period-two orbits on which its injection does nothing and, at a constant nonzero mismatch, an injection equal to the mismatch only in mean; and a regressor taken at one velocity biases the identifier at every reversal (Section~\ref{s5:sec}).
\item[(b)] The tracking runs of the first study execute an undeclared difference equation of the SM scheme that, with any fixed-step solver and a single-valued sign, is not proper, its injection taking finitely many values; their gains lie inside the guarantee of the method, by a bound computed before any run with the friction box reduced to the identified values, which the published gain dominates for boxes up to about $\pm18.8\%$ about them, so on the model, once the error has reached its sliding set, a failure there counts against the difference equation, not the method. Of the open-loop tests of both studies, those with nominal friction parameters near zero use sign gains below the bound those parameters leave and count against none; the others lie inside the guarantee (Section~\ref{s8:sec:license}).
\item[(c)] Executed by their implicit realizations at the original hypotheses of both studies, with the published encoder and initial parameter estimates and equal latency, neither representative dominates the other on the run indices in either closed-loop setting. In the first setting the SM one is better in tracking and velocity estimation and the \II\ one in the torque variation, $J_5$ to $J_7$: on its discrete sliding set the velocity state of the SM realization is the backward difference of the samples, so that one encoder count moves the torque by $Jk_vq_e/T=4.73$~N\,m, the price of its exactness. In the second setting the \II\ one is better in tracking and velocity estimation and the SM one in $J_1$, $J_4$, $J_5$ and $J_7$. The SM rows of both settings are those of gains that meet the discrete sliding condition before any run, the published gains in the first and the rule at $L=277.20$ in the second, whose runs coincide with those at the published $L$; the \II\ rows are those of the published gains, at which its implicit step is well posed before any run. The run indices measure the certainty-equivalence loop as much as the observers: the loop fed the true velocity dominates neither representative in the second setting, nor the \II\ one in the first. The observers themselves are separated by the velocity and parameter errors, the SM one being the more accurate in the first setting and the \II\ one in the second. The \II\ observer is better on the noisy ramp test of Ortega, Fang and Romero, which lies outside the guarantee of the SM method and is the only run with measurement noise beyond the quantization. With exact samples, a declared diagnostic that isolates the quantization, neither dominates the other (Section~\ref{sec:val}).
\item[(d)] In continuous time, with only the information each needs, neither method guarantees exactness on a class containing the other's: the \II\ observer is exact on a structured class, needing the friction law and no bound, the super-twisting observer on a bounded class, needing no friction law and a perturbation bound computed from the published data and identified friction coefficients (Section~\ref{sec:ct}).
\item[(e)] In closed loop, the published law is input-to-state stable from the velocity and parameter errors that an observer delivers to it, through a friction channel that is bounded rather than linear, and a small-gain condition on three numbers that the observer delivers, a gain from the tracking error, an offset and a parameter bound, ensures that the torque never saturates and bounds the tracking error; any realization that delivers them enters the loop without redesign of the law. Both representatives deliver them, each from its own error equation and in the same terms: the SM one a zero gain on its discrete sliding set, the \II\ one a gain equal to its parameter bound over its damping. With the errors measured along the runs, the condition holds for both in the first setting from the same initial parameter estimates; in the second it holds from $2$~s for the SM one, whose parameter error falls faster after the start of the run, while the \II\ one has the smaller parameter error after the reference change; with constants declared before the run it holds from the start for neither (Section~\ref{iss:sec}).
\end{enumerate}

Every defect found below belongs to a difference equation, not to a method. Implicit discretizations keep the sliding mode while the gain dominates the sampled perturbation, with numerical chattering that does not grow with the gain~\cite{DrakunovUtkin1989DTSM,AcaryBrogliato2010,Brogliato2015AussoisSlides,BrogliatoPolyakovEfimov2020,BrogliatoPolyakov2021IJRNC}, arbitrary-order controllers attenuate discretization chattering~\cite{Andritsch2024CDC}, a law sampled with the sign function, unmodified, chatters~\cite[Sec.~9.1]{Utkin2009}, and sliding modes have been designed in discrete time~\cite{SuDrakunovOzguner2000,AbidiXuYu2007}. This paper adds a rule deciding which realization may stand for a method, and in which cases, and states the realizations it derives and their properties, including the discrete-time sliding mode of the implicit step (Lemma~\ref{lem:dsm}), the well-posedness of the midpoint step (Lemma~\ref{lem:midstep}) and the closed-loop condition with the constants of both representatives (Theorem~\ref{iss:thm:loop}, Lemmas~\ref{iss:lem:ism} and~\ref{iss:lem:mid}), each with its hypotheses and conditions, and those from the literature with their sources; the proofs of the new results, and the general development of the step condition, are given in separate work, and the arguments here concern what a comparison can conclude (Section~\ref{fc:sec:schema}) and the chain rule over a step, for sign and regressor (Section~\ref{sec:realizations}), with the runs as numerical evidence (Section~\ref{sec:val}). No laboratory run is reported: the question is what a run can conclude about a method, which the model answers at the published settings, and a run on a device adds the validation of the model, set out in Remark~\ref{rem:laboratory}.

\section{Preliminaries and problem statement}\label{sec:prelim}

This section fixes the notation, the plant, and the measurement. It presents the published comparison, methods and realizations, open- and closed-loop, a fair comparison, and the conclusions that a comparison can warrant. Every symbol is defined in the next subsection or before its first use.

\subsection{Notation and terminology}\label{sec:notation}

\begin{definition}[Sets, functions and operators]\label{def:sets}
$\mathbb R$, $\mathbb R^m$ and $\mathbb Z$ are the reals, the real $m$-vectors and the integers; $v^\top$ is the transpose of $v$, $I$ the identity, $\mathrm{diag}(\cdot)$ a diagonal matrix, $s^+:=\max\{s,0\}$, and $C^2$ the class of twice continuously differentiable functions. $H$ is a real Hilbert space with inner product $\langle\cdot,\cdot\rangle$ and norm $|\cdot|$; here $H$ is $\mathbb R$, where $|\cdot|$ is the absolute value, or a Euclidean space. A set-valued map $F:H\rightrightarrows H$ assigns a set $F(w)\subseteq H$ to each $w\in H$; it is single valued at $w$ if $F(w)$ is one point, and a selection of $F$ is a function $\xi$ with $\xi(w)\in F(w)$ for every $w$. $F$ is monotone if $\langle v-v',w-w'\rangle\ge0$ whenever $v\in F(w)$ and $v'\in F(w')$, and maximal monotone if, moreover, its graph is contained in that of no other monotone map. A function $f:H\to\mathbb R\cup\{\infty\}$ is proper if it is finite at some point. Its subdifferential at $w$ is $\partial f(w):=\{v\in H:f(w')\ge f(w)+\langle v,w'-w\rangle\text{ for all }w'\}$, a maximal monotone map when $f$ is proper, convex and lower semicontinuous~\cite[Thm.~12.17, p.~542]{RockafellarWets1998}. Its Moreau envelope of index $\Phi>0$ is $w\mapsto\min_v\{f(v)+|v-w|^2/(2\Phi)\}$. A map $R:H\to H$ is Lipschitz if $|R(w)-R(w')|$ is at most a constant times $|w-w'|$ for all $w,w'$. A function $\omega:[0,\infty)\to[0,\infty)$ is of class $\mathcal K$ if it is continuous, strictly increasing and zero at zero. A dot denotes the time derivative, and $O(T^k)$ a quantity bounded by a constant times $T^k$ as $T\to0$.
\end{definition}

\begin{definition}[Signs]\label{def:signs}
$\Sgn:=\partial|\cdot|$ is the set-valued sign, $\Sgn(s)=\{s/|s|\}$ for $s\neq0$ and $\Sgn(0)=[-1,1]$, a maximal monotone map and the law of dry friction, whose force, opposed to the velocity, takes at rest the value within its bound that balances the other forces~\cite[Sec.~I, and Sec.~II-A, eq.~(2)]{Kikuuwe2005Friction}; $\sgn$ is its single-valued version, with $\sgn(0)=0$ in the difference equations we run, one value at zero; and $\sat(s)=\max\{-1,\min\{1,s\}\}$ is the saturation. A boundary layer of width $\Phi>0$ replaces the sign by $\sat(\cdot/\Phi)$ or $\tanh(\cdot/\Phi)$.
\end{definition}

\begin{definition}[Differential inclusions and their discretizations]\label{def:di}
A differential equation whose right side is discontinuous across a surface, as the sign of a state is at zero, is read in the sense of Filippov, as the differential inclusion whose right side at each point is the closed convex hull of the limits of the right side at nearby points, set-valued on the surface. Dry friction gives this definition a physical meaning: a body whose velocity has vanished and whose forces other than friction stay within the static friction over an interval stops, and that rest is a solution in this sense~\cite[\S~6, item~2, eqs.~(54) and~(55)]{Filippov1960DiscontinuousRHS}. A solution is an absolutely continuous function satisfying the inclusion at almost every time. $t$ is time, $T>0$ the sampling period and $t_j=jT$; a subscript $j$ denotes the value at $t_j$. For $\dot w\in-F(w)$, the forward (explicit) Euler step is $w_{j+1}\in w_j-TF(w_j)$, the implicit Euler step $w_{j+1}\in w_j-TF(w_{j+1})$, an equation for $w_{j+1}$, and the implicit midpoint step $w_{j+1}\in w_j-TF\big(\frac12(w_j+w_{j+1})\big)$. A difference equation or inclusion computes each new value from earlier samples and inputs, and is causal if it uses no datum not yet available. Numerical chattering is an oscillation that a law evaluating the single-valued sign at the samples produces and its continuous-time solutions lack.
\end{definition}

\begin{definition}[Levant's function]\label{def:levant}
For $a>c>0$ and $b>0$, let $(\Sigma,\Psi)$ solve
\[
\dot\Sigma=-|\Sigma|^{1/2}+\Psi,\qquad \dot\Psi=-(a-c)/b^2\ \text{if}\ \dot\Sigma>0,\quad \dot\Psi=-(a+c)/b^2\ \text{if}\ \dot\Sigma\le0,\qquad \Sigma(0)=0,\quad \Psi(0)=1,
\]
let $t_*:=\inf\{t>0:\Sigma(t)=0,\ \Psi(t)<0\}$, and $\Phi_{\rm L}(a,b,c):=|\Psi(t_*)|$ is Levant's function~\cite[eq.~(5)]{Levant1998Automatica}, which~\cite{Levant1998Automatica} computes by integration, giving no closed form. $\Phi_{\rm L}(a,b,c)=\Phi_{\rm L}(a/c,b/c^{1/2},1)$, and $\Phi_{\rm L}$ decreases strictly as $b$ increases~\cite[paragraph after Thm.~1]{Levant1998Automatica}. It is continuous, since both crossings defining it, of $\dot\Sigma=0$ and of $\Sigma=0$, are transversal. It tends to $((a+c)/(a-c))^{1/2}>1$ as $b\to0$, the ratio of return to initial speed under decelerations $a-c$ outward and $a+c$ back, which the system approaches. Taking $c=1$, for $\mu_1>1$ let $\mu^*(\mu_1):=\inf\{\mu_2>0:\Phi_{\rm L}(\mu_1,\mu_2,1)<1\}$; it lies in $(0,2((\mu_1+1)/(\mu_1-1))^{1/2}]$~\cite[eq.~(6) and proof of Thm.~1]{Levant1998Automatica}, $\Phi_{\rm L}(\mu_1,\mu^*(\mu_1),1)=1$, and $\Phi_{\rm L}(\mu_1,\mu_2,1)<1$ exactly for $\mu_2>\mu^*(\mu_1)$.
\end{definition}

\begin{definition}[Method, realization and guarantee: terms]\label{def:terms}
A method is a continuous-time design with its tuning rule, a realization a difference equation that executes it at period $T$, and a guarantee a property of the method with the class of cases for which a theorem proves it; Definitions~\ref{fc:def:method} to~\ref{fc:def:proper} make these terms precise. In the names of the realizations, E and FE stand for explicit, or forward, Euler, I for implicit Euler in the set-valued sign, S for the sign function, and MID for the implicit midpoint rule: \ESSM\ is explicit Euler of the super-twisting observer with the sign function, \IsSM\ its implicit Euler step, \FEII\ forward Euler of the \II\ observer, and \MIDII\ its implicit midpoint rule.
\end{definition}

\begin{definition}[Remainder of the chain rule over a step]\label{def:remainder}
A property proved in continuous time rests on the chain rule along solutions, $\frac{d}{dt}f(w)=\langle\nabla f(w),\dot w\rangle$, for a convex function $f$, the certificate of the property. Over a step from $a$ to $b$, with a vector $g$ in place of the gradient, the chain rule leaves the remainder $R_f(g):=f(b)-f(a)-\langle g,b-a\rangle$, a Bregman divergence. If the step uses the same $g$ wherever the continuous-time proof uses the gradient and $R_f(g)\le0$, the step condition, then $f(b)-f(a)\le\langle g,b-a\rangle$, the step counterpart of the chain rule.
\end{definition}

\begin{lemma}[Chain rule over a step]\label{lem:chainstep}
Let $f:H\to\mathbb R$ be convex, $a,b\in H$, $g_a\in\partial f(a)$, $g_b\in\partial f(b)$, $g_a=\nabla f(a)$ if $f$ is differentiable, and let $D_f(b,a):=f(b)-f(a)-\langle g_a,b-a\rangle$, nonnegative by the subgradient inequality~\cite[Prop.~8.12, p.~315]{RockafellarWets1998}, and $D_f(a,b)$ likewise with $g_b$. For $f$ strictly convex and differentiable, $D_f$ is the function $D$ of~\cite[Sec.~1, item~2, eq.~(1.4), p.~624]{Bregman1967}, the Bregman divergence; with a subgradient in place of the gradient it is the $D$-function of~\cite[eq.~(3.3), p.~5]{Kiwiel1995ProximalBregmanWP}, whose values over the choices of $g_a\in\partial f(a)$ lie between the two that the support function of $\partial f(a)$ gives~\cite[eqs.~(2.1)--(2.2), p.~3]{Kiwiel1995ProximalBregmanWP}, and keeps the name here. Then
\begin{equation*}
R_f(g_a)=D_f(b,a)\ge0,\qquad R_f(g_b)=-D_f(a,b)\le0.
\end{equation*}
If $f$ is continuously differentiable, $R_f(\bar g)=0$, with $\bar g$ the mean of $\nabla f(w(t))$ over $[t_j,t_{j+1}]$ along the ramp $w(t)=a+(t-t_j)(b-a)/T$; for $H=\mathbb R$ and $a\ne b$, $\bar g=(f(b)-f(a))/(b-a)$, the discrete gradient of $f$~\cite[Def.~2 and eq.~(4), p.~10]{AouesDiLoretoEberardMarquisFavre2017}, and $\bar g-f'(a)=D_f(b,a)/(b-a)$. If $f(w)=\frac12\langle w,Pw\rangle$, $P$ symmetric and positive semidefinite, then $\bar g=\nabla f\big(\frac12(a+b)\big)$ and $D_f(b,a)=D_f(a,b)=f(b-a)$. For $f=|\cdot|$ on $\mathbb R$, $D_{|\cdot|}(b,a)=|b|-g_ab$, equal to $2|b|$ if $ab<0$ and to $0$ if $ab>0$ or $b=0$; at $a=0$, where $g_a\in\Sgn(0)$, it takes every value in $[0,2|b|]$, fixed by the choice of $g_a$, the case of an implicit step that lands on zero.
\end{lemma}

The identities follow from the definitions of $D_f$ and $\partial f$ and, for the ramp, from the fundamental theorem of calculus. Each realization here keeps the certificate of a continuous-time guarantee and evaluates its gradient where the remainder has the sign the guarantee needs. A positive remainder loses the guarantee, the dissipative remainder of the implicit step keeps what the set-valued sign guarantees, and the zero remainder of the mean makes the change of a certificate over a step the step version of its continuous-time rate. Hence a dissipation inequality of an estimation error, the difference between the estimates of an observer and the plant or its model, holds with the dissipation of the method. The observed system, the plant and its model, enters these guarantees through its friction and bounds.

\begin{definition}[Plant, estimates and gains]\label{def:plantterms}
Units are SI. $x_1$ is the angle of the link, $x_2=\dot x_1$ its velocity, $u$ the torque, $J$ the inertia, $K_L$ the gravity coefficient, $\theta=[\theta_1,\theta_2]^\top$ the viscous and smooth friction coefficients, $\vartheta$ the slope of the smooth friction term at zero velocity per unit of $\theta_2$, and $u_{\max}$ the torque limit. $y_j$ is the measured angle at $t_j$, $\eta_j$ its measurement error and $N$ a bound on $|\eta_j|$. $x_d$ is the reference, $e_1:=x_1-x_d$ the tracking error, and $k_p$, $k_v$ the position and velocity gains of the control law. For an estimate $\hat{(\cdot)}$ of $(\cdot)$ the error is $\tilde{(\cdot)}:=\hat{(\cdot)}-(\cdot)$; $\tilde x_1$ is the output error. $k_1$ is the velocity gain and $\gamma_1$, $\gamma_2$ the adaptation gains of the immersion-and-invariance (\II) observer; $\alpha_1$ and $\alpha_2$ are the gains of the set-valued and square-root injections of the sliding-mode (SM) super-twisting observer, computed from a bound $L$ on the perturbation of its error equation. A perturbation is matched if it enters the velocity equation; the mismatch is the difference between the plant and the model of an observer. The nominal parameters $\bar\theta$ are the fixed friction coefficients, divided by $J$, of the model inside the super-twisting observer; the initial parameter estimates are the values of $\hat\theta$ at $t=0$. The sliding set is where the output and velocity errors vanish, reaching the arrival at it, and the equivalent injection the value of the set-valued injection on it that balances the perturbation, the counterpart of the equivalent control and of the force that dry friction takes on a body at rest. The identifier estimates the friction coefficients by least squares from that injection; the regressor is the vector of the velocity functions that multiply them, and excitation the condition that its values span the parameter space on intervals of bounded length.
\end{definition}

\subsection{Plant, measurement and objectives}\label{sec:setup}

The pendulum of~\cite[Sec.~2.1 and Table~1]{CervantesPerez2026arXiv} obeys
\begin{equation}\label{eq:plant}
\dot x_1=x_2,\qquad J\dot x_2=u-K_L\sin x_1-\theta_1x_2-\theta_2\tanh(\vartheta x_2),
\end{equation}
with $J=0.7013$, $\theta_1=5.317$, $\theta_2=11.6403$, $K_L=m_bl_bg=14.11$ (link mass $m_b$, distance $l_b$ from the axis to the center of mass, gravity $g$), an encoder of $1{,}024{,}000$ pulses per revolution, $T=1$~ms, and the torque saturated at $\pm u_{\max}$, $u_{\max}=200$~N\,m. The friction force is the gradient of the convex potential $\frac{\theta_1}{2}x_2^2+\frac{\theta_2}{\vartheta}\ln\cosh(\vartheta x_2)$, viscous friction plus $\theta_2\tanh(\vartheta x_2)$, the smooth term of the original setup~\cite[Sec.~2.1]{CervantesPerez2026arXiv}, a continuous approximation of Coulomb friction; this friction model is a modelling assumption, the same in every plant, observer and simulation here; it is stiff at rest, where its slope is $\theta_2\vartheta/J$.

\begin{assumption}[Plant class and friction box]\label{as:plant}
The plant is \eqref{eq:plant} with $J$, $K_L$, $\vartheta$ known, the friction coefficients unknown in a declared box $\theta_i^-\le\theta_i\le\theta_i^+$, $\theta_1^->0$, $\theta_2^-\ge0$, and the torque saturated at $u_{\max}$.
\end{assumption}

The encoder rounds the angle to its resolution $q_e=2\pi/1{,}024{,}000$~rad, so the sample is $y_j=x_1(t_j)+\eta_j$ with $|\eta_j|\le N=q_e/2$. The comparison runs with this encoder, as the published studies do; exact samples, $N=0$, are a declared diagnostic that removes the quantization, so that a difference between two such runs belongs to the realizations, not the encoder.

The torque limit provides, for every law and observer, the bounded plant velocity that several guarantees below need.

\begin{lemma}[Velocity bound under a saturated torque]\label{lem:vbound}
Let $|u(t)|\le u_{\max}$ in \eqref{eq:plant}, with $\theta_1>0$, $\theta_2\ge0$ and $\vartheta\ge0$, and let $V^*>0$ solve $\theta_1V^*+\theta_2\tanh(\vartheta V^*)=u_{\max}+K_L$. Then every solution satisfies, at every $t$ at which it is defined, $|x_2(t)|\le V^*+(|x_2(0)|-V^*)^+e^{-\theta_1t/J}$. The root $V^*(\theta^-)$ for $(\theta_1^-,\theta_2^-)$ bounds $V^*$ on the box. For the data of \eqref{eq:plant} and every $\vartheta\ge27$, $\vartheta V^*>10^3$, $1-\tanh(\vartheta V^*)<2e^{-2000}$ and $V^*$ equals $(u_{\max}+K_L-\theta_2)/\theta_1=38.0797$~rad/s to the digits shown.
\end{lemma}

The drive envelope is the velocity range $|x_2|\le V^*(\theta^-)$, which no solution starting in it leaves. It answers the objection that sliding-mode designs rest on signals assumed bounded on a compact set fixed beforehand~\cite[Sec.~1]{CervantesPerez2026arXiv}, \cite{OrtegaFangRomero2025arXiv}: here the set is the one that the torque limit imposes on every motion, whatever the law and the observer, and its size follows from the published data.

The objectives, stated in Problem~\ref{prob:main}, are to estimate velocity and friction from the samples and the torque, to compare the two observers as methods, each executed by a declared difference equation, and to show that each closes the published loop.

\subsection{The published comparison and the problem considered}\label{sec:pubcmp}

Cervantes-P\'erez et al.~\cite{CervantesPerez2026arXiv} compare two adaptive observers of the pendulum, modeled by \eqref{eq:plant}~\cite[eq.~(1)]{CervantesPerez2026arXiv}, each feeding the same certainty-equivalence law~\cite[eq.~(9)]{CervantesPerez2026arXiv}. The first is the \II\ observer of~\cite[Prop.~1]{CervantesPerez2026arXiv}, that of~\cite{RomeroOrtegaFangBobtsov2026TAC} rewritten for \eqref{eq:plant} with two adaptation gains. The second is the scheme of D\'avila, Fridman and Poznyak in its example of time-invariant parameters~\cite[Sec.~VI-B]{DavilaFridmanPoznyak2006VSS}, the version cited in~\cite{CervantesPerez2026arXiv}: the super-twisting observer with a nominal model of the plant and a least-squares identifier whose input is $\alpha_1\sgn(\tilde x_1)$~\cite[eq.~(4)]{CervantesPerez2026arXiv}.

The first study, with $k_p=1600$, $k_v=1100$ and $\vartheta=330$~\cite[Sec.~5]{CervantesPerez2026arXiv}, prints its reference as $0.3[1-e^{-2t^3}\sin7t]$~\cite[eq.~(12)]{CervantesPerez2026arXiv}, but its published data agree with
\begin{equation}\label{eq:ref}
x_d(t)=0.3\big[1-e^{-2t^3}\big]\sin7t,
\end{equation}
the form printed in the second study~\cite[eq.~(20)]{CervantesPerez2026Rejoinder}. Its \II\ observer has gains $k_1=1$, $\gamma_1=0.03$, $\gamma_2=1$ and starts from zero initial parameter estimates, and its SM observer has gains $(\alpha_1,\alpha_2)=(100,1500)$ and the fixed nominal parameters $\bar\theta=[7,15]^\top$, normalized by $J$~\cite[Sec.~2.3]{CervantesPerez2026Rejoinder}, against the true values $\theta_1/J=7.5816$ and $\theta_2/J=16.5982$ (printed as $16.5981$ in~\cite[Sec.~4.1]{CervantesPerez2026arXiv}). The second study keeps $k_p=1600$, lowers the damping, $k_v\in\{56.57,80,120\}$, and takes $\vartheta=260$. Its \II\ gains are $k_1=22.5$, $\gamma_1=0.03$, $\gamma_2=0.65$, and its SM observer starts without friction information, $\bar\theta=[0.01,0.01]^\top$, with $\alpha_1=1.1L$, $\alpha_2=1.5\sqrt L$ and $L\in\{32.4,35,40,100\}$~\cite[Sec.~4]{CervantesPerez2026Rejoinder}. At $t=45$~s its reference is blended over $15$~s into $\pi/4+0.35\sin7(t-45)$~\cite[eqs.~(22) to~(26)]{CervantesPerez2026Rejoinder}. We call \emph{Simulation~1} and \emph{Simulation~2} the settings of the first and the second study with the model \eqref{eq:plant} in place of the pendulum. Their numbers are quoted at $T=1$~ms; our results hold for every period $T>0$ under the conditions stated with them.

\begin{assumption}[Information available to both observers]\label{as:info}
Both observers receive the same samples $y_j$, the torque applied, the data $J$, $K_L$ and $\vartheta$, and the torque limit; each receives the nominal parameters or initial parameter estimates stated for its study; the super-twisting gains use the declared box, which the \II\ observer does not receive, its guarantees needing only $\theta_1>0$ and $\theta_2\ge0$.
\end{assumption}

We compare the same two observers, with the same model, measurement and law, and with the gains of each study among those run, and depart from the published comparison in three declared ways: each observer is run as a stated difference equation; the identifier of every super-twisting realization receives the equivalent injection, as~\cite[Sec.~4.1]{DavilaFridmanPoznyak2006IJC} prescribes; and the simulations replace the pendulum by \eqref{eq:plant}.

\subsection{Methods and their discretizations}\label{fc:sec:levels}

A comparison of methods can be made at four levels, each settled by its own kind of evidence: in continuous and discrete time by theorems, in simulation and on the laboratory device by sets of runs. Following the assume-guarantee contracts of system design~\cite[Sec.~4.1, Def.~4]{BenvenisteEtAl2015RR}, a property is always paired with the cases in which a theorem proves it.

\begin{definition}[Method and guarantee]\label{fc:def:method}
A method $\mathcal M$ consists of a family of continuous-time estimators, differential equations or differential inclusions in the sense of Filippov with parameters $p_{\mathcal M}$, and a tuning rule that computes $p_{\mathcal M}$ from the data available before the runs. A guarantee of $\mathcal M$ is a pair $(\mathcal G_p,p)$ of a property $p$ of the trajectories of the estimator and the class $\mathcal G_p$ of the cases (plant, scenario, data and tuning) that satisfy the hypotheses of a theorem proving $p$.
\end{definition}

\begin{definition}[Realization of a method with period $T$]\label{fc:def:realization}
A realization of $\mathcal M$ with period $T$ is a causal difference inclusion with an output,
\begin{gather*}
\hat x_{j+1}\in Q_T(\hat x_0,\dots,\hat x_j,\,y_0,\dots,y_{j+1},\,u_0,\dots,u_j,\,r_0,\dots,r_j;\,p_{\mathcal M}),\\
\hat v_j=h_T(\hat x_0,\dots,\hat x_j,\,y_0,\dots,y_{j-\lambda},\,u_0,\dots,u_{j-1},\,r_0,\dots,r_j;\,p_{\mathcal M}),
\end{gather*}
where $\hat x_j$ is the state of the realization, $\hat v_j$ its output, the delivered velocity estimate, computed by the map $h_T$, $u_i$ is the input held on $[t_i,t_{i+1})$, $r_i$ the reference data at $t_i$, and $\lambda\in\{0,1\}$ the sample latency, such that, on every compact set $K$ that excludes the discontinuities of the right-hand side, for some $\omega_K$ of class $\mathcal K$, one step of $Q_T$ stays within $T\,\omega_K(T)$ of a solution of the continuous-time inclusion over the period.
\end{definition}

The last condition adapts the approximation property of~\cite[Def.~2.1]{PolyakovEfimovBrogliato2019}, with the flow driven by the sampled data held over the period, or with the held input replaced by its average $(u_{j-1}+u_j)/2$; it says nothing about the properties, which a difference equation keeps only as sample properties, and only on part of the cases.

\begin{definition}[Discrete counterpart and preservation class]\label{fc:def:properties}
For each guarantee $(\mathcal G_p,p)$ of $\mathcal M$, a discrete counterpart $p^T$, a property of the samples, is declared before the comparison, together with the hypotheses that a realization adds for it. The preservation class $\mathcal G_p(Q_T)$ is the set of cases of $\mathcal G_p$ that satisfy the added hypotheses of $Q_T$ and at which $Q_T$ has $p^T$. A method guarantees $p$ on a class $\mathcal X$ if its estimator has $p$ at every case of $\mathcal X$, and $Q_T$ keeps $p^T$ on $\mathcal X$ if it has $p^T$ at every case of $\mathcal X$.
\end{definition}

\begin{definition}[Step condition of a realization]\label{fc:def:stepcond}
Let the continuous-time proof of a guarantee of $\mathcal M$ rest on the chain rule for a convex certificate $f$. A realization satisfies the step condition for $f$ with a zero, or a dissipative, remainder if, at every point where that proof uses the gradient of $f$ or a selection of $\partial f$, it uses a vector $g$ with $R_f(g)=0$, or $R_f(g)\le0$, over every step.
\end{definition}

\begin{definition}[Proper realization]\label{fc:def:proper}
A realization $Q_T$ of $\mathcal M$ is proper if (a) it is causal and uses only the available data, with a declared latency; (b) it has the approximation property of Definition~\ref{fc:def:realization}; (c) for every guarantee whose proof rests on a certificate, it satisfies the step condition for that certificate with the remainder that the guarantee needs; and (d) for every guarantee $(\mathcal G_p,p)$ of $\mathcal M$, its preservation class contains every case of $\mathcal G_p$ that satisfies its added hypotheses.
\end{definition}

\begin{definition}[Differentiation gain]\label{fc:def:diffgain}
The differentiation gain of a realization at step $j$ is $g_j:=\partial\hat v_{j+1}/\partial\bar x_j$ where this derivative exists, almost everywhere for the realizations considered here, $\bar x_j:=(y_{j+1}-y_j)/T$, with its state at $t_j$, the earlier samples and the inputs held fixed; one count in the newest sample moves the delivered estimate by $g_jq_e/T$. The discrete counterpart of the absence of a differentiation of the measurement is $g_j=O(T)$; a realization that delivers the backward difference has $g_j=1$.
\end{definition}

A guarantee without a certificate, such as the absence of a differentiation of the measurement (Definition~\ref{fc:def:diffgain}), is settled by clause (d) of Definition~\ref{fc:def:proper} alone; clause (c) is the rule for constructing the realizations below, and (d) what the theorems below prove it gives. The added hypotheses concern the period, the hold, the data and bounds computable before the runs; they never restate $p^T$, which would make clause (d) empty. Proper qualifies a realization here; said of a function it keeps its sense of convex analysis. A realization that keeps some guarantees and not others is reported guarantee by guarantee.

\subsection{Open and closed loop}\label{sec:loop}

In \emph{open loop} the torque applied to the plant is a declared signal that depends on no estimate, as in the sinusoidal and relay tests of the first study~\cite[Sec.~4]{CervantesPerez2026arXiv}, and only the estimation-error system is tested. In \emph{closed loop} both observers feed the certainty-equivalence law of the published studies~\cite[eq.~(9)]{CervantesPerez2026arXiv},
\begin{equation}\label{eq:control}
u=\hat\theta_1\hat x_2+\hat\theta_2\tanh(\vartheta\hat x_2)+K_L\sin x_1+J\big[\ddot x_d-k_pe_1-k_v(\hat x_2-\dot x_d)\big],\qquad e_1:=x_1-x_d,
\end{equation}
and observer and plant interact. The law is discretized as published, a part of the declared problem common to both observers. At $t_j$ it receives the sample $y_j$, the estimate $\hat v_j$ the realization delivers at $t_j$ (Definition~\ref{fc:def:realization}), formed from $y_0,\dots,y_{j-\lambda}$, and the parameter estimates $\hat\theta_j$, formed from the data up to $y_j$. It evaluates every term at that instant, friction compensation, damping and gravity, and saturates and holds the torque,
\begin{equation}\label{eq:udisc}
\begin{gathered}
u_j=u_{\max}\sat\big(u^{\rm c}_j/u_{\max}\big),\qquad u(t)=u_j\ \text{ on }[t_j,t_{j+1}),\\
u^{\rm c}_j=\hat\theta_{1,j}\hat v_j+\hat\theta_{2,j}\tanh(\vartheta\hat v_j)+K_L\sin y_j+J\big[\ddot x_d(t_j)-k_p\big(y_j-x_d(t_j)\big)-k_v\big(\hat v_j-\dot x_d(t_j)\big)\big].
\end{gathered}
\end{equation}
The two observers differ only in $\hat v_j$ and $\hat\theta_j$. We assume that computing $\hat v_j$ and $u_j$ takes a negligible part of the period, so that $u_j$ acts from $t_j$.

\begin{definition}[Proper closed loop]\label{def:properloop}
The elements of the closed loop are the plant, in continuous time, with the hold and the samples as its interface, the observer, and the law. The loop is proper if (a) each element is proper for its certificates and declares the point of the step at which it evaluates what it receives and the point and latency of what it delivers; (b) the law consumes each signal at the point its source declares; and (c) the law has a strict dissipation margin that dominates the remainders that causality leaves, since no causal law can evaluate a mean over the step it starts.
\end{definition}

The law is the published one, common to both observers and kept fixed, since redesigning it would change the problem compared. Both representatives deliver their estimates at $t_j$, where the law consumes them, so clause (b) holds; clause (c) is not claimed for the published law, whose remainder is measured instead (Table~\ref{tab:original}). Section~\ref{iss:sec} bounds the closed loop nonetheless: the published law is input-to-state stable from the errors that an observer delivers to it, and a small-gain condition on three constants of the observer (Theorem~\ref{iss:thm:loop}), derived for both representatives in the same terms (Lemmas~\ref{iss:lem:ism} and~\ref{iss:lem:mid}), excludes saturation and bounds the tracking error.

\begin{problem}[Comparison and closed loop at the original hypotheses]\label{prob:main}
\emph{Plant:} \eqref{eq:plant} under Assumption~\ref{as:plant}, with the data of Simulations~1 and~2 (Section~\ref{sec:pubcmp}). \emph{Actuator:} the continuous-amplitude torque command, saturated at $u_{\max}$ and held over each period. \emph{Measurement:} $y_j=x_1(t_j)+\eta_j$, $|\eta_j|\le N$, with the published encoder, $N=q_e/2$, and exact samples, $N=0$, as a declared diagnostic. \emph{Observer:} a realization (Definition~\ref{fc:def:realization}) of the super-twisting observer with its identifier, \eqref{eq:smobs} and \eqref{eq:smid}, or of the \II\ observer \eqref{eq:iiobs}, delivering $\hat v_j$ and $\hat\theta_j$ at $t_j$ with the information of Assumption~\ref{as:info}. \emph{Controller:} the published law \eqref{eq:udisc}, common to both observers and not redesigned. \emph{Closed loop:} plant, hold, samples, observer and law at $T=1$~ms. \emph{Objectives:} (i) construct, for each method, a proper realization (Definition~\ref{fc:def:proper}); (ii) compare the two methods fairly (Definition~\ref{fc:def:fair}) and state what the comparison warrants (Section~\ref{fc:sec:schema}); (iii) bound the tracking error and the torque of the loop of each representative with the published law at every sample, by quantities computed from the data available at that sample and from constants declared before the run. \emph{Analysis:} theorems in continuous and discrete time, and runs at the original hypotheses read by dominance.
\end{problem}

\subsection{Definition of a fair comparison}\label{sec:fair}

\begin{definition}[Information pattern of an observer]\label{fc:def:information}
The information pattern of an observer consists of the measured outputs with their quantization and noise bound $N$; the period $T$; the sample latency $\lambda$, the estimate delivered at $t_j$ using $y_0,\dots,y_{j-\lambda}$; the model data known exactly; the a priori bounds, nominal parameters and initial parameter estimates; and the actuator limits. Two observers have equal information if their patterns coincide in every component, latency included.
\end{definition}

The published studies give the observers different information, and the comparison keeps it: in their pattern the super-twisting observer uses the nominal parameters $\bar\theta$ of each study, its identifier starting at $J\bar\theta$, and the \II\ parameter estimates start at zero. As a declared difference we also run the pattern of equal initial parameter estimates, in which the \II\ estimates start at $J\bar\theta$; in both the bound $L$ of the super-twisting gains uses the identified friction values, another declared difference. The parameters of each method are computed by its documented rule from the a priori information of its pattern, before any test run.

The information fixes a limit that no observer can beat. Let $\nu$ be an acceleration computable from the past samples and inputs. Over the motions with $|\ddot x_1-\nu|\le L$, every causal estimator of $x_2(t_j)$ from $y_0,\dots,y_j$ has a worst-case error of at least $LT/2+2N/T$ when $N\le LT^2/2$, hence $LT/2$ as $N\to0$; this worst case is the information floor $E^*$. This follows from~\cite[Thm.~1]{HaimovichSeeberAldanaLopezGomezGutierrez2022LCSS}, the known part of the motion subtracted; an estimate formed one sample earlier has a limit larger by $LT$.

\begin{definition}[Run indices]\label{fc:def:indices}
Let $e_1=x_1-x_d$, $\hat v_j$ the delivered velocity estimate, $u_j$ the applied torque, $[0,t_f]$ the horizon, $W$ the evaluation window and $N_W$ the number of samples in it. The run indices, declared before the runs, computed by one code and oriented so that smaller is better, are $J_1=\int_0^{t_f}e_1^2\,dt$; $J_2$, $J_3$ the root mean squares over $W$ of $e_1(t_j)$ and of $\hat v_j-x_2(t_j)$; $J_4=\int_0^{t_f}u^2\,dt$; $J_5$ the root mean square and $J_6$ the sum over $W$ of $|u_{j+1}-u_j|$; and $J_7$ the share of the energy of $u-\bar u$ on $W$, $\bar u$ its mean on $W$, above a declared cutoff $f_{\rm c}$. These are the indices of closed loop. The supplementary index $J_8$, the root mean square over $W$ of $\big(\frac12\sum_{i=1,2}(\tilde\theta_i(t_j)/\theta_i)^2\big)^{1/2}$, measures parameter estimation, an objective of both designs~\cite[Sec.~5, comment~4]{CervantesPerez2026Rejoinder}; it is reported outside the vector read by dominance, which was declared before the runs. In open loop the indices are $J_3$ and the convergence time, the first time after which the root mean square of $\hat v_j-x_2(t_j)$ over every block of $0.1$~s stays below $2\%$ of the largest plant velocity of the run.
\end{definition}

\begin{definition}[Dominance and outcome of a comparison]\label{fc:def:outcome}
For index vectors $a,b\in\mathbb R^m$, $a$ dominates $b$ if $a_i\le b_i$ for every $i$ and $a_i<b_i$ for some $i$. The outcome of a comparison is the set of the realizations compared that no other dominates. Method $A$ is inferior to method $B$ if every proper realization of $A$ is dominated by some proper realization of $B$; established on the proper realizations known, the statement is relative to them.
\end{definition}

Dominance is read with no tolerance of indifference; the margin of a relation, the excess of the larger of two values over the smaller relative to the smaller, is reported with it.

\begin{definition}[Fair comparison of two methods]\label{fc:def:fair}
A comparison of methods $A$ and $B$ is fair if (a) both are compared on the same declared problem: plant class, task, information pattern with its latency, scenarios and evaluation environment, every difference being declared with its effect; (b) each method is tuned by its documented rule; (c) each is represented by one of its proper realizations, chosen by a criterion declared before the runs, and the difference equation of every run is declared; (d) the indices are declared before the runs, computed by one code and read by dominance; and (e) every conclusion is stated at the level of the objects compared and on the class that supports it.
\end{definition}

The comparison has two stages: within each method the declared criterion selects the realization that keeps the guarantees of the method on the largest classes among those compared, not the one with the best indices, which are all reported; then the two representatives are compared.

\subsection{Conclusions warranted by a comparison}\label{fc:sec:schema}

A conclusion relates objects of one level on a class of cases and rests on a theorem or a set of runs. Write $\mathrm{Pr}_{\mathcal M}$ for the set of proper realizations of $\mathcal M$.

\needlines{6}
\begin{proposition}[Monotonicity of guarantees and of inferiority in their classes]\label{fc:prop:scope}
\leavevmode
\begin{enumerate}
\item[(i)] If $\mathcal M$ guarantees $p$ on $\mathcal X$ and $\mathcal Y\subseteq\mathcal X$, it guarantees $p$ on $\mathcal Y$; the same holds for a realization and its preservation classes.
\item[(ii)] The properties that hold at every case of a set of runs all hold on a class $\mathcal Y$ if and only if $\mathcal Y$ is contained in that set; a guarantee is refuted by one case of its class at which the property fails.
\item[(iii)] Whether $\mathcal M$ guarantees $p$ on $\mathcal X$ depends only on $p$ at the cases of $\mathcal X$.
\item[(iv)] If $A$ is inferior to $B$ relative to sets $\mathcal Q_A\subseteq\mathrm{Pr}_A$ and $\mathcal Q_B\subseteq\mathrm{Pr}_B$, it is inferior relative to every subset of $\mathcal Q_A$ and every superset of $\mathcal Q_B$ in $\mathrm{Pr}_B$, and not, in general, relative to $\mathrm{Pr}_A$.
\end{enumerate}
\end{proposition}

A study that does not declare its difference equation executed an unknown element of the set $\mathrm{Cons}$ of the realizations consistent with its published equations and data.

\begin{proposition}[Statements warranted about an undeclared realization]\label{fc:prop:undeclared}
If $\mathrm{Cons}$ is nonempty, a statement about the realization executed is warranted if and only if it holds for every element of $\mathrm{Cons}$; in particular, it is warranted that the realization executed keeps $p^T$ at a case if and only if the case lies in $\bigcap_{Q\in\mathrm{Cons}}\mathcal G_p(Q)$. If a statement holds for one element and fails for another, neither it nor its negation is warranted. Additional data shrink $\mathrm{Cons}$ and enlarge that intersection.
\end{proposition}

\needlines{6}
\begin{corollary}[Statements about a method warranted by runs]\label{fc:cor:license}
\leavevmode
\begin{enumerate}
\item[(i)] An outcome observed in runs holds for the realizations and cases run; extending it to a class needs a theorem.
\item[(ii)] A statement about a method is a statement about its guarantees or about all its proper realizations; established on some of them, it holds relative to those.
\item[(iii)] A failure of a realization at a case of the class of a guarantee does not refute the guarantee; it counts against the realization, which is not proper if the case satisfies its added hypotheses.
\item[(iv)] A failure at a case outside the class of a guarantee counts against no guarantee.
\item[(v)] Of a run whose difference equation is not declared, only what holds for every realization consistent with the published equations and data can be said.
\end{enumerate}
\end{corollary}

The same facts bound what a fair comparison by runs can show.

\begin{corollary}[Dominance observed on a finite set of runs]\label{fc:cor:fair}
Let a comparison of methods $A$ and $B$ be fair, with representatives $Q_A$ and $Q_B$, and let $Q_B$ dominate $Q_A$ at every case of the finite set $S$ of cases run. Then (i) it is warranted that, at every case of $S$, executing $Q_A$ instead of $Q_B$ gives a dominated outcome; (ii) it is not warranted that $A$ is inferior to $B$ on a class of cases larger than $S$, nor relative to proper realizations of $A$ other than those run.
\end{corollary}

\section{The two methods in continuous time}\label{sec:ct}

\subsection{The \II\ observer}\label{sec:iiobs}

The \II\ observer of~\cite{RomeroOrtegaFangBobtsov2026TAC}, as written with the inertia and the gains $\gamma_i$ in~\cite{CervantesPerez2026arXiv}, is
\begin{equation}\label{eq:iiobs}
\begin{aligned}
\dot x_{2I}&=\tfrac1J\big[u-K_L\sin x_1-(\hat\theta_1+k_1)\hat x_2-\hat\theta_2\tanh(\vartheta\hat x_2)\big], &\hat x_2&=x_{2I}+\tfrac{k_1}{J}x_1,\\
\dot\theta_{1I}&=\gamma_1\tfrac{\vartheta}{k_1}\hat x_2\big(\tfrac{k_1}{J}\hat x_2+\dot x_{2I}\big), &\hat\theta_1&=\theta_{1I}-\gamma_1\tfrac{\vartheta}{2k_1}\hat x_2^2,\\
\dot\theta_{2I}&=\gamma_2\tfrac{\vartheta}{k_1}\tanh(\vartheta\hat x_2)\big(\tfrac{k_1}{J}\hat x_2+\dot x_{2I}\big), &\hat\theta_2&=\theta_{2I}-\gamma_2\tfrac{1}{k_1}\ln\cosh(\vartheta\hat x_2).
\end{aligned}
\end{equation}
Each unmeasured quantity is estimated as an integral state plus a function of the measurement and that state, $\frac{k_1}{J}x_1$ for $x_2$ and $-\frac{\gamma_i}{k_1}\beta_i(\hat x_2)$ for $\theta_i$, with $\beta_1(v)=\frac{\vartheta}{2}v^2$ and $\beta_2(v)=\ln\cosh(\vartheta v)$, so that the observer is driven by $x_1$ and $u$ and differentiates neither. Let $\phi(v):=[v,\tanh(\vartheta v)]^\top$, $\phi:=\phi(\hat x_2)$, $\Gamma:=\mathrm{diag}(\gamma_1,\gamma_2)$ and $\chi:=\tanh(\vartheta\hat x_2)-\tanh(\vartheta x_2)$, so that $\chi\tilde x_2\ge0$.

\begin{lemma}[{Error equations of the \II\ observer; cf.~\cite[proof of Prop.~1, case $J=1$, $\Gamma=I$]{RomeroOrtegaFangBobtsov2026TAC}}]\label{lem:iierr}
Let the observer \eqref{eq:iiobs} use the values of $J$, $K_L$, $\vartheta$ and the friction law of the plant \eqref{eq:plant} and receive the torque $u$ applied to it. Then along \eqref{eq:plant} and \eqref{eq:iiobs}, for every input $u$, $J\dot{\tilde x}_2=-(\theta_1+k_1)\tilde x_2-\theta_2\chi-\phi^\top\tilde\theta$ and $\dot{\tilde\theta}=\frac{\vartheta}{J}\Gamma\phi\,\tilde x_2$; the gain $k_1$ does not enter the parameter-error equation.
\end{lemma}

Let $\varepsilon:=(\tilde x_2,\tilde\theta)$, $V(\varepsilon):=\frac{\vartheta}{2}\tilde x_2^2+\frac12\tilde\theta^\top\Gamma^{-1}\tilde\theta$ and $\psi(v):=\frac{\theta_1+k_1}{2}v^2+\frac{\theta_2}{\vartheta}\ln\cosh(\vartheta v)$, convex for $\theta_1+k_1\ge0$, $\theta_2\ge0$, with $\psi'(\hat x_2)-\psi'(x_2)=(\theta_1+k_1)\tilde x_2+\theta_2\chi$. Lemma~\ref{lem:iierr} reads $\dot\varepsilon=S\nabla V(\varepsilon)-\frac1J\big(\psi'(\hat x_2)-\psi'(x_2)\big)[1,0,0]^\top$, with $S:=\frac1J\big[\begin{smallmatrix}0&-\phi^\top\Gamma\\ \Gamma\phi&0\end{smallmatrix}\big]$ skew-symmetric. This is an energy structure: a coupling that neither creates nor dissipates energy, plus the increment of the monotone map $\psi'$, which carries damping and friction.

\begin{proposition}[Dissipation inequality for the \II\ error]\label{prop:iilyap}
Let $J,\vartheta>0$, let $J$, $K_L$, $\vartheta$ and the friction law in the observer equal those of the plant, and let $\theta_2\ge0$, $\theta_1+k_1>0$, $\gamma_i>0$. Then $\dot V=-\frac{\vartheta(\theta_1+k_1)}{J}\tilde x_2^2-\frac{\vartheta\theta_2}{J}\chi\tilde x_2\le-\frac{\vartheta(\theta_1+k_1)}{J}\tilde x_2^2$ for every input; in particular the set $\{\varepsilon=0\}$, on which the estimates are exact, is invariant for every input.
\end{proposition}

The hypothesis of a bounded state in~\cite[Prop.~1]{RomeroOrtegaFangBobtsov2026TAC} is discharged by Lemma~\ref{lem:vbound}, which bounds the plant velocity when the torque is saturated.

\begin{proposition}[Well-posedness and velocity convergence of the saturated \II\ loop]\label{prop:iisat}
Let $\theta_1>0$, $\theta_2\ge0$, $\vartheta,k_1,\gamma_1,\gamma_2>0$, let $J$, $K_L$, $\vartheta$ and the friction law of \eqref{eq:iiobs} be those of the plant, let $\theta$ lie in the box of Assumption~\ref{as:plant}, and let the plant and the observer receive the torque of \eqref{eq:control}, with a reference $x_d\in C^2$, saturated at $u_{\max}$. Then from every initial state with $|x_2(0)|\le V^*(\theta^-)$, whatever the initial state of the observer, the loop has exactly one solution on $[0,\infty)$, along which the estimates stay bounded and $\tilde x_2\to0$.
\end{proposition}

\begin{proposition}[Tracking identity of the certainty-equivalence \II\ loop]\label{thm:identity}
Let \eqref{eq:iiobs} receive the torque $u(t)$ computed by \eqref{eq:control}, both with the same constants $J$, $K_L$, $\vartheta$ and the same estimates $\hat\theta(t)$, and let $\dot x_1=x_2$. Then, whatever the true plant and the torque applied to it,
\begin{equation}\label{eq:identity}
\ddot e_1+k_v\dot e_1+k_pe_1=-\dot{\tilde x}_2-\Big(k_v+\frac{k_1}{J}\Big)\tilde x_2,
\end{equation}
so that, if this holds for all $t\ge0$, $e_1$ is $-\tilde x_2$ filtered by the transfer function, in the Laplace variable $s$, $G_x(s):=(s+k_v+k_1/J)/(s^2+k_vs+k_p)$, plus a term of the initial state, which decays when $k_p,k_v>0$.
\end{proposition}

\begin{assumption}[Eventually unsaturated torque]\label{as:iiunsat}
There is a time after which the torque computed by \eqref{eq:control} stays in $[-u_{\max},u_{\max}]$.
\end{assumption}

\begin{corollary}[Convergence of the tracking error without excitation]\label{s3:cor:tracking}
Under the hypotheses of Proposition~\ref{prop:iisat}, with $k_p,k_v>0$ and Assumption~\ref{as:iiunsat}, along every solution with $|x_2(0)|\le V^*(\theta^-)$, $e_1(t)\to0$ and $\dot e_1(t)\to0$, exponentially if $\tilde x_2$ does.
\end{corollary}

Romero et al.\ obtain the same limit from parameter convergence under excitation~\cite[Prop.~2 and Assumption~1]{RomeroOrtegaFangBobtsov2026TAC}; by Corollary~\ref{s3:cor:tracking}, excitation is needed for the parameters, not for tracking. The guarantees of the \II\ method, all of the estimation-error system but the last two, are thus: the invariant manifold $\varepsilon=0$; the energy structure of the error; the dissipation inequality; dissipation by the friction, $\chi\tilde x_2\ge0$; the convergence of the velocity error; parameter convergence under excitation; the independence of the parameter-error equation from $k_1$; no differentiation of the measurement; and the tracking identity \eqref{eq:identity}. All hold for every $k_1,\gamma_i>0$: the guidelines the first study follows~\cite[Sec.~4.1]{CervantesPerez2026arXiv} choose $k_1$ qualitatively, ``a moderate value''~\cite[App.~A]{OrtegaFangRomero2025arXiv}, and none computes $\gamma_1$, $\gamma_2$ from a priori data, so the published gains are run.

\subsection{The super-twisting observer and its parameter identifier}\label{sec:staobs}

The scheme of~\cite{DavilaFridmanPoznyak2006IJC}, as used in~\cite{CervantesPerez2026arXiv,CervantesPerez2026Rejoinder}, is the super-twisting observer with a nominal model of the plant~\cite[eq.~(12)]{DavilaFridmanPoznyak2006IJC},
\begin{equation}\label{eq:smobs}
\dot{\hat x}_1=\hat x_2-\alpha_2|\tilde x_1|^{1/2}\sgn(\tilde x_1),\qquad
\dot{\hat x}_2=\tfrac1J\big(u-K_L\sin x_1\big)-\bar\theta_1\hat x_2-\bar\theta_2\tanh(\vartheta\hat x_2)-\alpha_1\sgn(\tilde x_1),
\end{equation}
followed by the least-squares identifier~\cite[eqs.~(18) and~(19)]{DavilaFridmanPoznyak2006IJC}, which estimates the mismatch $\Delta_\theta=\theta/J-\bar\theta$ from an input that~\cite[Sec.~4.1]{DavilaFridmanPoznyak2006IJC} prescribes as the filtered equivalent injection, written $\alpha_1\sgn(\tilde x_1)$ in~\cite[eq.~(14)]{DavilaFridmanPoznyak2006IJC} and~\cite[eq.~(4)]{CervantesPerez2026arXiv}. In continuous time we read it as $\alpha_1\xi$, $\xi$ a selection of $\Sgn(\tilde x_1)$:
\begin{equation}\label{eq:smid}
\dot{\hat\Delta}_\theta=G\phi(\hat x_2)\big(\alpha_1\xi-\phi(\hat x_2)^\top\hat\Delta_\theta\big),\qquad \dot G=-G\phi(\hat x_2)\phi(\hat x_2)^\top G,\qquad \hat\theta=J(\bar\theta+\hat\Delta_\theta),
\end{equation}
with the covariance matrix $G$, $G(0)=100I$ in the tracking runs of both studies~\cite[Sec.~5]{CervantesPerez2026arXiv}, \cite[Sec.~4]{CervantesPerez2026Rejoinder}, $I$ and $1000I$ in the sinusoidal and relay tests of the first~\cite[Secs.~4 and~4.2]{CervantesPerez2026arXiv}, and the value of each test in every run here. The observer keeps the nominal model, and $\hat\theta$ enters the law \eqref{eq:control}. Both studies print the injections with a plus sign and the regressor as $-\phi$, with $\tilde x=\hat x-x$; \eqref{eq:smobs} uses the signs of the error equations of the second study~\cite[eqs.~(14) and~(15)]{CervantesPerez2026Rejoinder}. The error obeys the differential inclusion
\begin{equation}\label{eq:staerr}
\begin{gathered}
\dot{\tilde x}_1=\tilde x_2-\alpha_2|\tilde x_1|^{1/2}\sgn(\tilde x_1),\qquad \dot{\tilde x}_2\in-\alpha_1\Sgn(\tilde x_1)+\rho(t),\\
\rho=\frac{\theta_1}{J}x_2-\bar\theta_1\hat x_2+\frac{\theta_2}{J}\tanh(\vartheta x_2)-\bar\theta_2\tanh(\vartheta\hat x_2),
\end{gathered}
\end{equation}
in which the input and gravity terms cancel. The error converges in finite time for every measurable mismatch with $|\rho|\le L$ if $\alpha_1>L$ and $\Phi_{\rm L}(\alpha_1,\alpha_2,L)<1$~\cite[Thm.~1]{Levant1998Automatica} (Section~\ref{sec:notation}). $\Phi_{\rm L}(\alpha_1,\alpha_2,L)$ is the ratio of $|\tilde x_2|$ at successive zeros of $\tilde x_1$ along the solution of \eqref{eq:staerr} with $\rho=L\,\sgn(\tilde x_1)$ while $|\tilde x_1|$ grows and $\rho=-L\,\sgn(\tilde x_1)$ while it decreases, and bounds that ratio along every other solution~\cite[proof of Thm.~1, Lemma~2 and its proof]{Levant1998Automatica}.

\begin{proposition}[{Admissible gains of the super-twisting observer; \cite[Thm.~1 and the paragraph after it]{Levant1998Automatica}, Section~\ref{sec:notation}}]\label{prop:region}
For a perturbation bound $L>0$, the admissible gains, those with $\alpha_1>L$ and ${\Phi_{\rm L}(\alpha_1,\alpha_2,L)<1}$, form the set $\{\alpha_1>L,\ \alpha_2>\sqrt L\,\mu^*(\alpha_1/L)\}$, with $\mu^*$ of Section~\ref{sec:notation}; on its boundary $\alpha_2=\sqrt L\,\mu^*(\alpha_1/L)$, $\Phi_{\rm L}=1$.
\end{proposition}

On the sliding set $\{\tilde x_1=\tilde x_2=0\}$, while $|\rho|\le\alpha_1$, the inclusion selects from $\alpha_1\Sgn(0)=[-\alpha_1,\alpha_1]$ the value that balances the mismatch, $\alpha_1\xi=\rho$, the equivalent output injection. The sign gain is therefore a bound, not an amplification: on the sliding set the injection is $\rho$ whatever $\alpha_1>|\rho|$ is. Write $\rho=\rho_{\rm e}+\rho_{\rm o}$, with $\rho_{\rm e}=(\theta_1/J-\bar\theta_1)x_2+(\theta_2/J-\bar\theta_2)\tanh(\vartheta x_2)$, fixed by the plant motion, and $\rho_{\rm o}=-\bar\theta_1\tilde x_2-\bar\theta_2\chi$, which depends on the estimate and vanishes on the sliding set.

\begin{corollary}[A priori bound on the plant-dependent mismatch]\label{cor:rhoe}
For every pair in the box and every solution with $|x_2(0)|\le V^*(\theta^-)$, $V^*(\theta^-)$ of Lemma~\ref{lem:vbound}, $|\rho_{\rm e}(t)|\le\bar\rho_{\rm e}:=\max_\pm|\theta_1^\pm/J-\bar\theta_1|\,V^*(\theta^-)+\max_\pm|\theta_2^\pm/J-\bar\theta_2|$, for every input within the torque limit. With the box reduced to the identified values, $\bar\rho_{\rm e}$ is at most $23.75$ for $\bar\theta=[7,15]^\top$ and $304.92$ for $\bar\theta=[0.01,0.01]^\top$. The sliding set admits a selection at $t$ if and only if $|\rho_{\rm e}(t)|\le\alpha_1$.
\end{corollary}

The bound uses only the box, the nominal parameters, the torque limit and $J$, $K_L$, $\vartheta$, whatever the reference, the gains and the observer, so an argument conditioned on it is not circular. Such a bound is the $L$ of the observer's tuning rule, $\alpha_1=1.1L$, $\alpha_2=1.5\sqrt L$~\cite[Remark~4]{DavilaFridmanLevant2005}. For an absolutely continuous perturbation bounded by $L$, Seeber and Horn proved this pair finite-time stable~\cite[Thm.~1 and Remark~4]{SeeberHorn2017}, and it is admissible for every $L$, since $\mu^*(1.1)=0.991<1.5$ (Proposition~\ref{prop:region}). In Simulation~1 the pair of the rule at $L\ge23.75$ dominates the bound over every motion the drive can produce, and so does the published pair $(100,1500)$: it is the pair of the rule at $L'=100/1.1$ with $\alpha_2$ raised from $1.5\sqrt{L'}$ to $1500$, which keeps it admissible by Proposition~\ref{prop:region}, and $L'>23.75$. In Simulation~2 the published values of $L$ give $\alpha_1$ from $35.64$ to $110$, below the bound $304.92$ over the drive envelope and above the bound $35.15$ over the velocity range of the task, Corollary~\ref{cor:rhoe} with $\max_t|\dot x_d|=2.451$~rad/s, the reference of~\cite[eqs.~(22) to~(26)]{CervantesPerez2026Rejoinder}, in place of $V^*(\theta^-)$. That bound assumes the plant velocity follows the reference, which nothing known before the run guarantees. The bounds cover $\rho_{\rm e}$, not $\rho_{\rm o}$; hence two hypotheses on the continuous-time scheme, which the runs support. Its discrete representative needs neither in Simulation~2 with exact samples, since the rule at the bound of its discrete sliding condition gives the same runs as the published $L$ (Section~\ref{sec:realizations}).

\needlines{6}
\begin{assumption}[Reaching and task envelope in Simulations~1 and~2]\label{hyp:reach}
\leavevmode
\begin{enumerate}
\item[(a)] In Simulation~1, with the gains of the rule at $L\ge23.75$ or the published gains $(100,1500)$, from the initial states of the runs with a nonzero observer error, the error \eqref{eq:staerr} reaches the sliding set in finite time.
\item[(b)] In Simulation~2, with the gains of the rule at the published $L$, the error \eqref{eq:staerr} reaches the sliding set in finite time and $|\rho_{\rm e}|<1.1L$ along the run.
\end{enumerate}
\end{assumption}

Once the error is on the sliding set, and while $|\rho_{\rm e}|<\alpha_1$, the certainty-equivalence loop is the loop fed the true velocity with the current parameter estimates, a separation noted in~\cite[Remark~2]{DavilaFridmanLevant2005}. The guarantees of the scheme are thus: the set-valued structure of the injection, the subdifferential of $\alpha_1|\cdot|$; existence of solutions from the initial states declared before the run; gains from an a priori bound (Corollary~\ref{cor:rhoe}); finite-time reaching (Proposition~\ref{prop:region}); the invariance of the sliding set; the equivalent injection; exactness, with accuracy orders $LT$ in the period and $(LN)^{1/2}$ under noise~\cite[Thms.~3 and~2]{Levant1998Automatica}; identification from the equivalent injection under the excitation and averaging conditions of~\cite[Thm.~1]{DavilaFridmanPoznyak2006IJC}; the guarantee class, every measurable matched mismatch below the bound; and separation after reaching.

\subsection{Comparison of the continuous-time guarantees}\label{s8:sec:ct}

An observer is \emph{exact} on an interval if $\hat x_2=x_2$ on it; there its injection reproduces every unmodeled term. The \II\ observer does so by an adaptive part built on a parametric friction model; the super-twisting observer by the selection of its set-valued injection, which needs a bound on the term but no model. Let the plant be $J\dot x_2=u-K_L\sin x_1-\theta_1x_2-f_{\rm d}(t)$, with $f_{\rm d}$ a matched perturbation along the motion, any measurable function; the model class is the smooth term $f_{\rm d}=\theta_2\tanh(\vartheta x_2)$ of \eqref{eq:plant}.

\begin{proposition}[Loss of exactness of the \II\ observer outside its regressor]\label{imp:prop:iandi}
With $J$ and $K_L$ known to the observer \eqref{eq:iiobs}, the observer is exact on no interval on which the plant is at rest with $f_{\rm d}\neq0$, nor on any interval of nonconstant velocity if $f_{\rm d}=\theta_2\tanh(\vartheta'x_2)$ with $\theta_2>0$, $\vartheta'>0$ and $\vartheta'\neq\vartheta$. At rest on $[t_0,\infty)$ with a constant $f_{\rm d}=f\ne0$, $\hat\theta_1(t_0)+k_1>0$ and $\hat\theta_2(t_0)\ge0$, with adaptation, $\hat\theta_2(t)\to\infty$.
\end{proposition}

\begin{proposition}[Mismatch bound for every bounded matched perturbation]\label{imp:prop:sm}
Along motions with $|x_2|\le\bar v$, $\bar\theta\ge0$ and with the estimate saturated at $2\bar v$ inside the model terms, the bound $|\rho|\le\frac{\theta_1}{J}\bar v+2\bar\theta_1\bar v+\frac{\theta_2}{J}+\bar\theta_2$, computed before any run, holds for every measurable $f_{\rm d}$ with $|f_{\rm d}|\le\theta_2$, the smooth term of \eqref{eq:plant} among them; the error inclusion \eqref{eq:staerr} contains no state of the identifier. Hence finite-time reaching (Proposition~\ref{prop:region}), the equivalent injection and the guarantee class hold for such a plant with gains admissible for this bound.
\end{proposition}

\begin{proposition}[Exactness classes of the two observers under a parameter box]\label{imp:prop:class}
Fix $J$, $K_L$, $\vartheta$, a velocity bound $\bar v$, the saturation of the estimate at $2\bar v$ inside the model terms, and bounds $0\le\theta_1\le\theta_1^+$, $0\le\theta_2\le\theta_2^+$. The plants \eqref{eq:plant} with $\theta$ in this box form a subset of the plants with $0\le\theta_1\le\theta_1^+$ and any measurable $|f_{\rm d}(t)|\le\theta_2^+$. Along motions with $|x_2|\le\bar v$, on the larger set the super-twisting observer with gains admissible for the bound computed with $\theta_1^+$ and $\theta_2^+$ is exact after a finite time; on the complement of the smaller set in the larger set, which contains, for $0<\theta_2\le\theta_2^+$, every law $\theta_2\tanh(\vartheta'x_2)$ with $\vartheta'>0$ and $\vartheta'\neq\vartheta$, and every plant whose perturbation is nonzero on an interval of rest, the \II\ observer is exact on no interval of rest with $f_{\rm d}\neq0$ and, under a $\tanh$ law with $\vartheta'\neq\vartheta$, on no interval of nonconstant velocity.
\end{proposition}

The saturation at $2\bar v$ is inactive on the sliding set, where $\hat x_2=x_2$ and $|x_2|\le\bar v$, and acts only during reaching; neither the published scheme nor its realizations below saturate the estimate, so for them reaching is assumed (Assumption~\ref{hyp:reach}).

Propositions~\ref{imp:prop:iandi} and~\ref{imp:prop:class} concern the observer \eqref{eq:iiobs}, whose regressor carries the smooth term $\tanh(\vartheta x_2)$ with $\vartheta$ known, the case Romero et al.\ analyze~\cite[Sec.~II-A]{RomeroOrtegaFangBobtsov2026TAC}, and not the \II\ method with another regressor. The \II\ class is structured: its exactness needs the friction law in the regressor, $J$, $K_L$ and $\vartheta$, and no bound beyond the signs of the parameters. The super-twisting class is bounded: the integral of the sign rejects a bounded matched perturbation without a model of it (Proposition~\ref{imp:prop:sm}), given a bound computed before any run. Without further information neither class contains the other, a fact, not a defect of either method; with a priori bounds on the friction, which the \II\ guarantee does not need, the super-twisting class contains the \II\ class along motions within a velocity bound.

Astolfi and Ortega remark that on the manifold an \II\ design applies the control that renders it invariant, a reduction property they find absent in sliding-mode control~\cite[Remark~1, p.~593]{AstolfiOrtega2003}. The super-twisting observer has a counterpart of this property, the equivalent injection (Section~\ref{sec:staobs}).

\section{Discrete-time realizations}\label{s5:sec}

\subsection{Certificates and the step condition}\label{s5:sec:principle}

The law \eqref{eq:control}, common to both observers, is not redesigned. For each guarantee of Section~\ref{sec:ct} that rests on a certificate, all of the estimation-error system, the step condition (Definition~\ref{fc:def:stepcond}) fixes the remainder: zero for the certificate $V$ of the \II\ error, for the potentials $\beta_i$ of its integral coordinates and for the identifier's regression, dissipative for $\alpha_1|\tilde x_1|$, the certificate of the sliding set. These remainders decide most preservation classes before any run (Definition~\ref{fc:def:properties}), and the stiff friction adds a condition on the step.

A map $R:H\to H$ is nonexpansive if $|R(w)-R(w')|\le|w-w'|$, and firmly nonexpansive if $\langle R(w)-R(w'),w-w'\rangle\ge|R(w)-R(w')|^2$, for all $w,w'\in H$. In one variable, a firmly nonexpansive map never moves two data apart nor exchanges their order. For a monotone map $F$ on $H$ and $T>0$, the implicit Euler step of Section~\ref{sec:notation} is the resolvent $\mathcal J_{TF}:=(I+TF)^{-1}$, one iteration of the proximal point algorithm~\cite{Rockafellar1976PPA}, which for $F=\partial f$, $f$ proper, convex and lower semicontinuous, is the proximal map $\operatorname{prox}_{Tf}(w)=\operatorname{argmin}_v\{Tf(v)+\frac12|v-w|^2\}$~\cite[Prop.~6.a, p.~283]{Moreau1965}. The Yosida approximation of $F$ of index $\Phi>0$ is $F_\Phi:=(I-\mathcal J_{\Phi F})/\Phi$~\cite[Ex.~12.13 and Lemma~12.14, p.~540]{RockafellarWets1998}.

\begin{proposition}[Forward, resolvent and midpoint steps of a monotone operator]\label{s5:prop:bridge}
Let $T>0$.
\begin{enumerate}
\item[(i)] Let $F:H\to H$ be single valued and defined on all of $H$. Its forward step is nonexpansive if and only if $F$ is $\frac T2$-cocoercive, $\langle F(w)-F(w'),w-w'\rangle\ge\frac T2|F(w)-F(w')|^2$ for all $w$, $w'$; if $F$ is the gradient of a differentiable convex function, as every nondecreasing continuous $F$ on $\mathbb R$ is, it is $\frac T2$-cocoercive if and only if it is Lipschitz with constant $2/T$~\cite[Thm.~2.1]{BauschkeCombettes2010BH}, that is, $L_FT\le2$, with $L_F$ its smallest Lipschitz constant.
\item[(ii)] Let $F:H\rightrightarrows H$ be maximal monotone. Its resolvent $\mathcal J_{TF}$ is single valued, defined on all of $H$ and firmly nonexpansive, for every $T$~\cite[Thm.~12.12, p.~539]{RockafellarWets1998}, \cite[Sec.~2, Prop.~1(c)]{Rockafellar1976PPA}. The implicit midpoint step is the reflected resolvent $w\mapsto2\mathcal J_{\frac T2F}(w)-w$, single valued, defined on all of $H$ and nonexpansive, for every $T$~\cite[Prop.~12.11, p.~538]{RockafellarWets1998}.
\item[(iii)] Let $F:H\rightrightarrows H$ be maximal monotone, defined on all of $H$ and set valued at some point. Then for every selection $f$ of $F$ the forward step $w\mapsto w-Tf(w)$ expands some pair of data.
\item[(iv)] Let $H=\mathbb R$ and $\Phi>0$. Then $\mathcal J_{\Phi\Sgn}(w)=\operatorname{prox}_{\Phi|\cdot|}(w)=\sgn(w)\max\{|w|-\Phi,0\}$, and, by the Moreau decomposition~\cite[Prop.~4.a, p.~280]{Moreau1965}, $w-\mathcal J_{\Phi\Sgn}(w)=\Phi\sat(w/\Phi)$ is the projection of $w$ onto $[-\Phi,\Phi]$; hence $\Sgn_\Phi=\sat(\cdot/\Phi)$, the derivative of the Moreau envelope of $|\cdot|$~\cite[Thm.~2.26(b), p.~52]{RockafellarWets1998}, which equals $\tanh(\cdot/\Phi')$ for no $\Phi'>0$.
\end{enumerate}
\end{proposition}

For a monotone map that is not a gradient a Lipschitz bound is not enough: a nonzero skew-symmetric linear map is monotone and Lipschitz, cocoercive for no constant, and its forward step expands every datum it moves, for every $T>0$; the \II\ error coupling is of this kind. The set-valued sign falls under part~(iii): for every fixed $T>0$ the explicit step of $-k\Sgn$ applies $-k\sgn$ of the current datum, a value in $\{-k,0,k\}$, and without disturbance it ends on a period-two orbit about zero from every datum outside $Tk\mathbb Z$~\cite[Lemmas~2 and~3]{GaliasYu2007}. By part (iv) with $\Phi=Tk$, the implicit step of $-k\Sgn$ applies $-k\Sgn_{Tk}(w)=-k\sat\big(w/(Tk)\big)$, a boundary layer of width exactly $Tk$. No layer of $\tanh$ is an implicit step of the sign: $k\tanh(\cdot/\Phi)$, the derivative of $k\Phi\ln\cosh(\cdot/\Phi)$, falls under part~(i), its forward step being nonexpansive if and only if $kT\le2\Phi$, so the layer of width proportional to $T$ of the earlier version~\cite{MunozVazquezSanchezTorres2026arXiv} is the explicit step of a smooth law, not a realization of the set-valued sign. The friction model of \eqref{eq:plant} is such a term, with $\frac TJ(\theta_1+\theta_2\vartheta)=5.48$ at rest at $\vartheta=330$ and $T=1$~ms, so its explicit step violates
\begin{equation}\label{s5:eq:step}
L_FT\le2;
\end{equation}
the super-twisting injection is another, with no Lipschitz constant. The law's damping, fed the sampled velocity with $k_p$ neglected, is the forward step of $k_vv$, nonexpansive if and only if $k_vT\le2$ ($k_vT=1.1$ in Simulation~1, at most $0.12$ in Simulation~2).

\subsection{Realizations under comparison}\label{s5:sec:realizations}

\begin{assumption}[Zero-order hold and declared difference equations]\label{as:sampled}
The torque is held over each period, $u(t)=u_j$ on $[t_j,t_{j+1})$; the position is sampled exactly, $N=0$, or by the published encoder; and each observer is executed as a declared difference equation with a declared latency.
\end{assumption}

Four realizations are compared. \FEII\ is forward Euler of the published equations \eqref{eq:iiobs}, and \ESSM\ is forward Euler of the published scheme with the sign function, its identifier fed the injection and the regressor through one first-order filter of time constant $\tau$, $T\ll\tau\ll1$: the most direct executions of the published equations, not a claim about what the studies executed. \MIDII, the implicit midpoint rule of the \II\ observer, is constructed here, and \IsSM\ completes the implicit Euler step of the super-twisting observer with an identifier and an output. \ESSM\ delivers at $t_j$ the state formed before $y_j$ arrived, so its latency is $\lambda=1$; the other three deliver an output computed after $y_j$, $\lambda=0$. The latency of \ESSM\ is a declared difference of the comparison within the super-twisting method: it delays the estimate that the law receives by one sample, $k_vT=1.1$ in Simulation~1, but the orbits and the idle injection of Theorem~\ref{prop:es} are properties of the error map \eqref{eq:explicit}, in which the latency does not enter. Each realization has the approximation property of Definition~\ref{fc:def:realization}.

\subsection{Discrete-time realizations of the \II\ observer}\label{s6:sec}

With $\bar x_j$ of Definition~\ref{fc:def:diffgain}, the measured mean velocity over the period, write $\bar s_j=\frac12(\sin y_j+\sin y_{j+1})$, $v_j$ for the delivered estimate, $\varepsilon_j=(\tilde x_{2,j},\tilde\theta_j)$ and $V_j=V(\varepsilon_j)$. Integrating \eqref{eq:plant} over the period, the samples satisfy the implicit midpoint rule of the plant up to the residuals $r^{\rm v}_j:=\bar x_j-\frac12\big(x_2(t_j)+x_2(t_{j+1})\big)$ and $r^{\rm f}_j:=\theta_2\big(\langle\tanh(\vartheta x_2)\rangle_j-\tanh(\vartheta\bar x_j)\big)+K_L\big(\langle\sin x_1\rangle_j-\bar s_j\big)$, $\langle\cdot\rangle_j$ the mean over $[t_j,t_{j+1}]$, which depend only on the plant motion and are of second order in $T$ away from the velocity reversals. A sequence that satisfies it exactly is the \emph{midpoint model} of the plant, and forward Euler of the plant is its \emph{Euler model}. \FEII\ executes
\begin{equation}\label{eq:ii:literal}
x_{2I,j+1}=x_{2I,j}+T\dot x_{2I,j},\qquad \theta_{I,j+1}=\theta_{I,j}+\tfrac{T\vartheta}{k_1}\Gamma\phi(v_j)\big(\tfrac{k_1}{J}v_j+\dot x_{2I,j}\big),
\end{equation}
with $\theta_I=[\theta_{1I},\theta_{2I}]^\top$, $\dot x_{2I,j}$ the right side of \eqref{eq:iiobs} at $(y_j,v_j,\hat\theta_j)$ and $v_j$, $\hat\theta_j$ computed from the algebraic parts of \eqref{eq:iiobs} at $y_j$.

\begin{proposition}[Bregman drift of forward Euler in the integral coordinates]\label{prop:bregman}
For every $T>0$, every torque sequence and $i=1,2$,
$\hat\theta_{i,j+1}-\hat\theta_{i,j}=\frac{\gamma_i}{J}\beta_i'(v_j)\big(Tv_j-(y_{j+1}-y_j)\big)-\frac{\gamma_i}{k_1}D_{\beta_i}(v_{j+1},v_j)$,
with $D_{\beta_i}$ the Bregman divergence (Lemma~\ref{lem:chainstep}) of the strictly convex $\beta_i$, positive for $v_{j+1}\ne v_j$.
\end{proposition}

The first term is forward Euler of the parameter law of Lemma~\ref{lem:iierr} with $x_2\,dt$ replaced by the measured increment; the second is the positive remainder of Lemma~\ref{lem:chainstep} for the certificate $f=\beta_i$, which never raises the estimates. The step condition derives the other realization: the quadratic certificate $V$ has a zero remainder at the midpoint (Lemma~\ref{lem:chainstep}), the coupling stays skew-symmetric if one regressor enters both laws, and no integral coordinate leaves a remainder if $\hat\theta$ is updated directly with the measured increment, which gives \MIDII, the implicit midpoint rule of the observer in $\hat x_2$ and $\hat\theta$: with $\hat x_{2,j+1/2}=\frac12(\hat x_{2,j}+\hat x_{2,j+1})$ and $\hat\theta_{j+1/2}=\frac12(\hat\theta_j+\hat\theta_{j+1})$,
\begin{equation}\label{eq:ii:mid}
\begin{aligned}
J(\hat x_{2,j+1}-\hat x_{2,j})&=T\big[u_j-K_L\bar s_j-(\hat\theta_{1,j+1/2}+k_1)\hat x_{2,j+1/2}-\hat\theta_{2,j+1/2}\tanh(\vartheta\hat x_{2,j+1/2})+k_1\bar x_j\big],\\
\hat\theta_{j+1}&=\hat\theta_j+\tfrac{T\vartheta}{J}\Gamma\phi(\hat x_{2,j+1/2})\big(\hat x_{2,j+1/2}-\bar x_j\big).
\end{aligned}
\end{equation}
The step is one scalar equation in the midpoint estimate $m=\hat x_{2,j+1/2}$: substituting $\hat\theta_{j+1/2}=\hat\theta_j+\frac{T\vartheta}{2J}\Gamma\phi(m)(m-\bar x_j)$ and $\hat x_{2,j+1}=2m-\hat x_{2,j}$ in the first equation of \eqref{eq:ii:mid} gives $F_j(m)=0$, with
\begin{equation}\label{eq:midscalar}
F_j(m):=2J(m-\hat x_{2,j})+T\big[k_1(m-\bar x_j)+\phi(m)^\top\hat\theta_j-u_j+K_L\bar s_j\big]+\frac{T^2\vartheta}{2J}(m-\bar x_j)\,\phi(m)^\top\Gamma\phi(m),
\end{equation}
solved by a safeguarded Newton iteration. Because of the cubic term $\frac{T^2\vartheta}{2J}\gamma_1m^2(m-\bar x_j)$, $F_j$ need not be monotone for every $T$; by Lemma~\ref{lem:midstep} below, a real root exists for every $T>0$, by coercivity, and it is unique on $I_j(r)$ whenever $c_j(r)>0$, in particular for every sufficiently small $T$. A realization must state that the step is defined and that its cost is bounded before it is taken.

\begin{lemma}[Well-posedness and cost of the step of \MIDII]\label{lem:midstep}
Let $T,k_1,\vartheta,\gamma_1,\gamma_2>0$, write $s^-:=\max\{-s,0\}$, and for $r>0$ let
\[
c_j(r):=2J-T(\hat\theta_{1,j}+k_1)^--T\vartheta(\hat\theta_{2,j})^--\frac{T^2\vartheta}{2J}\,r\big(2\gamma_1(|\bar x_j|+r)+\gamma_2\vartheta\big).
\]
\begin{enumerate}
\item[(i)] For every datum, $F_j$ is continuous and $F_j(m)\to\pm\infty$ as $m\to\pm\infty$, so the step has a solution.
\item[(ii)] If $c_j(r)>0$, then $F_j'\ge c_j(r)$ on $I_j(r):=[\bar x_j-r,\bar x_j+r]$, so $F_j$ has at most one zero there; if moreover $|F_j(\bar x_j)|\le c_j(r)\,r$, it has exactly one, and bisection on $I_j(r)$ locates it within $\varepsilon_{\rm tol}$ in $\lceil\log_2(2r/\varepsilon_{\rm tol})\rceil$ evaluations of $F_j$.
\item[(iii)] $c_j(r)$ and $F_j(\bar x_j)$ are computed from $y_j$, $y_{j+1}$, $u_j$ and the state at $t_j$, before the step, and $c_j(r)\to2J$ as $T\to0$ for every fixed $r$ and datum.
\end{enumerate}
\end{lemma}

With the data of both simulations, $T=1$~ms, $r=1$~rad/s, $|\bar x_j|\le V^*+2N/T$ and nonnegative estimates, $c_j(1)\ge1.32$ in Simulation~1 and $1.37$ in Simulation~2, against $2J=1.40$, so the condition of item (ii) asks $|F_j(\bar x_j)|\le1.32$, which holds for $|\bar x_j-\hat x_{2,j}|$ below about $0.6$~rad/s with the torque limit and estimates near the true values; in the runs the iteration takes $3.8$ to $4.0$ evaluations on average and at most $9$. Let $\bar\varepsilon_j=\hat x_{2,j+1/2}-\bar x_j$, $\chi_j=\tanh(\vartheta\hat x_{2,j+1/2})-\tanh(\vartheta\bar x_j)$ and $\hat\kappa:=(\hat\theta_1+k_1+\hat\theta_2\vartheta)/J$, for $\hat\theta_1+k_1\ge0$ and $\hat\theta_2\ge0$ the Lipschitz constant over $J$ of $\hat\psi'$, $\hat\psi$ the potential $\psi$ of Section~\ref{sec:iiobs} with $\hat\theta$ in place of $\theta$.

\begin{theorem}[Error recursions of \FEII\ and \MIDII\ against the Euler and midpoint models]\label{prop:fe}\label{prop:mid}
Let \FEII\ execute \eqref{eq:ii:literal} and \MIDII\ execute \eqref{eq:ii:mid} under Assumption~\ref{as:sampled} with exact samples and latency zero, and let the observer use the values of $J$, $K_L$, $\vartheta$ and the friction law of the plant, with $k_1>0$, $\theta_1+k_1>0$, $\theta_2\ge0$ and $\gamma_i>0$. For every $T>0$, every torque sequence and every solution of each step:
\begin{enumerate}
\item[(i)] Against the Euler model, under \FEII, $\varepsilon_j=0$ gives $\tilde\theta_{j+1}=-\frac1{k_1}(\gamma_iD_{\beta_i}(v_{j+1},v_j))_{i=1,2}$, nonzero whenever the velocity changes, so the invariant manifold is lost and $k_1$ enters the parameter-error recursion; the forward step of the skew coupling expands every state that it moves (the remark after Proposition~\ref{s5:prop:bridge}), and $V_{j+1}>V_j$ at some states.
\item[(ii)] For a torque that does not depend on the estimate, the velocity step of \FEII\ against the Euler model, linearized at zero velocity, has the multiplier $1-\hat\kappa T$, and, if $\hat\theta_1+k_1\ge0$ and $\hat\theta_2\ge0$, the forward step of its velocity term $(\hat\theta_1+k_1)v+\hat\theta_2\tanh(\vartheta v)$ is nonexpansive if and only if $\hat\kappa T\le2$ (Proposition~\ref{s5:prop:bridge}(i), $J\hat\kappa$ its smallest Lipschitz constant); under \MIDII, against the midpoint model, the multiplier is $(2-\hat\kappa T)/(2+\hat\kappa T)$, in $(-1,1)$ for every $T$ if and only if $\hat\kappa>0$, and the step of the friction model alone, a reflected resolvent (Proposition~\ref{s5:prop:bridge}(ii)), is nonexpansive for every $T$.
\item[(iii)] Under \MIDII, with the same regressor $\phi(\hat x_{2,j+1/2})$ in its velocity equation and its parameter law, the torque cancels from the error recursion, $\tilde\theta_{j+1}-\tilde\theta_j=\frac{T\vartheta}{J}\Gamma\phi(\hat x_{2,j+1/2})\bar\varepsilon_j$, which does not contain $k_1$, and the samples enter only through $y_j$ and $y_{j+1}-y_j$; against the midpoint model the error recursion is the implicit midpoint rule of the continuous-time error equation, so
\[
V_{j+1}-V_j=-\frac{T\vartheta}{J}\big[(\theta_1+k_1)\bar\varepsilon_j^2+\theta_2\bar\varepsilon_j\chi_j\big]\le-\frac{T\vartheta(\theta_1+k_1)}{J}\bar\varepsilon_j^2,
\]
with $\chi_j\bar\varepsilon_j\ge0$ since $\tanh$ is monotone: $\varepsilon_j=0$ implies $\varepsilon_{j+1}=0$, and $V_j\le V_0$.
\item[(iv)] Along every motion of the plant, the same balance holds under \MIDII\ up to a term every part of which carries as a factor a residual of the samples in the midpoint model: the realization adds no term of its own.
\end{enumerate}
\end{theorem}

Item~(iii) is the dissipation inequality of Proposition~\ref{prop:iilyap} over a step, $T$ times its rate at the midpoint error $\bar\varepsilon_j$: the \MIDII\ estimation error is dissipative through the damping $k_1$ and the plant friction, and the step adds no dissipation of its own. Under \FEII, at the true parameters and $T=1$~ms, $\hat\kappa T\le2$ fails if and only if $\vartheta>(2J/T-\theta_1-k_1)/\theta_2$, about $119.95$ in Simulation~1, every published value of $\vartheta$ but the $50$ of the sinusoidal test of the first study~\cite[Sec.~4.1]{CervantesPerez2026arXiv}; every explicit Runge-Kutta method has such a threshold, which a higher order moves without removing. The samples enter the velocity equation of \MIDII\ through $k_1T\bar x_j$, so its differentiation gain (Definition~\ref{fc:def:diffgain}) is $k_1T/J+O(T^2)$; that of \FEII, whose estimate receives $y_{j+1}$ through $k_1/J$, is exactly $k_1T/J$.

\subsection{Discrete-time realizations of the super-twisting observer}\label{sec:realizations}

The certificate of the sliding set is $\alpha_1|\tilde x_1|$; the step condition asks a dissipative remainder, which by Lemma~\ref{lem:chainstep} the selection gives when taken at the new error. The super-twisting realizations run on the samples and the model increment of the observer \eqref{eq:smobs} over one period, computed from the last sample,
\begin{equation}\label{eq:modelinc}
\Delta_j=T\Big[\frac1J\big(u_j-K_L\sin y_j\big)-\bar\theta_1\hat x_{2,j}-\bar\theta_2\tanh(\vartheta\hat x_{2,j})\Big].
\end{equation}
\ESSM\ executes, in the coordinates $\tilde x_{1,j}=\hat x_{1,j}-y_j$ and $\tilde x^{\rm f}_{2,j}=\hat x_{2,j}-(y_{j+1}-y_j)/T$ (the error of the forward secant),
\begin{equation}\label{eq:explicit}
\tilde x_{1,j+1}=\tilde x_{1,j}+T\tilde x^{\rm f}_{2,j}-T\alpha_2|\tilde x_{1,j}|^{1/2}\sgn(\tilde x_{1,j}),\qquad
\tilde x^{\rm f}_{2,j+1}=\tilde x^{\rm f}_{2,j}-T\alpha_1\sgn(\tilde x_{1,j})+T\rho_j ,
\end{equation}
with $\rho_j=\Delta_j/T-(y_{j+2}-2y_{j+1}+y_j)/T^2$, a recursion exact for any sampled plant. Let $\delta_\alpha:=\sqrt{\alpha_2^2-4\alpha_1}$ when $\alpha_2^2\ge4\alpha_1$.

\begin{theorem}[Period-two orbits and inactive injection of the explicit super-twisting map]\label{prop:es}
Let $\alpha_1,\alpha_2,T>0$.
\begin{enumerate}
\item[(i)] Let $\rho=0$. The map \eqref{eq:explicit} has period-two orbits with alternating signs if and only if $\alpha_2^2\ge4\alpha_1$, at every period $T$, with $\tilde x_1$ of amplitude proportional to $T^2$; the outer symmetric orbit has $|\tilde x_1|=T^2(\alpha_2+\delta_\alpha)^2/16$ and $\tilde x^{\rm f}_2=\pm T\alpha_1/2$, and is normally attracting for $\alpha_2^2>4\alpha_1$.
\item[(ii)] Let $0<|\rho|<\alpha_1$ be constant. Along any stretch of an even number $n$ of steps on which the signs of $\tilde x_1$ alternate, $\tilde x^{\rm f}_{2,j+n}=\tilde x^{\rm f}_{2,j}+nT\rho$: the injection contributes nothing. The map has no fixed point, and it has period-two orbits if and only if $|\rho|=\alpha_1/2$ and $\alpha_2^2\ge4\alpha_1$, each passing through $\tilde x_1=0$; over a period of any periodic orbit the mean of the injection $\alpha_1\sgn(\tilde x_{1,j})$ equals $\rho$, and along any orbit on which $\tilde x^{\rm f}_2$ is bounded its mean over $n$ steps tends to $\rho$ as $n\to\infty$, while at every step it takes a value in $\{-\alpha_1,0,\alpha_1\}$.
\item[(iii)] Let $\rho^{\rm x}_j:=\Delta_j/T-\big(x_2(t_{j+1})-x_2(t_j)\big)/T$ satisfy $|\rho^{\rm x}_j|\le\bar L<\alpha_1$. Then at every step with $\tilde x_{1,j}\ne0$, for every $T$ and every measurement noise, the velocity error $\hat x_{2,j}-x_2(t_j)$ changes by at least $T(\alpha_1-\bar L)$.
\item[(iv)] Let $\rho=0$ and $(\alpha_1,\alpha_2)=(c_1L,c_2\sqrt L)$ with $c_1,c_2,L>0$. The coordinates $\tilde x_1=LT^2a$, $\tilde x^{\rm f}_2=LTb$ conjugate \eqref{eq:explicit} to a map that depends on neither $L$ nor $T$, so every orbit of \eqref{eq:explicit} is an orbit of that map scaled by $LT^2$ in $\tilde x_1$ and by $LT$ in $\tilde x^{\rm f}_2$.
\end{enumerate}
\end{theorem}

Item~(ii) follows by summing the second equation of \eqref{eq:explicit} over the steps, with the first for the orbits at $|\rho|=\alpha_1/2$. Item~(iv) is the scaling of~\cite[Sec.~III, eqs.~(4a)--(4b), p.~2818]{YanYuYu2021}. For the gains $(100,1500)$ of the first study, at $T=1$~ms, the outer orbit has $|\tilde x_1|=0.562$~rad, and on it the output error oscillates by more than half a radian at $500$~Hz. By Lemma~\ref{lem:chainstep} with $f=\alpha_1|\cdot|$, \ESSM, taking the sign at the old error, leaves on these orbits the positive remainder $2\alpha_1|\tilde x_{1,j+1}|$ at every step. On the alternating stretches the injection averages to zero whatever the mismatch; at a constant mismatch it equals the equivalent injection only as a mean over many steps, never at a sample (item~(ii)): a low-pass filter of the explicit sign approaches that mean~\cite[Secs.~2.2 to~2.4]{Utkin2009}, whereas the implicit selection below gives it at each step on its discrete sliding set.

The implicit step evaluates the set-valued sign at the new error,
\begin{equation}\label{eq:implicitsta}
\hat x_{2,j+1}=\hat x_{2,j}+\Delta_j-T\alpha_1\xi_{j+1},\quad
\hat x_{1,j+1}=\hat x_{1,j}+T\hat x_{2,j+1}-T\alpha_2|\tilde x_{1,j+1}|^{1/2}\xi_{j+1},\quad
\xi_{j+1}\in\Sgn(\tilde x_{1,j+1}),
\end{equation}
with $\tilde x_{1,j+1}=\hat x_{1,j+1}-y_{j+1}$. It has a unique solution, the proximal map of the proper, convex and continuous function $\frac23T\alpha_2|\cdot|^{3/2}+T^2\alpha_1|\cdot|$ at a datum formed from the samples (Proposition~\ref{s5:prop:bridge}(ii)), which is the closed-form step of the implicit discretization of the super-twisting algorithm~\cite[Sec.~III, eq.~(11) and Lemma~2]{BrogliatoPolyakovEfimov2020}. Without the model increment it is the scheme of~\cite[eq.~(111), p.~74]{MirandaVillatoroCastanosBrogliato2025MCS}, written there as a resolvent~\cite[eq.~(114), p.~74]{MirandaVillatoroCastanosBrogliato2025MCS}, and the observer of~\cite[eqs.~(144a)--(144b), p.~76]{MirandaVillatoroCastanosBrogliato2025MCS} evaluates instead the model at the new state. Define the backward secant velocity error and the discrete mismatch
\begin{equation}\label{eq:discerr}
\tilde x_{2,j}^{\rm s}:=\hat x_{2,j}-\frac{y_j-y_{j-1}}{T},\qquad \rho^{\rm s}_j:=\frac{\Delta_j}{T}-\frac{y_{j+1}-2y_j+y_{j-1}}{T^2},
\end{equation}
both computed from the samples, the inputs and the observer state. The \emph{discrete sliding set} at $j$ is $\tilde x_{1,j}=\tilde x_{1,j+1}=0$; on it at $j-1$ and $j$ a realization needs the selection $\rho^{\rm s}_j\in\alpha_1\Sgn(0)$, the discrete sliding condition
\begin{equation}\label{s5:eq:dsc}
|\rho^{\rm s}_j|\le\alpha_1,
\end{equation}
which a bound on $\rho_{\rm e}$ does not ensure, since $\rho^{\rm s}_j$ replaces the acceleration by a second difference of the samples.

\begin{theorem}[Discrete sliding set and discrete equivalent injection of \IsSM]\label{thm:istar}
\IsSM\ executes \eqref{eq:implicitsta} by its closed form with $\alpha_1=1.1L+4N/T^2$ and $\alpha_2=1.5\sqrt L$; its model increment, written $\bar\Delta_j$ and used in place of $\Delta_j$ in \eqref{eq:implicitsta} and \eqref{eq:discerr}, is \eqref{eq:modelinc} with the average $(u_{j-1}+u_j)/2$ of the two torques that the second difference sees; its identifier, with an implicit covariance update, is fed the selection $\alpha_1\xi_{j+1}$, with the regressor $\phi$ and the model terms of $\bar\Delta_j$ averaged over $[t_{j-1},t_{j+1}]$ with the weight of a second difference along the ramp through $\hat x_{2,j}$ and $\hat x_{2,j+1}$; and its output, once the output error has vanished over a window of the last samples, averages the velocity states over at most $\bar m$ samples, corrected by the model accelerations, with the friction of each period at its mean over the period, the newest along the trajectory of the model, and by the mean of the valid residuals (at samples where $|\hat x_2|$ is at least a declared reversal threshold), the window of~\cite[Thm.~1]{HaimovichSeeberAldanaLopezGomezGutierrez2022LCSS} for a declared model residual. Let $\rho^{\rm s}$ be \eqref{eq:discerr} with $\bar\Delta_j$.
\begin{enumerate}
\item[(i)] For \eqref{eq:implicitsta} with any $\alpha_1>0$, $\alpha_2\ge0$ and $T>0$, if $\rho^{\rm s}_j\equiv\rho^{\rm s}$ with $|\rho^{\rm s}|<\alpha_1$, the error $(\tilde x_{1,j},\tilde x^{\rm s}_{2,j})$ reaches $(0,0)$ exactly in finitely many steps and stays there with $\alpha_1\xi_{j+1}=\rho^{\rm s}$.
\item[(ii)] On the discrete sliding set at $j$, $\hat x_{2,j+1}=(y_{j+1}-y_j)/T$, whatever the gains; on it at $j-1$ and $j$, $\alpha_1\xi_{j+1}=\rho^{\rm s}_j$, and the error remains on the discrete sliding set while $|\rho^{\rm s}_j|\le\alpha_1$.
\item[(iii)] With exact samples, if the error is on the discrete sliding set over the window and over the samples of the residual average, at least one residual is valid, and the acceleration of the plant equals that of the model up to a constant, the delivered estimate equals $x_2(t_j)$, for every torque sequence; if every residual is valid and the acceleration of the plant departs from that of the model, corrected by the mean residual, by at most $\delta$ on the window, its error is at most $\bar mT\delta/2$, for $\bar m=1$ the information floor for that residual.
\end{enumerate}
\end{theorem}

The output of \IsSM\ is declared in closed form. Let $\hat a_i$ be the model acceleration of $[t_i,t_{i+1}]$, the held torque $u_i$ over $J$ minus the gravity term averaged over the period and the friction of the model at its mean over the period along the trajectory of the model, $r_i:=(\hat x_{2,i}-\hat x_{2,i-1})/T-\frac12(\hat a_{i-2}+\hat a_{i-1})$ its residual, the reversal zone $|\hat x_{2,i+1}|<v_{\rm rev}$ with $v_{\rm rev}:=3/\vartheta+\bar d_2T/2+2N/T$ and $\bar d_2:=\sup_t|\ddot x_d(t)|$, which is $0.0226$~rad/s in Simulation~1 and $0.0262$~rad/s in Simulation~2 with the encoder, and $\bar r_j$ the mean of $r_i$ over the samples, among the last $p=10\bar m$, whose two preceding periods lie outside that zone. Then
\begin{equation}\label{eq:istarout}
\hat v_j=\frac1{m_j}\sum_{i=j-m_j+1}^{j}\hat x_{2,i}+\frac T{m_j}\sum_{l=1}^{m_j}\Big(m_j-l+\frac12\Big)\big(\hat a_{j-l}+\bar r_j\big),
\end{equation}
where $m_j\le\bar m$ is the largest window whose periods from $t_{j-2}$ back to $t_{j-m_j}$ lie outside the reversal zone, and $\bar m=4$ is the window of~\cite[Thm.~1]{HaimovichSeeberAldanaLopezGomezGutierrez2022LCSS} for the declared residual $1$~rad/s$^2$ and the encoder, $\bar m=1$ with exact samples; until the position error has vanished at the last $p+2$ samples, $\hat v_j=\hat x_{2,j}$.

The increment $4N/T^2$ is a declared departure from the rule, which does not see the quantization: the second difference of the quantization error is at most $4N/T^2$, $12.27$ at $T=1$~ms, so the encoder alone cannot move the error off the discrete sliding set. It raises $\alpha_1$, and where the bound is not met it also widens the set of mismatches that keep the error there. Without it the runs of Simulation~1 are unchanged; in Simulation~2 $J_3$ of \IsSM\ rises from $7.57\times10^{-4}$ to $1.31\times10^{-3}$~rad/s, the outcome against \MIDII\ unchanged; in the relay test of the second study with nominal parameters near zero, outside the guarantee, it decides the outcome (Section~\ref{s8:sec:license}). At fixed $N$ the increment grows without bound as $T\to0$, so with the encoder the consistency of Definition~\ref{fc:def:realization} asks the resolution to be refined with the period, $N=O(T^2)$. At fixed $N$ the information floor $E^*(T)=LT/2+2N/T$ of Section~\ref{sec:fair} is smallest at $T^*=2\sqrt{N/L}$, $0.72$~ms for $L=23.75$ and $0.62$~ms for $L=32.4$, where $E^*=2\sqrt{LN}$, of the order $\sqrt{LN}$ of the accuracy of the continuous-time observer under noise~\cite[Thm.~2]{Levant1998Automatica}: the published period of $1$~ms lies near the period at which the discrete floor recovers the continuous-time order. Under a constant mismatch the implicit step has no counterpart of the orbits of \ESSM. On the discrete sliding set the selection $\alpha_1\xi_{j+1}$ is the discrete equivalent output injection, from which the identifier estimates the friction with no filter, and neither the gains nor the nominal parameters enter the velocity estimate. The declared difference of the pattern of equal initial estimates (Section~\ref{sec:fair}) therefore acts only before \IsSM\ reaches its discrete sliding set, and a larger bound only enlarges the class of cases on which it stays there, the discrete counterpart of the reduction property of Section~\ref{s8:sec:ct}.

\begin{lemma}[Discrete-time sliding mode of the implicit step]\label{lem:dsm}
Let $\alpha_1>0$, $\alpha_2\ge0$, $T>0$, and let the discrete mismatch be constant, $\rho^{\rm s}_j\equiv\rho$ with $|\rho|<\alpha_1$. In the error coordinates $(\tilde x_{1,j},\tilde x^{\rm s}_{2,j})$ the step \eqref{eq:implicitsta} is a map $F_\rho$ of $\mathbb R^2$ into itself, and its selection is $\xi_{j+1}=\sat\big(w/(T^2\alpha_1)\big)$ at the datum $w=\tilde x_{1,j}+T\tilde x^{\rm s}_{2,j}+T^2\rho$.
\begin{enumerate}
\item[(i)] $F_\rho$ is continuous.
\item[(ii)] The set $\mathcal N_\rho$ on which $|w|<T^2\alpha_1$ and $|\tilde x_{1,j}-T^2\rho|<T^2\alpha_1$ is open and contains the segment $\mathcal D_\rho$ on which $\tilde x_{1,j}=0$ and $|\tilde x^{\rm s}_{2,j}+T\rho|<T\alpha_1$, the states from which the error is on the discrete sliding set at $j$, the inequality being strict; $F_\rho(\mathcal N_\rho)=\mathcal D_\rho$ and $F_\rho(\mathcal D_\rho)=\{(0,0)\}$.
\item[(iii)] Every point of $\mathcal D_\rho$ has a segment of preimages in $\mathcal N_\rho$, so $F_\rho$ is invertible at none of them, and for every $k\ge1$ the equation $F^k_\rho(\tilde x_{1,j},\tilde x^{\rm s}_{2,j})=(0,0)$ has more than one solution, an open set of them for $k\ge2$.
\item[(iv)] On $\mathcal N_\rho$ the selection $\xi_{j+1}=w/(T^2\alpha_1)$ is the only value of the injection for which $\tilde x_{1,j+1}=0$; it is affine in the datum $w$, so the injection that enforces the discrete-time sliding mode on $\mathcal N_\rho$ is continuous.
\end{enumerate}
A discrete-time sliding mode therefore takes place on $\mathcal D_\rho$, a subset of the manifold $\tilde x_1=0$~\cite[Definition and eq.~(3)]{DrakunovUtkin1989DTSM}, \cite[Sec.~2, Definition, p.~1030]{DrakunovUtkin1992}, and the point $(0,0)$ that Theorem~\ref{thm:istar}(i) reaches is a sliding mode point~\cite[Sec.~2, Definition~2, p.~1031]{DrakunovUtkin1992}.
\end{lemma}

\begin{remark}[Dry friction in the implicit step]\label{rem:dryfriction}
Imposing on the error the property of dry friction through the set-valued sign is the usual objective of sliding-mode design, and the implicit step keeps that property: from \eqref{eq:implicitsta} and \eqref{eq:discerr}, $\tilde x_{1,j+1}$ satisfies $w\in\tilde x_{1,j+1}+T\alpha_2|\tilde x_{1,j+1}|^{1/2}\sgn(\tilde x_{1,j+1})+T^2\alpha_1\Sgn(\tilde x_{1,j+1})$, which is a backward Euler step of a dry-friction law with load $w$ and breakaway level $T^2\alpha_1$. The error sticks, $\tilde x_{1,j+1}=0$, if and only if $|w|\le T^2\alpha_1$, whatever $\alpha_2$, with the reaction $T^2\alpha_1\xi_{j+1}$ unique and equal to the load (by Lemma~\ref{lem:dsm}(iv)). For $\alpha_2=0$ this is the friction algorithm of~\cite[Sec.~III-A, eqs.~(14a)--(14c)]{Kikuuwe2005Friction}, with the force at the new velocity, not the old one~\cite[Sec.~III-B]{Kikuuwe2005Friction}; the implicit discretization of sliding-mode control originates in such simulations of set-valued friction~\cite[Sec.~1]{BrogliatoPolyakov2021IJRNC}. The explicit map \eqref{eq:explicit}, with the sign at the old error, has no point of rest at a constant nonzero mismatch, and its injection equals the mismatch only in mean (Theorem~\ref{prop:es}(ii)).
\end{remark}

\begin{proposition}[Explicit and implicit steps of the sign]\label{s8:prop:dich}
Let $k>0$, let $f_{\rm d}$ be measurable with $|f_{\rm d}|\le D<k$, and call a sign a map $F$ with $F(s)=\{\sgn(s)\}$ for $s\ne0$ and $F(0)\subseteq[-1,1]$, possibly empty or one point.
\begin{enumerate}
\item[(i)] Read in the sense of Filippov, $\dot\sigma=-kF(\sigma)+f_{\rm d}(t)$ has, for every sign $F$, the solutions of $\dot\sigma\in-k\Sgn(\sigma)+f_{\rm d}(t)$; on an interval on which a solution stays at $\sigma=0$, the selection of $k\Sgn(0)$ equals $f_{\rm d}(t)$ at almost every $t$, the equivalent injection, bounded by the gain and independent of it~\cite[Sec.~4.1, eq.~(7), p.~1253]{DavilaFridmanPoznyak2006IJC}.
\item[(ii)] The graphical limit~\cite[Def.~5.32]{RockafellarWets1998} of the approximations $\sat(\cdot/\Phi)$ of the sign, as $\Phi\to0$, is $\Sgn$.
\item[(iii)] Let $f_{\rm d}$ be constant, $u_{\rm eq}:=-f_{\rm d}$ and $T>0$. After its first change of sign, the explicit step $\sigma_{j+1}=\sigma_j+T(u_j+f_{\rm d})$, $u_j=-k\sgn(\sigma_j)$, keeps $|\sigma_j-Tf_{\rm d}|\le Tk$, with $|u_j-u_{\rm eq}|\ge k-|f_{\rm d}|$ at every step with $\sigma_j\ne0$, and the mean of $u_j$ over $N$ consecutive steps differs from $u_{\rm eq}$ by at most $2k/N$; the implicit step reaches $\sigma=0$ and stays there with $u_j=u_{\rm eq}$. Both sequences lie within $T(k+|f_{\rm d}|)$ of the Filippov solution at the samples.
\item[(iv)] Let a realization of the super-twisting observer evaluate a single-valued sign finitely many times over each step, with weights fixed by its method and $T$, so that the injection that it applies over a step lies in a finite set $S$, $S=\{-\alpha_1,0,\alpha_1\}$ for a one-stage step, explicit or implicit. At every step $j$ that starts on the discrete sliding set and at which the discrete equivalent injection $\rho^{\rm s}_j$ of \eqref{eq:discerr}, with its model increment, lies outside $S$, the applied injection differs from it by at least $\operatorname{dist}(\rho^{\rm s}_j,S)>0$; the realization does not keep the equivalent injection and is not proper.
\end{enumerate}
\end{proposition}

Item~(i) holds because Filippov's right side at a point is the intersection, over its neighborhoods and over the sets of measure zero removed from them, of the closed convex hulls of the values of the right side~\cite[\S~1, Def.~I and eq.~(6)]{Filippov1960DiscontinuousRHS}, so the value of a sign at zero never enters; (ii) because $\sat(\cdot/\Phi)$ takes every value of $[-1,1]$ on $[-\Phi,\Phi]$. Item~(iii) holds because the explicit step moves by $T(f_{\rm d}-k)$ from $\sigma_j>0$ and by $T(f_{\rm d}+k)$ from $\sigma_j<0$, the implicit step is $\sigma_{j+1}=0$ whenever $|\sigma_j+Tf_{\rm d}|\le Tk$, and $\frac1N\sum_{i=j}^{j+N-1}u_i-u_{\rm eq}=(\sigma_{j+N}-\sigma_j)/(NT)$. Item~(iv) holds because a point outside a finite set lies at a positive distance from it, while the class of the guarantee contains constant mismatches outside $S$ and below $\alpha_1$ (Proposition~\ref{imp:prop:sm}). The state depends on where the selection is taken only at order $T$, the input at order one: the explicit input converges to $u_{\rm eq}$ only in mean, as the output of a low-pass filter~\cite[Secs.~2.2 to~2.4]{Utkin2009}, ``the result of an infinite switching frequency''~\cite[Sec.~4.1, p.~1253]{DavilaFridmanPoznyak2006IJC}, and the implicit input equals it at every step. Item (iv) covers every fixed-step solver applied to a single-valued sign; Theorem~\ref{prop:es} shows its mechanism for forward Euler, whose injection takes at every step a value in $\{-\alpha_1,0,\alpha_1\}$ and equals the mismatch only as a mean over many steps (Theorem~\ref{prop:es}(ii)), while \IsSM\ applies $\alpha_1\xi_{j+1}=\rho^{\rm s}_j$ on its discrete sliding set (Theorem~\ref{thm:istar}(ii)). By Lemma~\ref{lem:chainstep} with $f=|\cdot|$, the explicit step leaves the remainder $2|\sigma_{j+1}|$ at every change of sign and the implicit one $-D_{|\cdot|}(\sigma_j,\sigma_{j+1})\le0$. The identifier needs a zero remainder of its regression.

\begin{proposition}[Regressor of a sampled regression]\label{prop:regressor}
Let an identifier with the implicit covariance update $G_{j+1}^{-1}=G_j^{-1}+T\hat\phi_j\hat\phi_j^\top$ and $\hat\Delta_{\theta,j+1}=\hat\Delta_{\theta,j}+TG_{j+1}\hat\phi_j(z_j-\hat\phi_j^\top\hat\Delta_{\theta,j})$ receive $z_j=\int_{t_{j-\ell}}^{t_{j+1}}\varpi(t)\,\phi(x_2(t))^\top\Delta_\theta\,dt$, a mean of $\phi(x_2)^\top\Delta_\theta$ with a weight $\varpi\ge0$ of unit integral, and let $e_j:=z_j-\hat\phi_j^\top\Delta_\theta$ and $\mathcal V_j:=\tilde\Delta_{\theta,j}^\top G_j^{-1}\tilde\Delta_{\theta,j}$.
\begin{enumerate}
\item[(i)] $\mathcal V_{j+1}-\mathcal V_j=Te_j^2-T(\hat\phi_j^\top\tilde\Delta_{\theta,j}-e_j)^2/(1+T\hat\phi_j^\top G_j\hat\phi_j)$; $e_j=0$ for every $\Delta_\theta$ if and only if $\hat\phi_j=\int_{t_{j-\ell}}^{t_{j+1}}\varpi\,\phi(x_2)\,dt$, and then $\mathcal V_{j+1}\le\mathcal V_j$.
\item[(ii)] If $\phi_i=\beta_i'$ with $\beta_i$ convex and $C^1$, $x_2$ is a ramp from $a$ to $b\ne a$ and $\varpi$ is uniform, that mean is the discrete gradient $(\beta_i(b)-\beta_i(a))/(b-a)$, and the regressor $\phi(a)$ leaves $e_j=\sum_i\Delta_{\theta,i}D_{\beta_i}(b,a)/(b-a)$, of the sign of $b-a$ when $\Delta_\theta\ge0$.
\end{enumerate}
\end{proposition}

By the update, $\tilde\Delta_{\theta,j+1}=G_{j+1}(G_j^{-1}\tilde\Delta_{\theta,j}+T\hat\phi_je_j)$, and expanding $\mathcal V_{j+1}$ gives (i); (ii) is the fundamental theorem of calculus and Lemma~\ref{lem:chainstep}. On the discrete sliding set the selection of \IsSM\ is $\rho^{\rm s}_j$, the mean of the acceleration over $[t_{j-1},t_{j+1}]$ with the triangular weight of a second difference, and its regressor the mean of $\phi$ with that weight along the ramp through $\hat x_{2,j}$ and $\hat x_{2,j+1}$ (Theorem~\ref{thm:istar}): item (i). A regressor $\phi(\hat x_{2,j})$ leaves by (ii), at each reversal, an error of the sign of the change of velocity, correlated with the regressor, so the averaging condition under which the identifier converges~\cite[eq.~(23) and Thm.~1, p.~1255]{DavilaFridmanPoznyak2006IJC} fails. The output needs the same zero remainder: \IsSM\ evaluates the friction of each period of its window as its mean along the trajectory of the model, explicitly and causally.

A bound on the discrete mismatch, computed before any run, is needed for the discrete sliding condition. 

\begin{proposition}[A priori bound on the discrete mismatch]\label{sm7:prop:stickclass}
For the plant \eqref{eq:plant}, from $|x_2(0)|\le V^*(\theta^-)$ (Lemma~\ref{lem:vbound}), with the torque held over each period within its limit, exact samples, $0\le\bar\theta_1\le\theta_1/J$ and $\bar\theta_2\ge0$, if the error of \IsSM\ is on the discrete sliding set at $j-1$, then $|\rho^{\rm s}_j|\le\max\{B_+,B_-,B_0\}$, with $\rho^{\rm s}_j$ of \eqref{eq:discerr} for the increment $\bar\Delta_j$ of Theorem~\ref{thm:istar}, $\bar v=V^*(\theta^-)$, $\bar M=(u_{\max}+K_L+\theta_1\bar v+\theta_2)/J$, $B_{\rm g}=K_L(\bar M+\bar v^2)T^2/(12J)$ and
\begin{gather*}
B_+=\max_{0\le v\le\bar v}\Big[\frac{\theta_1}J\min\Big\{v+\frac{(u_{\max}+K_L)T}{2J},\bar v\Big\}-\bar\theta^\top\phi(v)\Big]+\frac{\theta_2}J+B_{\rm g},\\
B_-=\frac{\theta_1\bar MT}{2J}+\bar\theta_2+B_{\rm g},\\
B_0=\Big|\frac{\theta_2}J-\bar\theta_2\Big|+\min\Big\{\frac{\theta_2}J,\bar\theta_2\Big\}\min\{2,2\vartheta\bar MT\}+\Big|\frac{\theta_1}J-\bar\theta_1\Big|\bar MT+\frac{\bar\theta_1\bar MT}2+B_{\rm g}.
\end{gather*}
With the box reduced to the identified values, at $T=1$~ms, the bound is at most $34.10$, the value of $B_0$, with the data of Simulation~1 and $304.92$, that of $B_+$, with those of Simulation~2, so the gain $\alpha_1=1.1L$ guarantees \eqref{s5:eq:dsc} before any run for $L\ge31.00$ and $L\ge277.20$.
\end{proposition}

The two minima in $B_0$ split the friction term: $|\theta_2/J-\bar\theta_2|$ is its continuous-time part, and the rest bounds the difference between the mean of $\tanh(\vartheta x_2)$ with the weight of the second difference and $\tanh(\vartheta\hat x_{2,j})$, at most $2$ and, since on the discrete sliding set $\hat x_{2,j}$ is the mean of $x_2$ over $[t_{j-1},t_j]$, within $2\bar MT$ of $x_2$ on $[t_{j-1},t_{j+1}]$, at most $2\vartheta\bar MT$. At $T=1$~ms, $\vartheta\bar MT>100$ in both simulations, so the first branch is active and the numbers are those of the jump.

\begin{remark}[Consistency of the discrete bound and the discrete gain rule]\label{rem:discreterule}
As $T\to0$, $B_{\rm g}\to0$, $B_0\to|\theta_2/J-\bar\theta_2|$, $B_-\to\bar\theta_2$, and $B_+\to\max_{0\le v\le\bar v}\big[(\theta_1/J-\bar\theta_1)v-\bar\theta_2\tanh(\vartheta v)\big]+\theta_2/J$, which in both simulations equals the continuous-time bound $\bar\rho_{\rm e}$ of Corollary~\ref{cor:rhoe} to the digits shown, $23.75$ and $304.92$, both above $\bar\theta_2$. The discrete condition \eqref{s5:eq:dsc} thus recovers the continuous one as the period tends to zero, and at a fixed period it is stronger: the continuous rule at $L=\bar\rho_{\rm e}=23.75$ gives $\alpha_1=26.13<34.10$. The rule that meets both before any run, with exact samples, is the continuous rule at $L\ge\max\{\bar\rho_{\rm e},B(T)/1.1\}$, $B(T)$ the bound of Proposition~\ref{sm7:prop:stickclass}: $L\ge31.00$ in Simulation~1 and $L\ge277.20$ in Simulation~2. The published pair $(100,1500)$ of Simulation~1 meets it.
\end{remark}

With the published gains of Simulation~1, $\alpha_1=100>34.10$, and with the rule at $L\ge277.20$ in Simulation~2, the runs start on the discrete sliding set: the plant at rest and $x_d$ with its first two derivatives zero at $t=0$ give $u_0=0$, $y_1=y_0$ and $\rho^{\rm s}_0=0$, so $\tilde x_{1,1}=0$. By induction the error then stays on the discrete sliding set at every sample, with exact samples, before any run, and the assumption below is not needed for these runs. It is needed with the encoder, whose quantization this bound covers only through the increment $4N/T^2$, at gains below the discrete rule, and from initial states off the set.

\begin{assumption}[Reaching of the discrete sliding set by \IsSM]\label{hyp:istar}
Under the discrete mismatch of each run, the error of \IsSM\ reaches its discrete sliding set from the initial states of the runs.
\end{assumption}

\begin{proposition}[Separation of the \IsSM\ loop on the discrete sliding set]\label{sm7:prop:separation}
Let \IsSM\ run in closed loop with \eqref{eq:control} on the samples of any sampled plant, and let its output error vanish on a stretch of samples. Then, after the first sample of that stretch, its velocity states are the backward differences of the samples and its identifier receives $\rho^{\rm s}$ with the regressor averaged along the ramp through those differences, whatever $\alpha_1$ and $\alpha_2$ are, so that, from a common state at a sample of the stretch, its loop coincides at every later sample of it with the loop in which the law receives that function of the samples.
\end{proposition}

On the discrete sliding set the sign gain multiplies no signal of the loop, so the runs of \IsSM\ that stay on that set at every sample are the same for every $L$ on a half line, while the ripple of \ESSM\ grows with $L$. In particular, the runs of \IsSM\ at the rule's $L=23.75$ in Simulation~1 and at the published values of $L$ in Simulation~2 coincide with those of the discrete rule of Remark~\ref{rem:discreterule}, $L=31.00$ and $L=277.20$, which keep the discrete sliding set before any run: with both measurements, both information patterns and the twelve settings of the grid of Simulation~2, their indices differ by less than $2\times10^{-10}$ in relative terms, the rounding of the arithmetic. The rows of \IsSM\ in Section~\ref{sec:val} are therefore rows of the discrete rule, and the identified friction values that enter $L$ (Section~\ref{sec:fair}) do not affect them, since every friction box whose bound lies on that half line gives the same runs. The friction model enters \IsSM\ there only evaluated at a datum, so its stiffness enters no condition on that set.

\subsection{The closed loop of both representatives}\label{iss:sec}

Both representatives feed the law \eqref{eq:udisc} at $t_j$ (Section~\ref{sec:loop}). We bound the loop for any observer by a gain and two constants that it delivers, and derive these for each representative from its own error equation. Write $e_2:=x_2-\dot x_d$, $z_j:=[e_1(t_j),e_2(t_j)]^\top=:[e_{1,j},e_{2,j}]^\top$, $\eta_j:=y_j-x_1(t_j)$, $\tilde v_j:=\hat v_j-x_2(t_j)$, $\tilde\theta_j:=\hat\theta_j-\theta$, $\phi(v):=[v,\tanh(\vartheta v)]^\top$, $k_v':=k_v-\theta_1/J$ and $\bar d_i:=\sup_t|x_d^{(i)}(t)|$; with the box of Assumption~\ref{as:plant} reduced to the identified values (Proposition~\ref{sm7:prop:stickclass}) every constant below is a number. Let $\Lambda:=\left[\begin{smallmatrix}1-k_pT^2/2&T-k_vT^2/2\\-k_pT&1-k_vT\end{smallmatrix}\right]$, $b:=[T^2/2,T]^\top$,
\begin{gather*}
w_j:=-k_p\eta_j-k_v\tilde v_j+\tfrac1J\big(\hat\theta_j^\top\phi(\hat v_j)-\theta^\top\phi(x_2(t_j))+K_L(\sin y_j-\sin x_1(t_j))\big),\\
a^{\rm h}_j(s):=\tfrac1J\big[\theta^\top\phi(x_2(t_j))-\theta^\top\phi(x_2(t_j+s))+K_L(\sin x_1(t_j)-\sin x_1(t_j+s))\big]-\ddot x_d(t_j+s)+\ddot x_d(t_j),
\end{gather*}
and $r^{\rm h}_j:=\int_0^T[T-s,1]^\top a^{\rm h}_j(s)\,ds$, the plant acceleration over the period that a law evaluating its terms at $t_j$ does not see (clause (c) of Section~\ref{sec:loop}). For $c\in\{c_1,c_2,c_u\}:=\{[1,0],[0,1],[k_p,k_v]\}$, $c_uz_j$ being the part of $u^{\rm c}_j/J$ that the tracking error commands, and $\beta\in\{b,\iota_1,\iota_2\}$, $\iota_i$ the columns of $I$, let $\gamma^\beta_c:=\sum_{k\ge0}|c\Lambda^k\beta|$ and $\zeta_c(z):=\sup_{k\ge0}|c\Lambda^kz|$. Let $\bar M:=(u_{\max}+K_L+\theta_1V^*+\theta_2)/J$, $\bar\psi(s):=(\frac{\theta_1\bar M+K_LV^*}J+\bar d_3)s+\frac{\theta_2}J\min\{2,\vartheta\bar Ms\}+\frac{K_L\bar M}{2J}s^2$ and $[\bar R_1,\bar R_2]^\top:=\int_0^T[T-s,1]^\top\bar\psi(s)\,ds$.

\begin{lemma}[Input-to-state stability of the published law]\label{iss:lem:law}
Let Assumption~\ref{as:sampled} hold and the torque not saturate at $t_{j_0},\dots,t_{j-1}$.
\begin{enumerate}
\item[(i)] $z_{n+1}=\Lambda z_n+bw_n+r^{\rm h}_n$ for $j_0\le n<j$.
\item[(ii)] $\Lambda$ is Schur if and only if $k_pT/2<k_v<2/T$, and then every $\gamma^\beta_c$ and $\zeta_c(z)$ is finite and $|cz_j|\le\zeta_c(z_{j_0})+\gamma^b_c\max_{j_0\le n<j}|w_n|+\sum_{i=1,2}\gamma^{\iota_i}_c\max_{j_0\le n<j}|r^{\rm h}_{i,n}|$.
\item[(iii)] If $k_v'>0$, $|\tilde v_n|\le X$ and $|\tilde\theta_{i,n}|\le\bar\Theta_i$, $i=1,2$, then $|w_n|\le\max\{k_v'X,\frac{\theta_2}J\min\{2,\vartheta X\}\}+(k_p+\frac{K_L}J)N+\frac1J(\bar\Theta_1|\hat v_n|+\bar\Theta_2)$; if $|x_2(0)|\le V^*$ (Lemma~\ref{lem:vbound}), then $|r^{\rm h}_{i,n}|\le\bar R_i$ for every $n$.
\end{enumerate}
\end{lemma}

Since $\hat\theta_n^\top\phi(\hat v_n)-\theta^\top\phi(x_2(t_n))=\tilde\theta_n^\top\phi(\hat v_n)+\theta_1\tilde v_n+\theta_2\varsigma_n$ with $\varsigma_n:=\tanh(\vartheta\hat v_n)-\tanh(\vartheta x_2(t_n))$, the input of Lemma~\ref{iss:lem:law}(i) is $w_n=-k_v'\tilde v_n+\frac{\theta_2}J\varsigma_n-k_p\eta_n+\frac1J\big(\tilde\theta_n^\top\phi(\hat v_n)+K_L(\sin y_n-\sin x_1(t_n))\big)$. The friction channel $\frac{\theta_2}J\varsigma_n$ opposes the damping channel $-k_v'\tilde v_n$ and is capped at $2\theta_2/J$, while its slope at zero velocity, $\theta_2\vartheta/J$, is the stiffness of Section~\ref{sec:setup}.

\begin{theorem}[Loop condition for any realization]\label{iss:thm:loop}
Let Assumption~\ref{as:sampled} hold, $k_pT/2<k_v<2/T$, $k_v'>0$ and $|x_2(0)|\le V^*$, and let a realization (Definition~\ref{fc:def:realization}) deliver $\hat v_j$, $\hat\theta_j$ at $t_j$ with, for every $j\ge j_0$,
\[
|\tilde v_j|\le X_0'+\kappa\max_{j_0\le n\le j}|e_{2,n}|,\qquad|\tilde\theta_{i,j}|\le\bar\Theta_i,\ i=1,2,\qquad\mu_{\rm sg}:=\gamma^b_{c_2}\Big[k_v'\kappa+\frac{\bar\Theta_1(1+\kappa)}J\Big]<1 .
\]
Let $X(E):=X_0'+\kappa E$, $\bar W(E):=\max\{k_v'X(E),\frac{\theta_2}J\min\{2,\vartheta X(E)\}\}+(k_p+\frac{K_L}J)N+\frac1J\big(\bar\Theta_1(\bar d_1+E+X(E))+\bar\Theta_2\big)$ and, for each $c$, $F_c(E):=\zeta_c(z_{j_0})+\gamma^b_c\bar W(E)+\gamma^{\iota_1}_c\bar R_1+\gamma^{\iota_2}_c\bar R_2$.
\begin{enumerate}
\item[(i)] The iteration $E_{k+1}=F_{c_2}(E_k)$, $E_0=0$, converges to the least fixed point $E^*$ of $F_{c_2}$.
\item[(ii)] If $\bar U:=(\theta_1+\bar\Theta_1)(\bar d_1+E^*+X(E^*))+\theta_2+\bar\Theta_2+K_L+J(\bar d_2+F_{c_u}(E^*)+k_pN+k_vX(E^*))\le u_{\max}$, the torque does not saturate at any $t_j$, $j\ge j_0$, and there $|e_{1,j}|\le F_{c_1}(E^*)$, $|e_{2,j}|\le E^*$ and $|u^{\rm c}_j|\le\bar U$.
\item[(iii)] (i) and (ii) hold with the maximum in $\bar W$ replaced by $(k_v'+\theta_2\vartheta/J)X(E)$ and $k_v'$ by $k_v'+\theta_2\vartheta/J$ in $\mu_{\rm sg}$, the test that treats the friction channel as a linear gain. It needs $\kappa<1/(\gamma^b_{c_2}(k_v'+\theta_2\vartheta/J))$, the capped form $\kappa<1/(\gamma^b_{c_2}k_v')$.
\end{enumerate}
\end{theorem}

The theorem uses nothing of the observer but $(\kappa,X_0',\bar\Theta)$. On its discrete sliding set the velocity states of \IsSM\ are backward differences of the samples (Theorem~\ref{thm:istar}(ii)), and its output averages $m$ of them and adds model accelerations. Let $a_i:=(x_2(t_{i+1})-x_2(t_i))/T$ and $a^\natural_i:=\frac2{T^2}\int_0^Ts\,\dot x_2(t_i+s)\,ds$.

\begin{lemma}[Interface constants of \IsSM]\label{iss:lem:ism}
Let Assumption~\ref{hyp:istar} hold, let the error of \IsSM\ be on its discrete sliding set at $t_{j-m},\dots,t_{j-1}$ and its output be $\hat v_j=\frac1m\sum_{i=j-m+1}^{j}\hat x_{2,i}+\frac Tm\sum_{l=1}^m(m-l+\frac12)\hat a_{j-l}$, $\hat a_i$ the model acceleration it assigns to $[t_i,t_{i+1}]$, the held torque over $J$ minus its model terms plus its mean residual (Theorem~\ref{thm:istar}).
\begin{enumerate}
\item[(i)] $\tilde v_j=\frac{\eta_j-\eta_{j-m}}{mT}+\frac Tm\sum_{l=1}^m\big[(m-l)(\hat a_{j-l}-a_{j-l})+\frac12(\hat a_{j-l}-a^\natural_{j-l})\big]$, in which the torque cancels.
\item[(ii)] Let the output at each $t_j$, $j\ge1$, average $m_j\le\bar m$ such states, and let residuals $\bar\delta(m)$ with $|\tilde v_j-\frac{\eta_j-\eta_{j-m_j}}{m_jT}|\le\frac{m_jT}2\bar\delta(m_j)$, a bound $X_0\ge|\tilde v_0|$, an accumulated regression error $S_e\ge|T\sum_{i<j}\hat\phi_ie_i|$ for every $j$ ($e_i$ of Proposition~\ref{prop:regressor}) and $d_0\ge|\tilde\Delta_{\theta,0}|$ be declared. Then \IsSM\ meets the hypothesis of Theorem~\ref{iss:thm:loop} with $\kappa=0$, $X_0'=\max\{X_0,\max_{m\le\bar m}X(m)\}$, $X(m):=\frac{2N}{mT}+\frac{mT}2\bar\delta(m)$, and $\bar\Theta_1=\bar\Theta_2=\Theta_{j_0}$, where $\Theta_j:=J(\lambda_{\max}(G_0^{-1})d_0+S_e)/\lambda_{\min}(G_j^{-1})$ is nonincreasing and computed at $t_j$.
\end{enumerate}
\end{lemma}

\MIDII\ delivers $\hat v_j=\hat x_{2,j}$ and $\hat\theta_j$ of \eqref{eq:ii:mid}. With $r^{\rm v}_j$, $r^{\rm f}_j$, $\bar\varepsilon_j$, $\chi_j$ and $V_j$ as in Theorem~\ref{prop:mid}, now along the plant, let $\tilde x_j:=\hat x_{2,j}-x_2(t_j)$ and $q_j:=(\eta_{j+1}-\eta_j)/T$, the quantization of $\bar x_j$.

\begin{lemma}[Interface constants of \MIDII]\label{iss:lem:mid}
Let \MIDII\ execute \eqref{eq:ii:mid} under Assumption~\ref{as:sampled}, with $k_1,\gamma_i>0$, $\theta_1+k_1>0$ and the values of $J$, $K_L$, $\vartheta$ of the plant.
\begin{enumerate}
\item[(i)] $J(\tilde x_{j+1}-\tilde x_j)=-T\big[(\hat\theta_{1,j+1/2}+k_1)\bar\varepsilon_j+\hat\theta_{2,j+1/2}\chi_j\big]+Tg_j$, $g_j:=-\tilde\theta_{j+1/2}^\top\phi(\bar x_j)-\theta_1q_j+r^{\rm f}_j$, and $\bar\varepsilon_j=\tilde x_{j+1/2}-r^{\rm v}_j$, $\tilde x_{j+1/2}:=\frac12(\tilde x_j+\tilde x_{j+1})$.
\item[(ii)] $V_{j+1}-V_j=-\frac{T\vartheta}J\big[(\theta_1+k_1)\bar\varepsilon_j^2+\theta_2\chi_j\bar\varepsilon_j\big]+\frac{T\vartheta}Jp_j$, $p_j:=\tilde x_{j+1/2}(r^{\rm f}_j-\theta_1q_j)-r^{\rm v}_j\big[(\theta_1+k_1)\bar\varepsilon_j+\theta_2\chi_j+\tilde\theta_{j+1/2}^\top\phi(\hat x_{2,j+1/2})\big]$. If $\frac{T\vartheta}J\sum_{n<j}p_n\le S_V$ for every $j$, then $|\tilde\theta_{i,j}|\le\bar\Theta_i:=\sqrt{2\gamma_i(V_0+S_V)}$, with no excitation.
\item[(iii)] Let $|\tilde\theta_{i,j}|\le\bar\Theta_i$, $|r^{\rm v}_j|\le D$, $|r^{\rm f}_j|\le R^{\rm f}$, $\hat\theta_{2,j+1/2}\ge0$ and $\hat\theta_{1,j+1/2}+k_1\ge c$ for every $j$, $0<c\le2J/T$. Then \MIDII\ meets the hypothesis of Theorem~\ref{iss:thm:loop} with $\kappa=\bar\Theta_1/c$ and
\[
X_0'=\max\Big\{|\tilde x_{j_0}|,\ \bar aD+\frac{\bar\Theta_1(\bar d_1+D)+\bar\Theta_2+2\theta_1N/T+R^{\rm f}}c\Big\},
\]
$\bar a:=\max\{1,\frac T{2J}(\theta_1+\bar\Theta_1+k_1+(\theta_2+\bar\Theta_2)\vartheta)\}$.
The conditions on $\hat\theta$ hold with $c=\theta_1+k_1-\bar\Theta_1$ when $\bar\Theta_1<\theta_1+k_1$ and $\bar\Theta_2\le\theta_2$; otherwise the observer checks them at each step.
\end{enumerate}
\end{lemma}

The two lemmas have the same form. \IsSM\ has $\kappa=0$, its output being a window of the samples with model accelerations; \MIDII\ has $\kappa=\bar\Theta_1/c$, its error filtering the residuals with the time constant $J/c$ and its parameter error multiplying the measured velocity. Each declares residuals of the plant against the model of the realization, $\bar\delta$ and $D$, $R^{\rm f}$, and an accumulated residual of its identifier, $S_e$ and $S_V$, and each has a causal condition, Assumption~\ref{hyp:istar} and the conditions on $\hat\theta_{j+1/2}$; with exact samples, $p_j$ is the term of Theorem~\ref{prop:mid}(iv). The parameter bound of \IsSM\ uses its information matrix and decreases with the excitation accumulated up to $t_{j_0}$; that of \MIDII\ needs no excitation and does not decrease.

\begin{table}[tbp]
\centering\footnotesize\setlength{\tabcolsep}{3pt}
\caption{Theorem~\ref{iss:thm:loop} on the runs of Table~\ref{tab:original}, with the constants measured along each run, the same for both representatives: $\kappa=0$, $X_0'=\sup_{j\ge j_0}|\tilde v_j|$ and $\bar\Theta_i=\sup_{j\ge j_0}|\tilde\theta_{i,j}|$. Entries: $\bar U$ in N\,m, rounded up, from $t=0$ / from $t=2$~s, capped form and, in parentheses, linear form; $u_{\max}=200$~N\,m. \MIDII\ (a) from zero initial parameter estimates, the pattern of the published studies, (b) from $J\bar\theta$, the initial estimates of \IsSM\ (Section~\ref{sec:fair}); in Simulation~2 the two coincide to the digits shown.}
\label{iss:tab:loop}
\begin{tabular}{@{}lllll@{}}
\toprule
& Sim.~1, encoder & Sim.~1, exact & Sim.~2, encoder & Sim.~2, exact\\
\midrule
\IsSM & $119/113$ $(125/119)$ & $85/79$ $(85/79)$ & $210/120$ $(216/121)$ & $184/89$ $(184/89)$\\
\MIDII\ (a) & $476/561$ $(1428/1439)$ & $476/561$ $(1428/1439)$ & $227/214$ $(1455/1096)$ & $227/214$ $(1454/1096)$\\
\MIDII\ (b) & $150/132$ $(332/187)$ & $150/132$ $(332/188)$ & $226/214$ $(1454/1094)$ & $226/214$ $(1454/1094)$\\
\bottomrule
\end{tabular}
\end{table}

\begin{remark}[Simulations~1 and~2]\label{iss:rem:numbers}
In Simulation~1, $0.8<k_v=1100<2000$ and $\gamma^b_{c_2}k_v'\le2.204$, $\gamma^b_{c_2}(k_v'+\theta_2\vartheta/J)\le13.26$, so the capped form of Theorem~\ref{iss:thm:loop} admits $\kappa<0.453$ and the linear form $\kappa<0.075$; in Simulation~2, $0.8<k_v=80<2000$, $1.351$ and $81.82$, so $\kappa<0.740$ and $\kappa<0.012$. The runs start with $z_0=0$; the entries from $t=2$~s take $z_{2000}$ from the run, and $V^*=38.0797$~rad/s, $\bar R_1\le1.74\times10^{-5}$~rad and $\bar R_2\le3.58\times10^{-2}$~rad/s in both. With the constants measured along the runs (Table~\ref{iss:tab:loop}), the condition holds in Simulation~1 for both representatives from the same initial parameter estimates, \IsSM\ and \MIDII\ (b), and not for \MIDII\ (a), whose initial parameter error $|\tilde\theta_0|$, the Euclidean norm of the SI components, is $12.79$ against $1.19$; in Simulation~2, where both start from that error, it holds from $2$~s for \IsSM, whose parameter error after $2$~s is at most $0.109$~N\,m\,s/rad in $\tilde\theta_1$ and $0.189$~N\,m in $\tilde\theta_2$, and not for \MIDII, at $4.33$~N\,m\,s/rad and $7.88$~N\,m, although over the window after the reference change \MIDII\ has the smaller parameter error ($J_8$, Section~\ref{sec:origrun}). No run saturates. With the constants of Lemmas~\ref{iss:lem:ism} and~\ref{iss:lem:mid}, declared before the run with the residuals and accumulated residuals at the suprema measured along the runs, the condition holds from $t=0$ for neither representative, since both bounds charge the initial parameter error at full weight. From $t=2$~s it holds for \IsSM\ in all four cases, its information matrix having grown, with $\bar U\le194$~N\,m, and not for \MIDII, whose offset $X_0'$ charges $R^{\rm f}$, a residual of one sample at each velocity reversal, up to $12.60$~N\,m against a median below $1.6\times10^{-5}$~N\,m, as if it persisted, and whose energy bound on the parameter error does not contract. The difference between the declared and the measured outcomes of \MIDII\ belongs to these bounds, not to its loop; a bound for \MIDII\ that contracts under excitation, the counterpart of that of \IsSM, is not derived here.
\end{remark}

\begin{remark}[Interface of an observer with the law]\label{iss:rem:pnp}
The law \eqref{eq:udisc} depends on the observer only through $\hat v_j$, $\tilde v_j$ and $\tilde\theta_j$ at $t_j$, so Lemma~\ref{iss:lem:law} and Theorem~\ref{iss:thm:loop} hold for every realization that delivers $(\kappa,X_0',\bar\Theta)$ at the point the law consumes; replacing the observer changes these numbers, not the law, its gains or its tolerances, which belong to the law and the information pattern (Definition~\ref{fc:def:information}). A latency $\lambda=1$ (Definition~\ref{fc:def:realization}) adds at most $T\bar M$ to $X_0'$.
\end{remark}

\subsection{Preservation of the continuous-time guarantees}\label{s7:sec:preservation}

\begin{table}[tbp]
\centering
\caption{What each realization keeps of the guarantees of its method at every period $T$ (Section~\ref{sec:ct}), with the result that proves it and, in parentheses, the system of the property (error: the estimation-error system; plant: the observed system), its certificate and the remainder that the step condition requires, $0$ or $\le0$. Lost: a result shows that it fails at some case of the class; dss: the discrete sliding set. For the \II\ observer, against the Euler model for \FEII\ and the midpoint model for \MIDII, which keeps them along the plant up to the residuals of the samples.}
\label{tab:preservation}
\footnotesize
\setlength{\tabcolsep}{3pt}
\begin{tabular}{@{}>{\raggedright\arraybackslash}p{0.27\textwidth}>{\raggedright\arraybackslash}p{0.30\textwidth}>{\raggedright\arraybackslash}p{0.37\textwidth}@{}}
\toprule
\multicolumn{3}{@{}l}{\emph{\II\ observer}} \\
guarantee & \FEII & \MIDII\\
\midrule
invariant manifold (error, $V$, $0$) & lost, Thm.~\ref{prop:fe}(i) & kept, Thm.~\ref{prop:mid}(iii)\\
energy structure, dissipation inequality (error, $V$ and $\beta_i$, $0$) & lost, Thm.~\ref{prop:fe}(i) & kept against the midpoint model, along the plant up to the residuals, Thm.~\ref{prop:mid}(iii), (iv)\\
dissipation by the friction (error, from the plant, $\psi$) & kept if $\hat\kappa T\le2$, Thm.~\ref{prop:fe}(ii) & kept for every $T$, Thm.~\ref{prop:mid}(ii), (iii)\\
independence from $k_1$ (error) & lost, Thm.~\ref{prop:fe}(i) & kept, Thm.~\ref{prop:mid}(iii)\\
differentiation gain $g_j$ (Def.~\ref{fc:def:diffgain}) & $k_1T/J$, kept & $k_1T/J+O(T^2)$, kept, Thm.~\ref{prop:mid}(iii)\\
\midrule
\multicolumn{3}{@{}l}{\emph{super-twisting observer}} \\
guarantee & \ESSM\ ($\lambda=1$) & \IsSM\ ($\lambda=0$)\\
\midrule
set-valued structure & lost: the selection is taken at the old error, Prop.~\ref{s5:prop:bridge}(iii) & kept: a resolvent, firmly nonexpansive in the datum for every $T$ and gain, Prop.~\ref{s5:prop:bridge}(ii)\\
gains from an a priori bound (plant) & lost: no discrete set to keep, Thm.~\ref{prop:es}(iii) & kept for $L\ge31.00$ and $L\ge277.20$, Prop.~\ref{sm7:prop:stickclass}\\
finite-time reaching & of a band $O(T^2)\times O(T)$ & exact for a constant mismatch, Thm.~\ref{thm:istar}(i); Assumption~\ref{hyp:istar}\\
invariance, equivalent injection (error, $\alpha_1|\tilde x_1|$, $\le0$) & lost: period-two orbits, idle injection, Thm.~\ref{prop:es}(i), (ii) & kept while $|\rho^{\rm s}_j|\le\alpha_1$, whatever the gains, Thm.~\ref{thm:istar}(ii)\\
exactness, accuracy & orders kept, exactness lost, Thm.~\ref{prop:es}(iii) & exact when the model is exact up to a constant, at the floor otherwise, Thm.~\ref{thm:istar}(iii)\\
differentiation gain $g_j$ (Def.~\ref{fc:def:diffgain}) & $0$ almost everywhere, through the sign & on the dss, $1$ for the velocity state, $1/\bar m$ for the output, Thm.~\ref{thm:istar}(ii)\\
identification (error, $\mathcal V_j$, $0$), separation (closed loop) & lost: the injection equals the mismatch only in mean, Thm.~\ref{prop:es}(ii) & kept on the dss, the regressor averaged over the window of the selection, Thm.~\ref{thm:istar}(ii), Props.~\ref{prop:regressor}, \ref{sm7:prop:separation}\\
\bottomrule
\end{tabular}
\end{table}

Table~\ref{tab:preservation} summarizes the preservation classes. By the criterion of Definition~\ref{fc:def:fair}(c), declared before the runs, \MIDII\ represents the \II\ method and \IsSM\ the super-twisting method. \FEII\ and \ESSM\ are not proper, each violating the step condition with a positive remainder, so their failures at cases where the representative of their method keeps the guarantee count against them, not the methods (Corollary~\ref{fc:cor:license}(iii)). The parameter estimators of the representatives differ in class, a published difference declared under Definition~\ref{fc:def:fair}(a): \IsSM\ keeps the recursive least-squares identifier~\cite[eqs.~(18) and~(19), p.~1255]{DavilaFridmanPoznyak2006IJC} of both studies~\cite[eqs.~(4c) and~(4d)]{CervantesPerez2026arXiv}, \cite[eq.~(12)]{CervantesPerez2026Rejoinder}, from their $G(0)=100I$, and \MIDII\ the constant-gain law~\cite[Prop.~1]{RomeroOrtegaFangBobtsov2026TAC} with the gains $\gamma_1,\gamma_2$ the first study adds~\cite[Sec.~3.1.1]{CervantesPerez2026arXiv}, \cite[eqs.~(4) and~(5)]{CervantesPerez2026Rejoinder}, at their published values. In their identifiers they depart from these proposals only in that \IsSM\ updates the covariance in implicit form and feeds the identifier the equivalent injection $\alpha_1\xi_{j+1}$, as~\cite[Sec.~4.1]{DavilaFridmanPoznyak2006IJC} prescribes, with the regressor over the window of that injection (Proposition~\ref{prop:regressor}). Table~\ref{tab:departures} lists every departure of each representative from the published equations, with the guarantee that it restores; \IsSM\ departs in more places because the super-twisting scheme has more guarantees that an explicit step loses at a fixed period. Two declared variants isolate the output of \IsSM: with the friction of each period at one velocity (Section~\ref{sec:origrun}), and with the velocity state as output, $\bar m=1$ and no correction, which on the discrete sliding set is the loop fed the backward differences of the samples, its identifier fed $\rho^{\rm s}$ (Proposition~\ref{sm7:prop:separation}).

\begin{table}[tbp]
\centering
\caption{Departures of the two representatives from the published equations of their methods, each with the guarantee of Table~\ref{tab:preservation} that it restores at every period and the result that proves it. Every departure is fixed before the runs and uses only the information of Assumption~\ref{as:info}.}
\label{tab:departures}
\footnotesize
\setlength{\tabcolsep}{3pt}
\begin{tabular}{@{}>{\raggedright\arraybackslash}p{0.47\textwidth}>{\raggedright\arraybackslash}p{0.49\textwidth}@{}}
\toprule
departure & guarantee restored\\
\midrule
\multicolumn{2}{@{}l}{\emph{\IsSM, from the scheme of~\cite[eqs.~(4)]{CervantesPerez2026arXiv}, \cite[eqs.~(12), (18) and~(19)]{DavilaFridmanPoznyak2006IJC}}}\\
set-valued sign selected at the new error, closed-form implicit step \eqref{eq:implicitsta} & set-valued structure, invariance of the discrete sliding set, equivalent injection; Prop.~\ref{s5:prop:bridge}(ii), Thm.~\ref{thm:istar}(ii)\\
identifier fed the selection $\alpha_1\xi_{j+1}$, as~\cite[Sec.~4.1]{DavilaFridmanPoznyak2006IJC} prescribes & identification from the equivalent injection; Thm.~\ref{thm:istar}(ii)\\
implicit covariance update & nonincreasing $\mathcal V_j$ for every $T$; Prop.~\ref{prop:regressor}(i)\\
regressor and model terms averaged over the window of the second difference & zero remainder of the regression; Prop.~\ref{prop:regressor}\\
torque $(u_{j-1}+u_j)/2$ in the model increment & the discrete mismatch seen by the second difference; Thm.~\ref{thm:istar}\\
output window with model accelerations and residual mean & exactness when the model is exact up to a constant, the floor otherwise; Thm.~\ref{thm:istar}(iii)\\
$\alpha_1=1.1L+4N/T^2$ with the encoder & discrete sliding set against the second difference of the quantization; Section~\ref{sec:realizations}\\
\midrule
\multicolumn{2}{@{}l}{\emph{\MIDII, from the observer of~\cite[Prop.~1]{CervantesPerez2026arXiv}}}\\
implicit midpoint rule in $\hat x_2$ and $\hat\theta$ & invariant manifold, energy structure, dissipation inequality; Thm.~\ref{prop:mid}(iii)\\
$\hat\theta$ updated directly with the measured increment, no integral coordinates & no Bregman drift of the estimates; Prop.~\ref{prop:bregman}\\
one regressor $\phi(\hat x_{2,j+1/2})$ in both equations & skew coupling, torque cancelled from the error, independence from $k_1$; Thm.~\ref{prop:mid}(iii)\\
measured mean velocity $\bar x_j$ and mean $\bar s_j$ of $\sin y$ & the midpoint model of the plant, residuals of second order; Thm.~\ref{prop:mid}(iv)\\
\bottomrule
\end{tabular}
\end{table}

\needlines{6}
\begin{corollary}[Maximality of the preservation classes of \MIDII\ and \IsSM]\label{dt:cor:order}
\leavevmode
\begin{enumerate}
\item[(i)] For every guarantee of the \II\ observer other than parameter convergence, no realization of the \II\ observer with exact samples and latency zero keeps the discrete counterpart against the midpoint model at a case at which \MIDII\ does not.
\item[(ii)] With exact samples and at the cases that start on the discrete sliding set, $\tilde x_{1,j_0}=\tilde x^{\rm s}_{2,j_0}=0$, no realization whose velocity update injects a bounded selection $T\alpha_1\xi_{j+1}$, $\xi_{j+1}\in[-1,1]$, keeps the equivalent injection at a case at which \IsSM\ does not; and the same holds for identification and separation among those whose identifier receives that selection with the averaged regressor of Theorem~\ref{thm:istar}, and for the invariance of the discrete sliding set among those with the model increment of \IsSM. Hence, for these guarantees, no other choice of difference equation among these realizations changes the discrete-time comparison in favor of the method that it represents.
\end{enumerate}
\end{corollary}

The maximality concerns guarantees, not indices, which are reported for every realization, and says nothing about finite-time reaching off the discrete sliding set or parameter convergence.

\section{Numerical comparison}\label{sec:val}

\subsection{Simulation setting}\label{sec:method}

The plant \eqref{eq:plant} is integrated by fourth-order Runge-Kutta with step $T/64$ at $T=1$~ms, where the friction model meets \eqref{s5:eq:step} with $\frac T{64J}(\theta_1+\theta_2\vartheta)=0.086$ at $\vartheta=330$. The torque is held and saturated at $\pm200$~N\,m, and the position is sampled by the published encoder and, as the diagnostic of Section~\ref{sec:setup}, exactly. \IsSM\ follows the discrete rule of Remark~\ref{rem:discreterule}, $L=31.00$ in Simulation~1 and $L=277.20$ in Simulation~2, with $\alpha_1=1.1L+4N/T^2$ and $\bar m=4$ with the encoder and $\alpha_1=1.1L$, $\bar m=1$ with exact samples; its runs coincide with those of the continuous rule at $L=23.75$, the bound of Corollary~\ref{cor:rhoe} over the drive envelope, and of the published gains $(100,1500)$ in Simulation~1, and with those at the published values of $L$ in Simulation~2 (Section~\ref{sec:realizations}). \ESSM\ runs with the gains and information of each study and, in Simulation~1, with the gains of the rule, its identifier fed through the filter of Section~\ref{s5:sec:realizations} with $\tau=(T/\omega_x^2)^{1/3}=27.3$~ms, $\omega_x=7$~rad/s the largest angular frequency of the references; \FEII\ and \MIDII\ run with the published gains. Both information patterns of Section~\ref{sec:fair} are run. The plant starts at rest in every run, with $x_d(0)=0$ in closed loop, the observers from the states of the information pattern; declared additional runs start both representatives from a velocity-estimate error of $1$ and $5$~rad/s, to exercise reaching, and run \IsSM\ without the increment $4N/T^2$ and with the velocity state as output. The indices of Definition~\ref{fc:def:indices} use $f_{\rm c}=50$~Hz, $J_1$ over the whole run, $t_f=60$~s and $90$~s, and the windows $W=[20,60]$~s and $[75,89]$~s, the second after the reference change. The open-loop tests of Table~\ref{tab:other} keep the torque, gains, nominal parameters, $G(0)$ and zero initial estimates of each test~\cite[Secs.~4.1 and~4.2]{CervantesPerez2026arXiv}, \cite[Sec.~3 and Table~2]{CervantesPerez2026Rejoinder}; for the second study, which states neither, $G(0)=100I$ from its tracking runs~\cite[Sec.~4]{CervantesPerez2026Rejoinder} and $90$~s from the axis of~\cite[Fig.~4]{CervantesPerez2026Rejoinder}.

\subsection{Comparison within each method}\label{sec:within}

The realizations of each method are compared first (Table~\ref{tab:original}). For the \II\ observer, in Simulation~1, neither \MIDII\ nor \FEII\ dominates the other: \MIDII\ is better on $J_1$ to $J_4$, its $J_1$ being $21$ times smaller from zero initial parameter estimates and $2.59\times10^3$ times smaller from equal ones, and \FEII\ on $J_5$ to $J_7$, by $11\%$ to $38\%$ from equal ones, the effect of a velocity error $126$ times larger in $J_3$. In Simulation~2 \MIDII\ dominates \FEII\ at all three values of $k_v$. In every run the torque of both stays below its limit, so Assumption~\ref{as:iiunsat} holds in them.

For the super-twisting observer, with the gains $(100,1500)$ of the first study, the output error of \ESSM\ alternates in sign at every sample of $W$ with $|\tilde x_1|$ between $0.562$ and $0.563$~rad, the amplitude of the outer orbit of Theorem~\ref{prop:es}(i), though its mismatch $\rho_j$, which contains the torque, alternates with it, opposite in sign to $\tilde x_{1,j}$, and $|\rho_j|$ lies between $1.04\alpha_1$ and $1.77\alpha_1$. Its torque changes by $J_5=166.7$~N\,m root mean square from one sample to the next, with $J_7=95.54\%$. With the gains of the rule at $L=23.75$ the same difference equation has $J_2=1.447$~mrad: the gains alone divide its $J_1$ by $536$, and \IsSM, with the same gains and nominal parameters, divides it further by $4.7\times10^3$. In both simulations \IsSM\ dominates \ESSM, which has one sample more of latency (Section~\ref{s5:sec:realizations}); \IsSM\ remains on its discrete sliding set at every sample of every run that starts on it, with either measurement, so Assumption~\ref{hyp:istar} holds in them. From a velocity-estimate error of $1$ and $5$~rad/s, with the encoder, it reaches the set at $27$ and $116$~ms in Simulation~1 and at $25$ and $120$~ms in Simulation~2, and at $23$ and $99$~ms and $3$ and $19$~ms with the gains of the discrete rule, and stays there for the rest of the run, as Theorem~\ref{thm:istar}(i) predicts for a mismatch below the gain; its indices over $W$ change by at most $9\%$, and in none of these four runs does either representative, started from the same error, dominate the other.

\begin{figure}[tbp]
\centering
\includegraphics[trim=3pt 3pt 3pt 3pt]{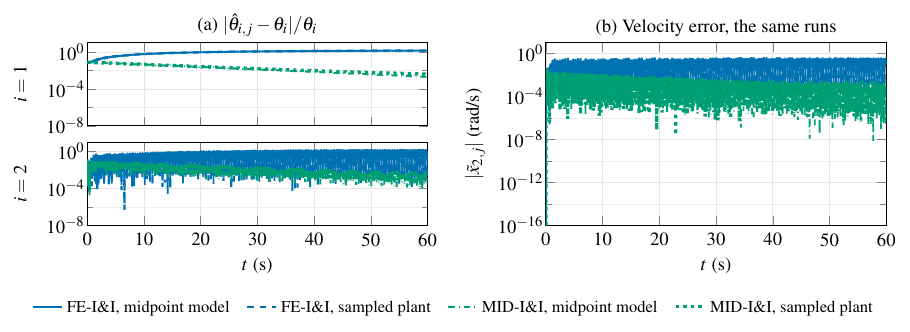}
\caption{The \II\ observer against itself, Simulation~1, $T=1$~ms, exact position samples, the diagnostic setting of Theorem~\ref{prop:mid}: forward Euler loses the dissipation inequality of the estimation error and the implicit midpoint rule keeps it. Closed loop; the pendulum starts at rest, $x_1(0)=x_d(0)=0$, both observers with zero velocity estimate and the initial parameter estimates $J\bar\theta$, $7.7\%$ and $9.6\%$ from the true values; \FEII\ blue, \MIDII\ green; solid and dash-dotted against the midpoint model, dashed and dotted along the sampled plant. Against the midpoint model the energy $V$ of the estimation error of \MIDII\ does not increase over any step (Theorem~\ref{prop:mid}(iii)); forward Euler loses that inequality (Theorem~\ref{prop:fe}(i)), and its parameter errors drift, panel (a). (a) Relative errors of the two parameter estimates: over $[20,60]$~s those of \FEII\ reach $151\%$ (Proposition~\ref{prop:bregman}), those of \MIDII\ stay below $2.6\%$ against the midpoint model and $2.8\%$ along the plant. (b) The velocity error of the same runs: over $[20,60]$~s $|\tilde x_2|$ of \FEII\ reaches $0.40$~rad/s, that of \MIDII\ stays below $6.3\times10^{-3}$~rad/s against the midpoint model and $5.5\times10^{-3}$~rad/s along the plant.}
\label{fig:inherit:ii}
\end{figure}

\begin{figure}[tbp]
\centering
\includegraphics[trim=3pt 3pt 3pt 3pt]{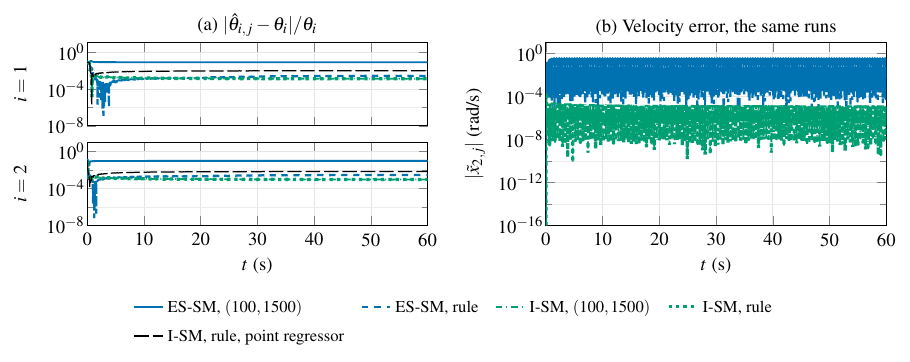}
\caption{The super-twisting observer against itself, Simulation~1, $T=1$~ms, exact position samples, the diagnostic setting of Proposition~\ref{sm7:prop:stickclass}: forward Euler with the sign function leaves the discrete sliding set at the first step and never returns, and the implicit step stays on it at every sample, with both gain pairs, whose runs coincide (Proposition~\ref{sm7:prop:separation}). 
Closed loop, started as in Figure~\ref{fig:inherit:ii}, the observers at zero; \ESSM\ blue, \IsSM\ green; solid and dash-dotted with $(100,1500)$, dashed and dotted with the rule. (a) The relative errors of the two parameter estimates of the identifier: over $[20,60]$~s the largest is $9.7\%$ for \ESSM\ with $(100,1500)$ and at most $0.3\%$ in the other three runs, \IsSM\ ending at $0.12\%$ and $0.09\%$; black: \IsSM\ with the rule and the regressor at one velocity, which drifts to $0.92\%$ and $0.69\%$ (Section~\ref{sec:realizations}). (b) The velocity error of the same runs: over $[20,60]$~s it stays below $2\times10^{-5}$~rad/s for \IsSM\ with both gain pairs and reaches $0.066$~rad/s for \ESSM\ with the rule and $0.38$~rad/s with $(100,1500)$.}
\label{fig:inherit:sm}
\end{figure}

With exact samples, under which the properties are stated, Figures~\ref{fig:inherit:ii} and~\ref{fig:inherit:sm} compare each method with itself on one property of Table~\ref{tab:preservation}: the dissipation inequality of the \II\ estimation error, which \MIDII\ keeps against the midpoint model, and the discrete sliding set, which \IsSM\ keeps.
Parameter accuracy, outside the index vector, is in column $\hat\theta$ of Table~\ref{tab:original} and Figures~\ref{fig:inherit:ii} and~\ref{fig:inherit:sm}. With the regressor at one velocity the estimates of \IsSM\ drift (Figure~\ref{fig:inherit:sm}, black); by Proposition~\ref{prop:regressor}(ii) that regressor leaves a regression error at every reversal.

\subsection{Comparison of the two representatives}\label{sec:origrun}

\begin{table}[tbp]
\centering
\caption{The realizations, $T=1$~ms, published encoder. Simulation~1: $k_p=1600$, $k_v=1100$, $\vartheta=330$; \IsSM\ at the discrete rule, $L=31.00$, the same run as at the continuous rule, $L=23.75$, and at the published gains $(100,1500)$, under both information patterns; \ESSM, rule, at $L=23.75$; \MIDII\ and \FEII\ (a) from zero initial parameter estimates, the pattern of the published studies, (b) from $J\bar\theta$, equal initial parameter estimates. Simulation~2: $k_v=80$, $\vartheta=260$; \IsSM\ at the discrete rule, $L=277.20$, the same run as at the published $L=32.4$; \ESSM\ at $L=32.4$; the indices of \MIDII\ (b) differ from those of (a) by less than $0.3\%$. $J_1$ to $J_7$ as in Definition~\ref{fc:def:indices}, $f_{\rm c}=50$~Hz; $\hat\theta$: estimates at the end of the run (true $(5.317,11.640)$). True velocity: the law with the true parameters fed $x_2(t_j)$, the velocity when $u_j$ is computed and then held, with the encoder samples elsewhere, outside the information pattern; in Simulation~1 it dominates \IsSM. *: smaller than the entry of the true-velocity row of the same simulation, an entry that measures the interaction of the realization with the remainder of the common law, not its estimation accuracy (Section~\ref{sec:origrun}). The friction compensation at $t_j$ differs along a ramp from its mean over the period by $D_f(b,a)/(b-a)$, $f=\ln\cosh(\vartheta\cdot)/\vartheta$ (Lemma~\ref{lem:chainstep}), the remainder of the common law that clause (c) of the closed loop asks it to dominate (Section~\ref{sec:loop}).}
\label{tab:original}
\scriptsize
\setlength{\tabcolsep}{2.6pt}
\begin{tabular}{@{}lrrrrrrrr@{}}
\toprule
realization & $J_1$ [rad$^2$\,s] & $J_2$ [mrad] & $J_3$ [rad/s] & $J_4$ [N$^2$\,m$^2$\,s] & $J_5$ [N\,m] & $J_6$ [N\,m] & $J_7$ [\%] & $\hat\theta$ \\
\midrule
\multicolumn{9}{@{}l}{\emph{Simulation~1}}\\
\IsSM & $2.682\times10^{-8}$ & $0.01482$ & $7.423\times10^{-4}$ & $22823.0$ & $1.919$ & $52376.08$ & $0.6029$ & $(5.33,\,11.62)$\\
\MIDII\ (a) & $1.762\times10^{-3}$ & $2.429$ & $0.02073$ & $22845.2$ & $1.118$* & $5363.31$* & $0.3895$* & $(5.09,\,11.79)$\\
\MIDII\ (b) & $1.081\times10^{-5}$ & $0.1797$ & $0.001475$ & $22775.4$* & $1.099$* & $5299.86$* & $0.3749$* & $(5.30,\,11.66)$\\
true velocity & $1.060\times10^{-8}$ & $0.01333$ & $0$ & $22782.4$ & $1.186$ & $6053.90$ & $0.4197$ & \\
\addlinespace[2pt]
\ESSM\ $(100,1500)$ & $6.759\times10^{-2}$ & $33.81$ & $0.2606$ & $4.355\times10^{5}$ & $166.7$ & $6.666\times10^{6}$ & $95.54$ & $(14.29,\,0.82)$\\
\ESSM, rule & $1.261\times10^{-4}$ & $1.447$ & $0.02353$ & $45772.7$ & $26.87$ & $7.940\times10^{5}$ & $50.49$ & $(5.11,\,11.91)$\\
\FEII\ (a) & $3.737\times10^{-2}$ & $26.14$ & $0.2000$ & $23189.3$ & $0.9590$* & $4803.20$* & $0.2862$* & $(-2.56,\,18.68)$\\
\FEII\ (b) & $2.798\times10^{-2}$ & $24.12$ & $0.1859$ & $23116.8$ & $0.9346$* & $4784.93$* & $0.2721$* & $(-2.28,\,18.52)$\\
\midrule
\multicolumn{9}{@{}l}{\emph{Simulation~2}}\\
\IsSM & $2.036\times10^{-6}$ & $0.08365$* & $7.572\times10^{-4}$ & $40072.7$* & $0.8216$ & $1864.60$ & $0.2647$ & $(5.33,\,11.62)$\\
\MIDII\ (a) & $1.572\times10^{-4}$ & $0.06597$* & $1.712\times10^{-4}$ & $40154.6$ & $0.8610$ & $1694.41$ & $0.2723$ & $(5.31,\,11.65)$\\
true velocity & $6.321\times10^{-7}$ & $0.08503$ & $0$ & $40082.3$ & $0.7519$ & $1692.17$ & $0.2544$ & \\
\addlinespace[2pt]
\ESSM & $2.479\times10^{-4}$ & $1.766$ & $0.04600$ & $40105.2$ & $1.492$ & $9328.92$ & $0.4524$ & $(5.51,\,11.23)$\\
\FEII\ (a) & $1.828\times10^{-4}$ & $0.4030$ & $0.007689$ & $40198.3$ & $0.9765$ & $1696.35$ & $0.2865$ & $(5.30,\,11.73)$\\
\bottomrule
\end{tabular}
\end{table}

Table~\ref{tab:original} reports the two representatives with the published encoder. In Simulation~1, from the published initial parameter estimates, neither dominates the other: \IsSM\ is better in tracking and velocity estimation, by factors of $6.57\times10^4$ in $J_1$, $164$ in $J_2$ and $27.9$ in $J_3$, and by $0.097\%$ in $J_4$, and \MIDII\ in $J_5$ to $J_7$, its $J_5$ being $1.118$~N\,m against $1.919$. From equal initial parameter estimates, the declared difference of Section~\ref{sec:fair}, the relation is the same and $J_4$ passes to \MIDII: \IsSM\ is better by factors of $403$, $12.1$ and $2.0$ in $J_1$ to $J_3$, and \MIDII\ in $J_4$ to $J_7$, with $J_5=1.099$~N\,m. The tracking indices separate because the loop of \IsSM\ is the loop fed the corrected backward differences (Proposition~\ref{sm7:prop:separation}), while the tracking error of \MIDII\ is a filtered velocity-estimation error, decreasing as its estimates converge, at the rate of its estimator class (Section~\ref{s7:sec:preservation}): from zero, they are still converging on $W$ (Figure~\ref{fig:time:sim1}). The sliding mode guarantees that \IsSM\ reaches its discrete sliding set and stays there. Its output, corrected by the model accelerations with the friction of each period at its mean (Theorem~\ref{thm:istar}), fixes its accuracy: with exact samples its factor in $J_3$ from equal estimates is $530$, and $14.4$ with the friction at one velocity, a declared variant, while with the encoder the two outputs give almost the same $J_3$. The criterion of Definition~\ref{fc:def:fair}(c), not the indices, chooses the proper output. The torque margins of \MIDII\ come from the encoder: one count moves the backward difference, the velocity state of \IsSM\ on its discrete sliding set, by $q_e/T$, and the torque, through the damping of the law, by $Jk_vq_e/T=4.73$~N\,m, while \MIDII\ receives the measurement with the gain $k_1T/J+O(T^2)$ (Definition~\ref{fc:def:diffgain}).

An observer cannot estimate the velocity better than the velocity itself, so an index on which a realization beats the loop fed the true velocity, marked in Table~\ref{tab:original}, measures its interaction with the remainder of the common law, which the published law does not dominate (Definition~\ref{def:properloop}(c)), not its estimation accuracy: in Simulation~1 the torque indices $J_5$ to $J_7$ of \MIDII, and $J_4$ from equal initial parameter estimates, in Simulation~2 the tracking index $J_2$ of both representatives and the torque index $J_4$ of \IsSM. In this loop the index vector does not separate an exact observer from a lagging one, and the true-velocity loop dominates neither representative in Simulation~2, nor \MIDII\ in Simulation~1. The observers are separated by $J_3$ and by the declared supplementary index $J_8$, the relative parameter error (Definition~\ref{fc:def:indices}): \IsSM\ is the more accurate in Simulation~1, by factors of $27.9$ in $J_3$ and $75.5$ in $J_8$ ($0.20\%$ against $15.2\%$) from the published initial estimates and $2.0$ and $5.4$ from equal ones, and \MIDII\ in Simulation~2, by $4.42$ in $J_3$ and $4.40$ in $J_8$ ($0.054\%$ against $0.237\%$). The output of \IsSM\ matters for these indices, not for the outcome: with the velocity state as output, the loop fed the backward differences of the samples, its $J_3$ is $7.9$ times larger in Simulation~1 and $8.6$ times in Simulation~2, its $J_5$ $2.4$ times larger in Simulation~1, $4.65$~N\,m, and neither it nor \MIDII\ dominates the other in either simulation.

\begin{figure}[tbp]
\centering
\includegraphics[trim=3pt 3pt 3pt 3pt]{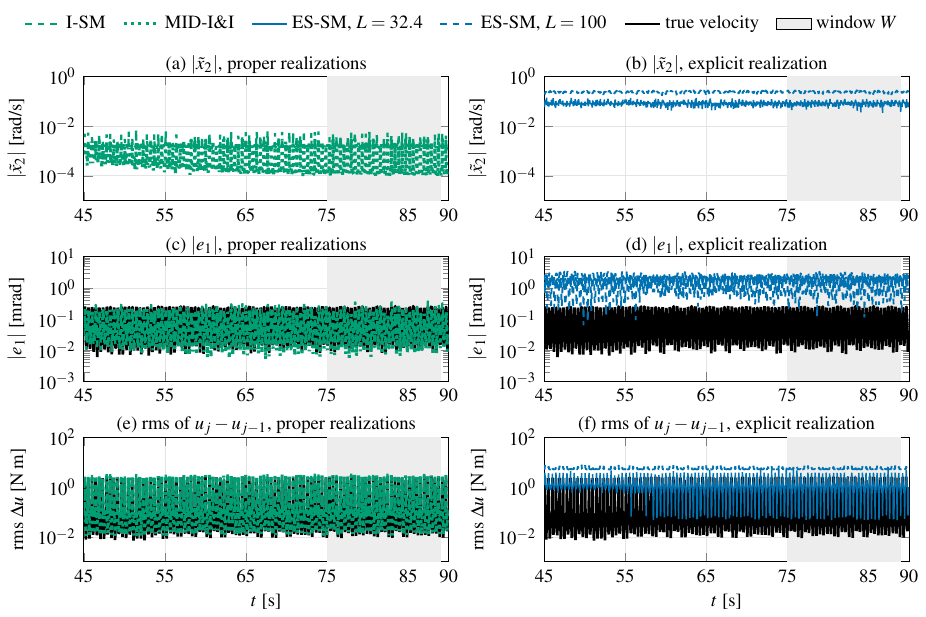}
\caption{Time histories of Simulation~2 after the reference change, $k_v=80$, pattern of the published studies, $T=1$~ms, published encoder, $W=[75,89]$~s shaded: velocity-estimation error, tracking error and root mean square of the torque increment over blocks of $40$ samples, logarithmic axes. Left: the proper realizations, \IsSM\ dashed and \MIDII\ dotted, green, the runs of Table~\ref{tab:original}; the run of \IsSM\ is the same at $L=32.4$ and $L=277.20$. Right: \ESSM\ at $L=32.4$, solid, and $L=100$, dashed, blue; its ripple grows with $L$ (Theorem~\ref{prop:es}(iv)). Black wide line: the true-velocity row of Table~\ref{tab:original}.}
\label{fig:time:sim2}
\end{figure}

In Simulation~2, where both observers start without friction information, again neither representative dominates the other: \MIDII\ is better in $J_2$, $J_3$ and $J_6$, by $27\%$, a factor of $4.42$ and $10\%$, and \IsSM\ in $J_1$, by a factor of $77.2$, and $J_4$, $J_5$ and $J_7$, by $0.20\%$, $4.8\%$ and $2.9\%$. Over the published grid, $k_v\in\{56.57,80,120\}$ and $L\in\{32.4,35,40,100\}$, neither dominates at any of the $24$ runs of the two patterns, with the encoder and with exact samples; the runs of \IsSM\ do not depend on $L$ there (Section~\ref{sec:realizations}). Figure~\ref{fig:time:sim2} shows the runs after the reference change, the setting of~\cite[Sec.~4, Figs.~10 to~17]{CervantesPerez2026Rejoinder}. The velocity error, the tracking error and the torque increments of the two representatives stay close to those of the loop fed the true velocity, while under \ESSM\ raising $L$ from $32.4$ to $100$ raises $J_3$ from $0.0460$ to $0.112$~rad/s and $J_5$ from $1.49$ to $5.45$~N\,m, the scaling of Theorem~\ref{prop:es}(iv), and lowers $J_2$ only from $1.77$ to $1.43$~mrad.

\begin{figure}[tbp]
\centering
\includegraphics[trim=3pt 3pt 3pt 3pt]{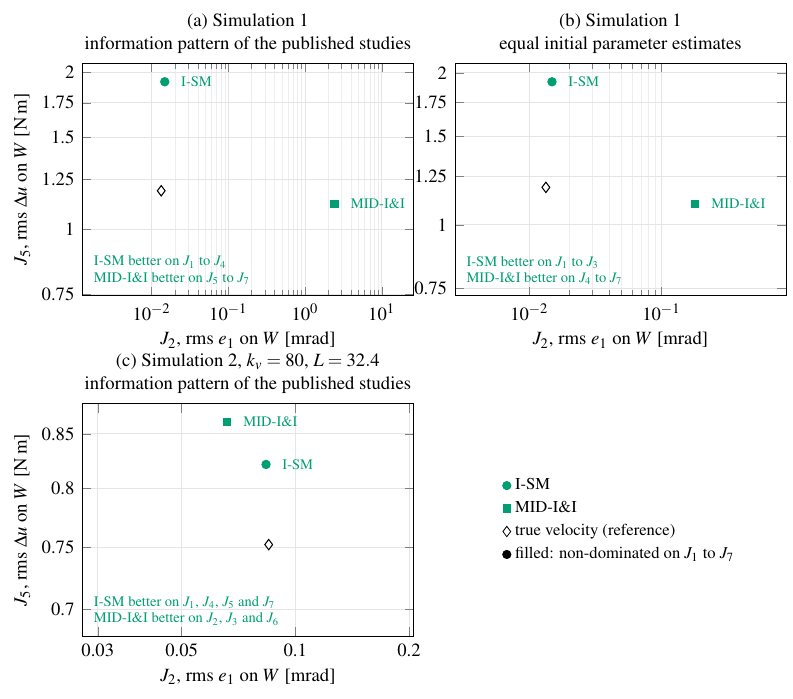}
\caption{$J_2$ against $J_5$ for the two representatives, $T=1$~ms, published encoder: (a) Simulation~1, pattern of the published studies; (b) Simulation~1, equal initial parameter estimates; (c) Simulation~2, $k_v=80$, $L=32.4$, pattern of the published studies. Each panel lists the indices on which each representative is better; filled markers: neither dominates. \IsSM\ circle, \MIDII\ square; black diamond: the true-velocity row of Table~\ref{tab:original}.}
\label{fig:scorecard}
\end{figure}

\begin{figure}[tbp]
\centering
\includegraphics[trim=3pt 3pt 3pt 3pt]{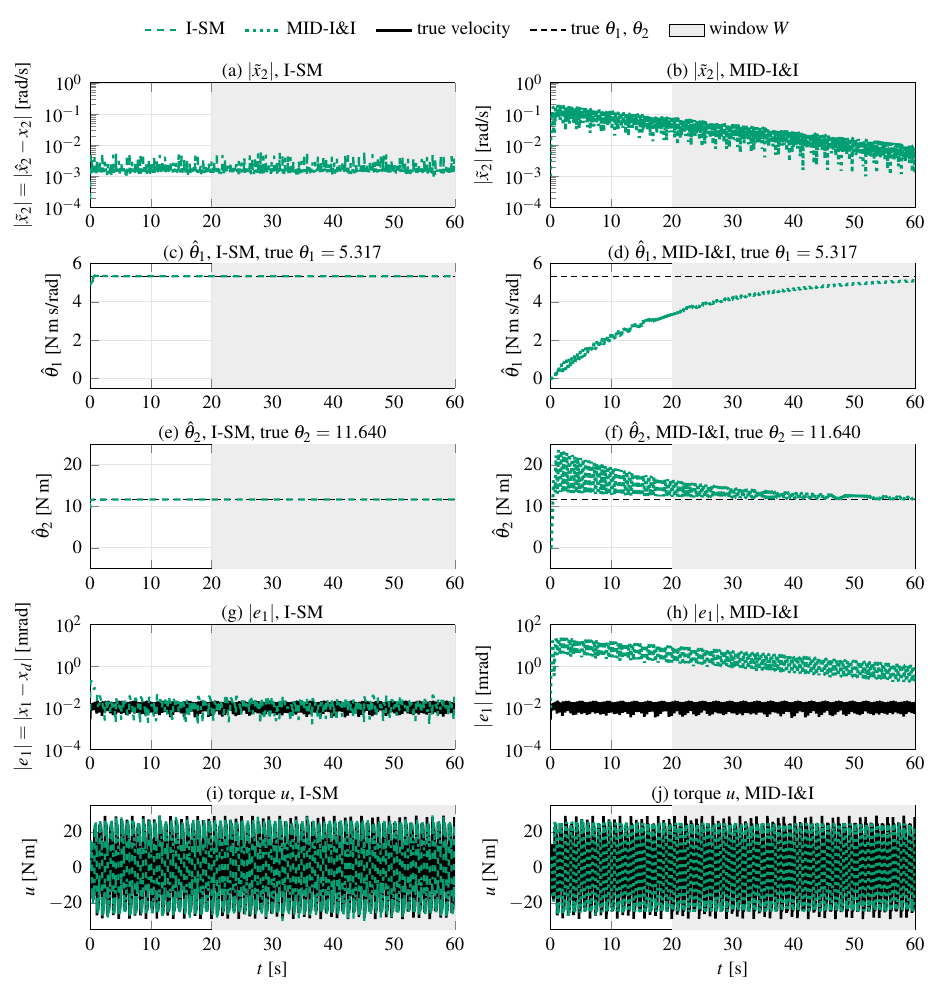}
\caption{Time histories of Simulation~1 for the two representatives in the pattern of the published studies, $T=1$~ms, published encoder: velocity estimation error, parameter estimates, tracking error and torque of \IsSM\ (left) and \MIDII\ (right) on $[0,60]$~s, $W=[20,60]$~s shaded: the estimates of \MIDII, from zero, are still converging on $W$. $|\tilde x_2|$, $|e_1|$: largest value over blocks of $40$ samples, logarithmic axis; $\hat\theta_1$, $\hat\theta_2$, $u$: smallest and largest of each block. \IsSM\ dashed, \MIDII\ dotted; black wide line: the true-velocity row of Table~\ref{tab:original}; black dashed: the true parameters.}
\label{fig:time:sim1}
\end{figure}

\subsection{Dominance relation between the representatives}\label{sec:outcome}

In both simulations, at the original hypotheses, with the published encoder and initial parameter estimates and equal latency, neither \IsSM\ nor \MIDII\ dominates the other on $J_1$ to $J_7$, nor from equal initial parameter estimates, so the outcome does not rest on the transients of the identifiers, which are those of the published schemes, a least-squares update for the super-twisting scheme and a gradient law for the \II\ observer (Table~\ref{tab:departures}; Figure~\ref{fig:scorecard}; time histories in Figures~\ref{fig:time:sim1} and~\ref{fig:time:sim2}), the rows of \IsSM\ being those of gains that keep its discrete sliding set before any run, so by Definition~\ref{fc:def:outcome} neither method is inferior to the other on the index vector, relative to these realizations and the published \II\ gains. The margins are unequal, and the reading uses no tolerance of indifference. In the open-loop tests, with the encoder, neither dominates in the sinusoidal test of the first study, \IsSM\ dominates in its relay test and in the test of the second study, and \MIDII\ in the sinusoidal test with nominal parameters near zero. The \II\ observer is better on the noisy ramp test of~\cite{OrtegaFangRomero2025arXiv}, where \IsSM\ runs off its discrete sliding set with inexact nominal parameters (Table~\ref{tab:other}): its discrete mismatch contains the error of the nominal parameters, whose bound $0.6$ already exceeds the sign gain $\alpha_1=0.5$ (Table~\ref{tab:classes}), and the second difference of the noise divided by $T^2$, so the discrete sliding condition fails at more than $99.7\%$ of the samples after $2$~s, the trade between exactness and sensitivity to noise that the information floor $LT/2+2N/T$ quantifies (Section~\ref{sec:fair}), while \MIDII\ weighs the newest sample by $k_1T/J$. Where one representative dominates, Corollary~\ref{fc:cor:fair} bounds the reading to those cases and realizations.

\begin{remark}[Exact samples]\label{rem:exact}
The diagnostic with exact samples, $\alpha_1=1.1L$ and $\bar m=1$, removes the quantization (Table~\ref{tab:other}). Neither dominates in either simulation or pattern. In Simulation~1, from equal initial estimates, \IsSM\ is better in $J_1$ to $J_3$ by factors of $952$, $13.6$ and $530$, \MIDII\ in $J_4$ to $J_7$ by $0.028\%$, $7.8\%$, $14.6\%$ and $11.8\%$, $J_5$ of \IsSM\ falling from $1.919$ to $1.185$~N\,m and that of \MIDII\ staying at $1.099$~N\,m. The difference between the measurements is the quantization, which reaches \IsSM\ through backward differences and \MIDII\ through $k_1T/J$ (Definition~\ref{fc:def:diffgain}). In Simulation~2 \MIDII\ is better only in $J_2$. In the open-loop tests \IsSM\ dominates at every case inside the guarantee of its method.
\end{remark}

\begin{table}[tbp]
\centering
\caption{The two representatives in the published tests, with the published encoder, and with exact samples, the diagnostic. Domination as in Definition~\ref{fc:def:outcome}, on $J_1$ to $J_7$ in closed loop and, in open loop, on $J_3$ over $W=[10,60]$~s, $[10,90]$~s for the test of the second study, and the convergence time. The open-loop tests start at rest with the settings of each study (Section~\ref{sec:method}); with the encoder \IsSM\ adds $4N/T^2$ to their $\alpha_1$.}
\label{tab:other}
\footnotesize
\begin{tabular}{@{}p{0.31\linewidth}p{0.63\linewidth}@{}}
\toprule
setting & outcome \\
\midrule
\multicolumn{2}{@{}l}{\emph{Closed loop, law \eqref{eq:udisc}}}\\
Noisy step-plus-ramp test of~\cite{OrtegaFangRomero2025arXiv}, its information ($0.5\theta$ in the model of \IsSM), five noise sequences & lag $|\mathrm{mean}(r-x_1)|$ on $[92,108)$~s: $0.101$~rad ($0.097$ to $0.105$) under \IsSM, off its discrete sliding set at more than $99.7\%$ of the samples after $2$~s, $0.0039$~rad under \MIDII \\
Exact samples, Simulations~1 and~2, both information patterns & neither dominates; in Simulation~1, from equal initial parameter estimates, \IsSM\ is better in $J_1$ to $J_3$, by factors of $952$, $13.6$ and $530$, \MIDII\ in $J_4$ to $J_7$, $J_5$ being $1.185$ and $1.099$~N\,m; in Simulation~2 \MIDII\ is better only in $J_2$, by $29\%$ \\
\midrule
\multicolumn{2}{@{}l}{\emph{Open loop, declared torque, published tests on the identified plant}}\\
Sinusoidal test~\cite[Sec.~4.1]{CervantesPerez2026arXiv}, $\bar\theta=[7,15]$, gains $(10,100)$ and $(100,1000)$, $G(0)=I$ & encoder: $J_3$ $5.28$ times smaller under \MIDII, convergence $0.0$~s under \IsSM\ against $3.5$~s, neither dominates, the two pairs giving the same $J_3$ to four digits; exact samples: $J_3$ $12.9$ times smaller under \IsSM, which dominates \\
Sinusoidal test, $\bar\theta=[0.01,0.01]$, $(10,100)$ & \MIDII\ dominates with both measurements; \IsSM\ does not converge \\
Relay test~\cite[Sec.~4.2]{CervantesPerez2026arXiv}, $(200,2000)$, $G(0)=1000I$ & encoder: $J_3$ $2.12$ times smaller under \IsSM, $0.0$~s against $57.1$~s; exact samples: $1.07\times10^4$ times; \IsSM\ dominates in both \\
Relay test of two amplitudes~\cite[Sec.~3 and Table~2]{CervantesPerez2026Rejoinder}, $G(0)=100I$ & $\bar\theta=[7,15]$, $L=20$ and $80$, one same run: \IsSM\ dominates, $J_3$ $6.15$ times smaller with the encoder; $\bar\theta=[0.01,0.01]$, $L=25$ and $30$: \IsSM\ with the encoder, by $6.12$ and $6.15$, \MIDII\ with exact samples, by $104$ and $11.8$ \\
\bottomrule
\end{tabular}
\end{table}

\section{Consequences for the published comparisons}\label{s8:sec:license}

The published studies draw conclusions about the two methods from runs of one realization of each. Their comparison departs from Definition~\ref{fc:def:fair} in clauses (a), different information (Section~\ref{sec:fair}); (b), super-twisting gains tried rather than computed, or computed by the rule from values of $L$ below the bound that the nominal parameters leave; (c), no declared difference equation; and (e), a conclusion about the method from one realization at one gain pair. Its runs therefore fall under Corollary~\ref{fc:cor:license}, not Corollary~\ref{fc:cor:fair}. The simulations of the first study on a hydromechanical system lower the gain of the observer that they take from the literature from $1.1$ to $1.1\times10^{-4}$~\cite[Sec.~6.2]{CervantesPerez2026arXiv}, and speak for that method only on the class of a guarantee containing the gain, not established there (item (i)). Table~\ref{tab:classes} places each published run with respect to the guarantee of the super-twisting method: a reported failure inside it counts against the realization executed (Corollary~\ref{fc:cor:license}(iii)), one outside it against none (item (iv)).

\begin{table}[tbp]
\centering
\caption{The published runs of the super-twisting observer and the guarantee of its method. Bound: $\bar\rho_{\rm e}$ of Corollary~\ref{cor:rhoe}, the box reduced to the identified values, with the torque bound $U$ of each test in place of $u_{\max}$ in Lemma~\ref{lem:vbound}, rounded up; inside if $\alpha_1$ exceeds it. For the tracking run of the second study, two envelopes: the drive envelope and the velocity range of its task. For the noisy ramp test, the bound that its nominal parameters leave without noise, on its own plant. Last column: the outcome of the representatives at the settings of the run, with the published encoder (Tables~\ref{tab:original} and~\ref{tab:other}).}
\label{tab:classes}
\footnotesize
\setlength{\tabcolsep}{3pt}
\begin{tabular}{@{}>{\raggedright\arraybackslash}p{32mm}l>{\raggedright\arraybackslash}p{16mm}>{\raggedright\arraybackslash}p{14mm}>{\raggedright\arraybackslash}p{17mm}>{\raggedright\arraybackslash}p{60mm}@{}}
\toprule
run & $U$ [N\,m] & $\bar\theta$ & $\alpha_1$ & bound & class; representatives\\
\midrule
sinusoidal~\cite[Sec.~4.1]{CervantesPerez2026arXiv} & $25$ & $[7,15]$ & $10$, $100$ & $4.61$ & inside; neither dominates\\
sinusoidal~\cite[Sec.~4.1]{CervantesPerez2026arXiv} & $25$ & $[0.01,0.01]$ & $10$ & $55.71$ & outside; \MIDII\ dominates\\
relay~\cite[Sec.~4.2]{CervantesPerez2026arXiv} & $14$ & $[7,15]$ & $200$ & $3.40$ & inside; \IsSM\ dominates\\
relay, two amplitudes~\cite[Sec.~3]{CervantesPerez2026Rejoinder} & $21$ & $[7,15]$ & $22$, $88$ & $4.17$ & inside; \IsSM\ dominates\\
relay, two amplitudes~\cite[Sec.~3]{CervantesPerez2026Rejoinder} & $21$ & $[0.01,0.01]$ & $27.5$, $33$ & $50.02$ & outside; \IsSM\ dominates (see text)\\
tracking~\cite[Sec.~5]{CervantesPerez2026arXiv} & $200$ & $[7,15]$ & $100$ & $23.75$ & inside, for boxes up to $\pm18.8\%$; neither dominates\\
tracking~\cite[Sec.~4]{CervantesPerez2026Rejoinder} & $200$ & $[0.01,0.01]$ & $35.64$ to $110$ & $304.92$; task $35.15$ & drive: outside; task: inside, Assumption~\ref{hyp:reach}(b); neither dominates, \IsSM\ at the discrete rule\\
noisy ramp~\cite{OrtegaFangRomero2025arXiv} & & $0.5\theta$ & $0.5$ & $0.6$ & outside, and the noise exceeds the floor; \MIDII\ better\\
\bottomrule
\end{tabular}
\end{table}

\begin{remark}[Undeclared realization of the super-twisting observer]\label{rem:undeclaredsta}
Neither study states the difference equations it executed, only the period and the real-time environment; execution in real time at the fixed period of $1$~ms excludes variable-step solvers; the fixed-step solvers and sign block, returning $-1$, $0$, or $1$, are not identified in the published samples. Each such realization evaluates a single-valued sign with weights fixed by its solver and is not proper (Proposition~\ref{s8:prop:dich}(iv)). This holds on all of $\mathrm{Cons}$, so it is warranted that the tracking runs of the first study executed a realization that is not proper, whatever its solver (Proposition~\ref{fc:prop:undeclared}). Their conclusion therefore reports the runs executed, at their gains and on their device, not the method. The gains $(100,1500)$ admit every mismatch below $100$, more than four times the bound $23.75$, so on the model, once on the sliding set, the case lies in the class of its invariance: a failure there counts against the realization (Corollary~\ref{fc:cor:license}(iii)), and one realization at one gain pair supports no statement about the method (items (i) and (ii)). Forward Euler with the sign function shows the mechanism (Theorem~\ref{prop:es}, Section~\ref{sec:within}) but does not reproduce the published runs: on the model, its tracking error has $J_2=33.81$~mrad and its torque changes by $J_5=166.7$~N\,m root mean square from one sample to the next, with $J_7=95.54\%$ of its energy above $50$~Hz (Table~\ref{tab:original}). On the device, as read from the figures, the tracking error settles near $1$~rad~\cite[Fig.~13]{CervantesPerez2026arXiv}, and the torque stays within about $\pm27$~N\,m with a ripple of a few newton meters~\cite[Fig.~15]{CervantesPerez2026arXiv}, to which the study attributes heating of the motor and audible noise~\cite[Sec.~5]{CervantesPerez2026arXiv}. The model, the realization, or both differ from those of the device.
\end{remark}

\begin{remark}[Undeclared realization of the \II\ observer]\label{rem:undeclarediandi}
Proposition~\ref{fc:prop:undeclared} applies equally to the \II\ observer, which the two studies favor. The first states it in continuous time and implements it digitally at $1$~ms~\cite[Sec.~2.1]{CervantesPerez2026arXiv}; because it states no condition for preserving its properties, those properties are not established for the runs (Corollary~\ref{fc:cor:license}(v)). An explicit fixed-step solver keeps the dissipation of the friction near zero velocity only while $\hat\kappa T$ lies in its real stability interval (the threshold after Theorem~\ref{prop:fe}); at the tracking data of the first study and estimates near the true values, $\hat\kappa T=5.49$ lies above the intervals, computed from their coefficients, of the classical methods of orders one to four, at most $2.79$, of a fifth-order method, $3.31$, and of one eighth-order pair, $5.17$, and below that of another, $6.39$; thus neither the loss nor its absence is warranted for the runs.
\end{remark}

\begin{remark}[A priori bound]\label{rem:apriori}
The pair $(1.1,1.5)$ printed in the sources of the scheme~\cite[Remark~4]{DavilaFridmanLevant2005}, with Levant's criterion~\cite[Thm.~1]{Levant1998Automatica}, sets the super-twisting gains from a bound computed before any run (Corollary~\ref{cor:rhoe}); the first study tried only small and large gains because no tuning rules were available~\cite[Sec.~4.1]{CervantesPerez2026arXiv}. The second study objects that the bound cannot be determined a priori and depends on the observer gains~\cite[Sec.~2.3.1]{CervantesPerez2026Rejoinder}. Part of the objection is fair: the earlier version neither defined the perturbation that $L$ bounds for the pendulum nor derived the bound; on the device, the bound rests on its friction bounds, a question of model validation; and between the bounds of the task and of the drive envelope coverage rests on Assumption~\ref{hyp:reach}(b), which only the run can check. The rest does not hold: the bound is computed from the published data alone, $23.75$ and $304.92$ over the drive envelopes of the two studies, with the friction box reduced to the identified values; widened to $\pm5$, $\pm10$ and $\pm20\%$ about them, the first is $41.05$, $60.27$ and $105.93$, so the published $\alpha_1=100$ of the first study covers boxes up to about $\pm18.8\%$, and on the device the statement is one of model validation; $\rho_{\rm o}$, the part of the perturbation that depends on the observer, vanishes on the sliding set, so the bound there does not depend on the gains. Over the task of the second study, the bound $35.15$, from its own data, exceeds its $L=32.4$ by $8.5\%$, and its sign gain $1.1L=35.64$ exceeds that bound by $1.4\%$. That bound predicts the exceedance of $L=32.4$ by the reconstructed perturbation after the reference change~\cite[Sec.~4, Fig.~13]{CervantesPerez2026Rejoinder}, which $\alpha_1$ still dominates. A run starting on the sliding set keeps it while $|\rho_{\rm e}|\le\alpha_1$ (Corollary~\ref{cor:rhoe}), which the bound of Table~\ref{tab:classes} ensures before the run, independently of the gains, wherever $\alpha_1$ exceeds it. Over the drive envelope of the second study the published gains do not exceed it, but the discrete rule does, at $L=277.20$ (Remark~\ref{rem:discreterule}), and on the discrete sliding set the runs of \IsSM\ at that $L$ and at the published ones coincide (Section~\ref{sec:realizations}); its rows therefore carry the guarantee before the run, and the identified friction values that enter $L$ do not change them. The tracking runs of the second study start there, the plant at rest and the observer at zero~\cite[Sec.~4]{CervantesPerez2026Rejoinder}, while the first study states the initial state of its observer, not that of its plant~\cite[Sec.~5]{CervantesPerez2026arXiv}.
\end{remark}

\begin{remark}[The bound without friction data]\label{rem:nofriction}
Without friction data in the nominal model, the bound rises by more than an order of magnitude (Table~\ref{tab:classes}), which agrees with the second study's sensitivity to a priori friction data in its open-loop test~\cite[Sec.~3]{CervantesPerez2026Rejoinder}. Its sign gains follow the rule~\cite[Table~2]{CervantesPerez2026Rejoinder}: at values of $L$, $25$ and $30$, they remain below the bound $50.02$ that these parameters leave at its torque of $21$~N\,m, so the cases lie outside the guarantee and count against none (Corollary~\ref{fc:cor:license}(iv)). With the encoder, \IsSM\ adds the declared increment $4N/T^2$ to these gains (Section~\ref{sec:realizations}), $39.77$ and $45.27$ in all; this exceeds the largest mismatch in the run but not the bound, so \IsSM\ dominates \MIDII\ there without a guarantee, while with exact samples \MIDII\ dominates (Table~\ref{tab:other}).
\end{remark}

\begin{remark}[Numerical chattering]\label{rem:chattering}
Under forward Euler with the sign function, numerical chattering~\cite[Sec.~9.1]{Utkin2009} grows linearly with the bound $L$ that the gains of the rule dominate (Theorem~\ref{prop:es}(iv)), as the second study reports~\cite[Sec.~3, p.~7, and Sec.~4, p.~16]{CervantesPerez2026Rejoinder}. It belongs to the difference equation: in laboratory tests, implicit discretizations of sliding-mode controllers greatly reduced numerical input chattering, with an input range independent of the gain~\cite[Abstract and Sec.~IV]{WangBrogliatoAcaryBoubakirPlestan2015TCST}. \IsSM\ does not show it: its runs with the two values of $L$ of the open-loop test of the second study coincide (Table~\ref{tab:other}), and in Simulation~2 the root mean square of its torque increment is the same at $L=32.4$ and $L=277.20$, while that of \ESSM\ grows from $1.49$ to $5.45$~N\,m as $L$ passes from $32.4$ to $100$ (Fig.~\ref{fig:time:sim2}).
\end{remark}

\begin{remark}[Role of the sign gain]\label{rem:signgain}
The selection of a set-valued injection equals the mismatch, whatever its bound (Section~\ref{sec:staobs}), and on its discrete sliding set the gains of \IsSM\ multiply no signal. The extension of the first study's conclusion to injection-based techniques with high gains~\cite[Sec.~7]{CervantesPerez2026arXiv} reads the sign gain as a data amplification, which it is not. Utkin, Guldner and Shi read the element implementing a discontinuous function, with an input near zero and an output of finite mean, as a high, theoretically infinite, gain~\cite[Sec.~1.4]{Utkin2009}; Proposition~\ref{s8:prop:dich}(i) and (ii) make this reading precise.
\end{remark}

\begin{remark}[Differentiation and quantization]\label{rem:differentiation}
The first study holds that differentiation and high gains, both intrinsic to sliding-mode designs, amplify noise~\cite[Sec.~1]{CervantesPerez2026arXiv}. In the sense of Definition~\ref{fc:def:diffgain}, it holds for \IsSM: on its discrete sliding set, its velocity state is the backward difference of the samples, $g_j=1$, and its output is the mean of $\bar m$ of them. This is the price of exactness, whose error the information floor $LT/2+2N/T$ bounds below (Section~\ref{sec:fair}) and \IsSM\ attains with exact samples (Theorem~\ref{thm:istar}(iii)). It is a difference of scope, not a defect: \MIDII\ obtains its smoothness from $g_j=k_1T/J+O(T^2)$ and gives up exactness outside its regressor (Proposition~\ref{imp:prop:iandi}). With the encoder, this decides the torque indices of Simulation~1 (Section~\ref{sec:origrun}). Nor does it reduce \IsSM\ to a numerical differentiator with a moving average. In continuous time an observer that is exact on its sliding set is an exact differentiator of the measured position, its equivalent injection reproducing the unmodeled acceleration, and the backward difference is the discrete counterpart of that property (Theorem~\ref{thm:istar}(ii)). What a differentiator lacks appears off the set and on it: at a constant discrete mismatch below the gain the implicit step reaches the set in finitely many steps from any error (Theorem~\ref{thm:istar}(i)), as the runs from velocity-estimate errors of $1$ and $5$~rad/s exercise (Section~\ref{sec:within}), and on it the identifier receives the discrete equivalent injection, which a differentiator does not compute.
\end{remark}

\begin{remark}[Input of the identifier]\label{rem:identifierinput}
The journal version of the scheme drives the identifier with the equivalent output injection, written $\alpha_1\sgn(\tilde x_1)$ in its eq.~(14), extracted by a low-pass filter~\cite[Sec.~4.1 and eq.~(18)]{DavilaFridmanPoznyak2006IJC}, with convergence under excitation and an averaging condition~\cite[Thm.~1, eqs.~(22) and~(23)]{DavilaFridmanPoznyak2006IJC}. The scheme tested feeds its identifier with $\alpha_1\sgn(\tilde x_1)$~\cite[eq.~(4)]{CervantesPerez2026arXiv}, as the conference example writes the injection, with no filter constant~\cite[Sec.~VI-B]{DavilaFridmanPoznyak2006VSS}. Whether the published runs used a filter cannot be decided, and an unreported filter cannot be reproduced; the raw sign of \ESSM\ equals the mismatch only as a mean over many steps (Theorem~\ref{prop:es}(ii)), while the selection of \IsSM\ is the discrete equivalent injection and needs none (Theorem~\ref{thm:istar}(ii)). The counterpart declared here for the equivalent injection, its value at each sample (Definition~\ref{fc:def:properties}), is a design choice; under a counterpart in the mean over a window, the filtered injection of the journal version, the verdict on \ESSM\ stands, since its injection has the mismatch as mean while its state keeps the period-two orbits of Theorem~\ref{prop:es}(i) at the published gains and its velocity error moves by at least $T(\alpha_1-\bar L)$ at every step off the surface (item (iii)).
\end{remark}

\begin{remark}[Parameter estimation]\label{rem:paramest}
The second study notes that both designs also aim at convergence of the friction estimates under excitation~\cite[Sec.~5, comment~4]{CervantesPerez2026Rejoinder}. Outside the index vector, the root mean square over $W$ of $\tilde\theta_i/\theta_i$, $i=1,2$, is with the encoder $0.228\%$ and $0.172\%$ under \IsSM\ in Simulation~1 against $17.5\%$ and $12.5\%$ under \MIDII\ from zero ($1.25\%$ and $0.88\%$ from equal initial estimates), and $0.260\%$ and $0.211\%$ against $0.056\%$ and $0.051\%$ in Simulation~2. With exact samples, $0.126\%$ and $0.095\%$ against $1.25\%$ and $0.88\%$, and $0.158\%$ and $0.130\%$ against $0.059\%$ and $0.053\%$. Each identifier is the more accurate in one of the two settings, \IsSM\ in Simulation~1 and \MIDII\ in Simulation~2, as the supplementary index $J_8$ records (Section~\ref{sec:origrun}); the outcome of Definition~\ref{fc:def:outcome} is unchanged.
\end{remark}

\begin{remark}[Points of agreement]\label{rem:agreement}
This paper adopts several published conclusions. The tuning rule attenuates chattering in some scenarios but does not remove it in general~\cite[Abstract]{CervantesPerez2026Rejoinder}: the difference equation determines this (Section~\ref{sec:realizations}). The rule also fixes only the gain ratio~\cite[Sec.~2.3.1]{CervantesPerez2026Rejoinder}. Matched conditions, defined tuning procedures, and measurable indicators~\cite[Sec.~5, comment~3]{CervantesPerez2026Rejoinder} are clauses (a), (b) and (d) of Definition~\ref{fc:def:fair}. With the published encoder, the preference for the \II\ observer in the sinusoidal open-loop test holds, with the root-mean-square velocity error $5.28$ times smaller under \MIDII. At the same time, \IsSM\ converges faster (Table~\ref{tab:other}). The second study finds the transients of the \II\ loop practically indistinguishable for its three $k_v$~\cite[Sec.~4]{CervantesPerez2026Rejoinder}, which agrees with Proposition~\ref{thm:identity}: from $e_1(0)=\dot e_1(0)=0$ the term that the characteristic polynomial governs vanishes, and $e_1$ is the filtered velocity-estimation error. It also finds the offset after the reference change, present with $L=32.4$, nearly gone with $L=100$~\cite[Sec.~4]{CervantesPerez2026Rejoinder}, where $1.1L$ exceeds the bound $35.15$ over the task by $1.4\%$ at $L=32.4$ and by a factor of $3.13$ at $L=100$. The first study finds that the nominal parameters play no role in the behavior of the observer~\cite[Sec.~4.1]{CervantesPerez2026arXiv}; for \IsSM\ this holds by construction on the discrete sliding set, where its velocity estimate is the backward difference of the samples, whatever the gains and the nominal parameters (Theorem~\ref{thm:istar}(ii)), which enter only the size of the mismatch and so whether the error stays on that set.
\end{remark}

\begin{remark}[Laboratory implementation]\label{rem:laboratory}
The simulations apply the continuous-amplitude torque command of the published law and omit actuator dynamics, delays, and filters. The implicit realization does not remedy noise on the sliding variable~\cite[Sec.~2.4]{BrogliatoPolyakov2021IJRNC}; laboratory tests report effects of derivative filters and the period~\cite[Secs.~4 and~5]{HuberAcaryBrogliatoPlestan2016CEP}. A laboratory test declares its actuator, period, encoder, and noise in the information pattern (Definition~\ref{fc:def:information}), recomputes the friction bounds, and separately validates the model and verifies the realization~\cite {HalperKochReichhartinger2026VSS}.
\end{remark}

\FloatBarrier
\section{Conclusions}\label{sec:conclusions}

A comparison of methods compares their guarantees, or proper realizations that keep them, on one declared problem (Definition~\ref{fc:def:fair}); Corollary~\ref{fc:cor:license} fixes what a run can say about a method. A variable structure system, a sliding motion and a realization are distinct objects: the super-twisting observer induces a sliding motion of its estimation-error inclusion, and what decides a comparison of realizations is what each keeps at the fixed period of the device, at the samples and in the mean over a period, not its convergence as the step tends to zero, which every realization compared here has. In every run the actuator receives the continuous-amplitude torque command of the published law, common to both observers. No switched actuator is run, and no claim is made for one. The claims of the Introduction follow, each labeled by the measurement, the published encoder or exact samples, a declared diagnostic, and by the realization, implicit (\MIDII, \IsSM) or explicit (\FEII, \ESSM).

(a) \emph{Discrete time, the setting of the theorems.} Each method has an explicit realization that loses guarantees at every period and an implicit one that keeps them: forward Euler with the sign function has, at the published gains and zero mismatch, period-two orbits on which its injection does nothing and, at a constant nonzero mismatch, an injection equal to the mismatch only in mean, and forward Euler of the \II\ observer lets its estimates drift. \MIDII\ keeps the dissipation inequality of the \II\ estimation error against the midpoint model, and \IsSM, once on it, its discrete sliding set and equivalent injection while its discrete mismatch stays below the sign gain. At a constant discrete mismatch below the gain, the step of \IsSM\ sends an open set into the discrete sliding set in one step and is not invertible there, a discrete-time sliding mode (Lemma~\ref{lem:dsm}), with either measurement, since the lemma concerns the map (Theorems~\ref{prop:fe} to~\ref{thm:istar}, Propositions~\ref{prop:bregman} and~\ref{sm7:prop:stickclass}). Both follow from the step condition (Definition~\ref{fc:def:stepcond}), with a zero remainder for the \II\ estimation error and the regression of the identifier and a dissipative one for the sliding set; but for the step-size condition of the stiff friction, the explicit realizations violate it with a positive remainder, and no realization with a single-valued sign keeps the equivalent injection (Propositions~\ref{prop:regressor} and~\ref{s8:prop:dich}).

(b) \emph{Realization with a single-valued sign, tracking runs of the first study.} With any fixed-step solver, explicit or implicit, and a single-valued sign, the difference equation executed is not proper (Proposition~\ref{s8:prop:dich}(iv)) at gains within the method's guarantee, so its outcome counts against that difference equation, not the method. Our explicit realization on the model, forward Euler with the sign function, run here with the published encoder at the published gains, shows the mechanism, with $J_5=166.7$~N\,m and $J_7=95.54\%$ (Table~\ref{tab:original}). Of the open-loop tests, those with nominal friction parameters near zero lie outside the guarantee and count against none; the others lie inside it (Table~\ref{tab:classes}).

(c) \emph{Implicit realizations, published encoder.} Executed by \MIDII\ and \IsSM\ at the original hypotheses, with the published initial parameter estimates and equal latency, neither representative dominates the other in either study. In Simulation~1 \IsSM\ is better in $J_1$ to $J_4$, by factors of $6.57\times10^4$, $164$ and $27.9$ in $J_1$ to $J_3$, and \MIDII\ in $J_5$ to $J_7$, $J_5$ being $1.118$~N\,m against $1.919$: on its discrete sliding set the velocity of \IsSM\ is the backward difference of the samples, and one encoder count moves the torque by $4.73$~N\,m, the price of its exactness. From equal initial parameter estimates, a declared difference, $J_4$ passes to \MIDII, the factors being $403$, $12.1$ and $2.0$ and $J_5$ $1.099$~N\,m. In Simulation~2 \MIDII\ is better in $J_2$, $J_3$ and $J_6$ and \IsSM\ in $J_1$, $J_4$, $J_5$ and $J_7$, at the discrete rule $L=277.20$, which keeps its discrete sliding set before the run and gives the run of the published $L$; \ESSM\ shows the ripple that grows with $L$, $J_5$ passing from $1.49$ to $5.45$~N\,m between $L=32.4$ and $L=100$ (Fig.~\ref{fig:time:sim2}). The run indices measure the certainty-equivalence loop as much as the observers: the loop fed the true velocity dominates neither representative in Simulation~2, nor \MIDII\ in Simulation~1. The observers are separated by the velocity error $J_3$ and the parameter error $J_8$, \IsSM\ being better by factors of $27.9$ and $75.5$ in Simulation~1 and \MIDII\ by $4.42$ and $4.40$ in Simulation~2. From initial velocity-estimate errors of $1$ and $5$~rad/s, the outcome is the same. The \II\ observer is better on the noisy ramp test of~\cite{OrtegaFangRomero2025arXiv}, with a lag of $0.0039$~rad against $0.101$~rad, the only run with measurement noise beyond the quantization, outside the guarantee of the super-twisting method (Table~\ref{tab:classes}). \emph{Implicit realizations, exact samples.} Neither dominates in either simulation; from equal initial estimates the factors are $952$, $13.6$ and $530$, and in Simulation~2 \MIDII\ is better only in $J_2$ (Section~\ref{sec:outcome}). \emph{Implicit against explicit, published encoder.} \IsSM\ dominates \ESSM\ in both simulations; in Simulation~1 neither \MIDII\ nor \FEII\ dominates the other, and in Simulation~2 \MIDII\ dominates \FEII\ (Section~\ref{sec:within}). Neither method is inferior to the other relative to these realizations and gains.

(d) \emph{Continuous time.} In continuous time, neither exactness class contains the other: the \II\ observer needs the friction law and no bound, the super-twisting observer holds every measurable mismatch below a bound computed before any run (Propositions~\ref{imp:prop:iandi} to~\ref{imp:prop:class}, Corollary~\ref{cor:rhoe}).

(e) \emph{Closed loop, both measurements, implicit realizations.} The published law is input-to-state stable from the errors that an observer delivers to it, and its friction channel is capped, so a small-gain test that treats it as a linear gain, by factors of $13.26$ and $81.82$, admits only observers with gain below $0.075$ and $0.012$ from the tracking error, where the capped test admits $0.453$ and $0.740$ (Lemma~\ref{iss:lem:law}, Theorem~\ref{iss:thm:loop}). \IsSM\ delivers gain zero on its discrete sliding set and \MIDII\ a gain equal to its parameter bound over its damping, each with residuals of the plant against its model and an accumulated residual of its identifier (Lemmas~\ref{iss:lem:ism} and~\ref{iss:lem:mid}). With the constants measured along the runs the condition holds for both in Simulation~1 from the same initial parameter estimates, and in Simulation~2 from $2$~s for \IsSM; with constants declared before the run it holds from the start for neither, and no run saturates (Remark~\ref{iss:rem:numbers}). The condition carries over to any realization (Remark~\ref{iss:rem:pnp}).

The theory of the scheme requires a declared execution of the set-valued sign that keeps its discrete sliding set, gains from a bound computed before any run, and an identifier fed the equivalent injection, as the journal version prescribes~\cite[Sec.~4.1]{DavilaFridmanPoznyak2006IJC} where its conference example writes $\alpha_1\sgn(\tilde x_1)$~\cite[Sec.~VI-B]{DavilaFridmanPoznyak2006VSS}; without them, runs of the scheme bear on the realization executed, not on the method.

\bibliographystyle{unsrtlinks}
\bibliography{references}
\end{document}


\begin{tikzpicture}
\begin{axis}[inh par, ymode=log, inhv3 time, inh par lim, name=pa1, at={(0pt,\inhHs+\inhGap)}, anchor=south west, xticklabels={},
  ylabel={$i=1$}, title={(a) $|\hat\theta_{i,j}-\theta_i|/\theta_i$}, legend to name=\inhLegName, legend columns=4]
  \inhCurve{inh e1}{\inhParCsv}{t1_\inhKa}{v1_\inhKa}\addlegendentry{\inhLa}
  \inhCurve{inh e2}{\inhParCsv}{t1_\inhKb}{v1_\inhKb}\addlegendentry{\inhLb}
  \inhCurve{inh i1}{\inhParCsv}{t1_\inhKc}{v1_\inhKc}\addlegendentry{\inhLc}
  \inhCurve{inh i2}{\inhParCsv}{t1_\inhKd}{v1_\inhKd}\addlegendentry{\inhLd}
  \inhExtraPar{1}%
\end{axis}
\begin{axis}[inh par, ymode=log, inhv3 time, inh par lim, name=pa2, at={(0pt,0pt)}, anchor=south west,
  xlabel={$t$ (s)}, ylabel={$i=2$}]
  \inhCurve{inh e1}{\inhParCsv}{t2_\inhKa}{v2_\inhKa}
  \inhCurve{inh e2}{\inhParCsv}{t2_\inhKb}{v2_\inhKb}
  \inhCurve{inh i1}{\inhParCsv}{t2_\inhKc}{v2_\inhKc}
  \inhCurve{inh i2}{\inhParCsv}{t2_\inhKd}{v2_\inhKd}
  \inhExtraPar{2}%
\end{axis}
\begin{axis}[inh vel, ymode=log, inhv3 time, inh vel lim, name=pb, at={(\inhXb,0pt)}, anchor=south west,
  xlabel={$t$ (s)}, ylabel={$|\tilde x_{2,j}|$ (rad/s)}, title={(b) Velocity error, the same runs}]
  \inhCurve{inh e1}{\inhXCsv}{t_\inhKa}{v_\inhKa}
  \inhCurve{inh e2}{\inhXCsv}{t_\inhKb}{v_\inhKb}
  \inhCurve{inh i1}{\inhXCsv}{t_\inhKc}{v_\inhKc}
  \inhCurve{inh i2}{\inhXCsv}{t_\inhKd}{v_\inhKd}
\end{axis}
\node[anchor=north, inner sep=0pt] at ($(pa2.outer south west)!0.5!(pb.outer south east)+(0,-3pt)$) {\pgfplotslegendfromname{\inhLegName}};
\end{tikzpicture}%
%